\pdfoutput=1
\documentclass[aps,prx,10pt,twocolumn,superscriptaddress,nobibnotes,nofootinbib,floatfix]{revtex4-2}

\usepackage[T1]{fontenc}
\usepackage{lmodern}
\usepackage[dvipsnames]{xcolor}
\usepackage{amsmath,amssymb,amsthm,mathtools,microtype}
\usepackage{braket}
\usepackage{booktabs,array,tabularx,enumitem}
\usepackage{graphicx,tikz,placeins}
\usetikzlibrary{arrows.meta,positioning,calc}
\usepackage[colorlinks=true,allcolors=blue]{hyperref}
\makeatletter
\let\auto@bib@innerbib\@empty
\makeatother
\hypersetup{
  pdfauthor={Weiguang Cao, Zhi-Feng Zhang, Haruki Watanabe},
  pdftitle={Thermal phases distinguished by information composition}
}

\newtheorem{theorem}{Theorem}[section]
\newtheorem{lemma}[theorem]{Lemma}
\newtheorem{proposition}[theorem]{Proposition}
\newtheorem{corollary}[theorem]{Corollary}
\theoremstyle{definition}\newtheorem{definition}[theorem]{Definition}
\theoremstyle{remark}

\newcommand{\Z}{\mathbb{Z}}
\newcommand{\E}{\mathbb{E}}

\newcommand{\one}{\mathbf{1}}

\newcommand{\TV}{\operatorname{TV}}
\newcommand{\supp}{\operatorname{supp}}
\newcommand{\diam}{\operatorname{diam}}
\renewcommand{\flat}{\mathrm{fl}}
\newcommand{\eps}{\varepsilon}
\newcommand{\norm}[1]{\left\lVert#1\right\rVert}

\newcommand{\plaquetteclock}{\vcenter{\hbox{\begin{tikzpicture}[x=0.82cm,y=0.82cm,>=Stealth,line width=.55pt]
  \coordinate (a) at (0,0);
  \coordinate (b) at (1.15,0);
  \coordinate (c) at (1.15,.95);
  \coordinate (d) at (0,.95);
  \draw (a)--node[below=1.5pt,font=\footnotesize] {$Z_1$}(b);
  \draw (b)--node[right=1.5pt,font=\footnotesize] {$Z_2$}(c);
  \draw (c)--node[above=1.5pt,font=\footnotesize] {$Z_3^\dagger$}(d);
  \draw (d)--node[left=1.5pt,font=\footnotesize] {$Z_4^\dagger$}(a);
  \node[font=\footnotesize] at (.575,.475) {$p$};
 \end{tikzpicture}}}}

\newcommand{\plaquetteclockt}{\vcenter{\hbox{\begin{tikzpicture}[x=0.82cm,y=0.82cm,>=Stealth,line width=.55pt]
  \coordinate (a) at (0,0);
  \coordinate (b) at (1.15,0);
  \coordinate (c) at (1.15,.95);
  \coordinate (d) at (0,.95);
  \draw (a)--node[below=1.5pt,font=\footnotesize] {$Z_{t,1}$}(b);
  \draw (b)--node[right=1.5pt,font=\footnotesize] {$Z_{t,2}$}(c);
  \draw (c)--node[above=1.5pt,font=\footnotesize] {$Z_{t,3}$}(d);
  \draw (d)--node[left=1.5pt,font=\footnotesize] {$Z_{t,4}$}(a);
  \node[font=\footnotesize] at (.575,.475) {$p$};
 \end{tikzpicture}}}}

\makeatletter
\def\fnum@figure{\figurename~\thefigure}
\makeatother
\begin{document}

\title{Thermal phases distinguished by information composition}

\author{Weiguang Cao}
\email{weiguang@ust.hk}
\affiliation{Department of Physics, Hong Kong University of Science and Technology, Clear Water Bay, Hong Kong, China}
\affiliation{Center for Theoretical Condensed Matter Physics, Hong Kong University of Science and Technology, Clear Water Bay, Hong Kong, China}

\author{Zhi-Feng Zhang}
\email{zfzhang@ust.hk}
\affiliation{Institute for Advanced Study, Hong Kong University of Science and Technology, Clear Water Bay, Hong Kong, China}

\author{Haruki Watanabe}
\email{hwatanabe@ust.hk}
\affiliation{Department of Physics, Hong Kong University of Science and Technology, Clear Water Bay, Hong Kong, China}
\affiliation{Center for Theoretical Condensed Matter Physics, Hong Kong University of Science and Technology, Clear Water Bay, Hong Kong, China}
\affiliation{Institute for Advanced Study, Hong Kong University of Science and Technology, Clear Water Bay, Hong Kong, China}

\date{\today}

\begin{abstract}
Thermal phases are often distinguished by spontaneous symmetry breaking. Here we study equilibrium phases distinguished instead by nonlocal information retained in their thermal configurations. Extending a local-channel and mutual-information framework, we show that two phases can share the same amount of nonlocal information yet differ in how that information composes across space. We study a three-dimensional four-state link model realizing a cyclic gauge phase and a phase of two binary gauge fields. Maximized over four-outcome regional readouts, once-winding regions share two bits in both phases, whereas twice-winding regions share one bit in the cyclic phase and none in the two-binary phase. This distinction survives arbitrary sufficiently weak local perturbations that break microscopic symmetries. Across a smooth zero-field interpolation and temperature, analytical bounds establish at least four thermal phases. Winding measurements and heat capacity track these regimes and provide finite-size evidence for low-temperature translation order at the midpoint. Adding a sufficiently weak gauge-symmetry-breaking field selects the same polarized ground configuration at both endpoints, yet warming unlocks their distinct thermal information windows at intermediate temperature.
\end{abstract}

\maketitle

\section{Introduction}

Spontaneous symmetry breaking organizes many familiar phases of matter through local order parameters. Topological band phases showed that ground states with the same symmetry can nevertheless differ through global invariants such as the Chern number~\cite{TKNN,Haldane}. At positive temperature, lattice gauge models provide a classic setting in which phase transitions occur without any local order parameter~\cite{Wegner,CC}. A central challenge is to identify what distinguishes nontrivial thermal phases from one another, and why such distinctions persist when perturbations break all microscopic gauge symmetries.

An information-theoretic approach compares equilibrium ensembles through local channels, circuits of local randomized updates that can rearrange or discard short-range correlations without communicating across the sample~\cite{Sang,WatanabeInvariant}. Two ensembles belong to the same phase if local channels convert their full probability distributions into each other with error vanishing in the thermodynamic limit. Recent work established that the deconfined thermal phase of the three-dimensional $\Z_2$ gauge model remains stable against arbitrary weak local symmetry-breaking perturbations~\cite{Haruki}, complemented by analyticity of its bulk free energy~\cite{ThermodynamicStability}.

Building on that foundation, we ask whether positive-temperature phases can carry the \emph{same amount} of nonlocal information yet still represent distinct phases of matter. In a gauge theory on a torus, spins along a noncontractible loop detect a global winding label (holonomy) invisible to small contractible regions, and mutual information quantifies how much distant winding regions share~\cite{LRMI,WatanabeInvariant}. Amount alone, however, does not fix how global labels combine: varying the winding geometry of the measured regions probes their composition law.

\begin{figure*}[tbp]
\centering
\includegraphics[width=0.90\textwidth]{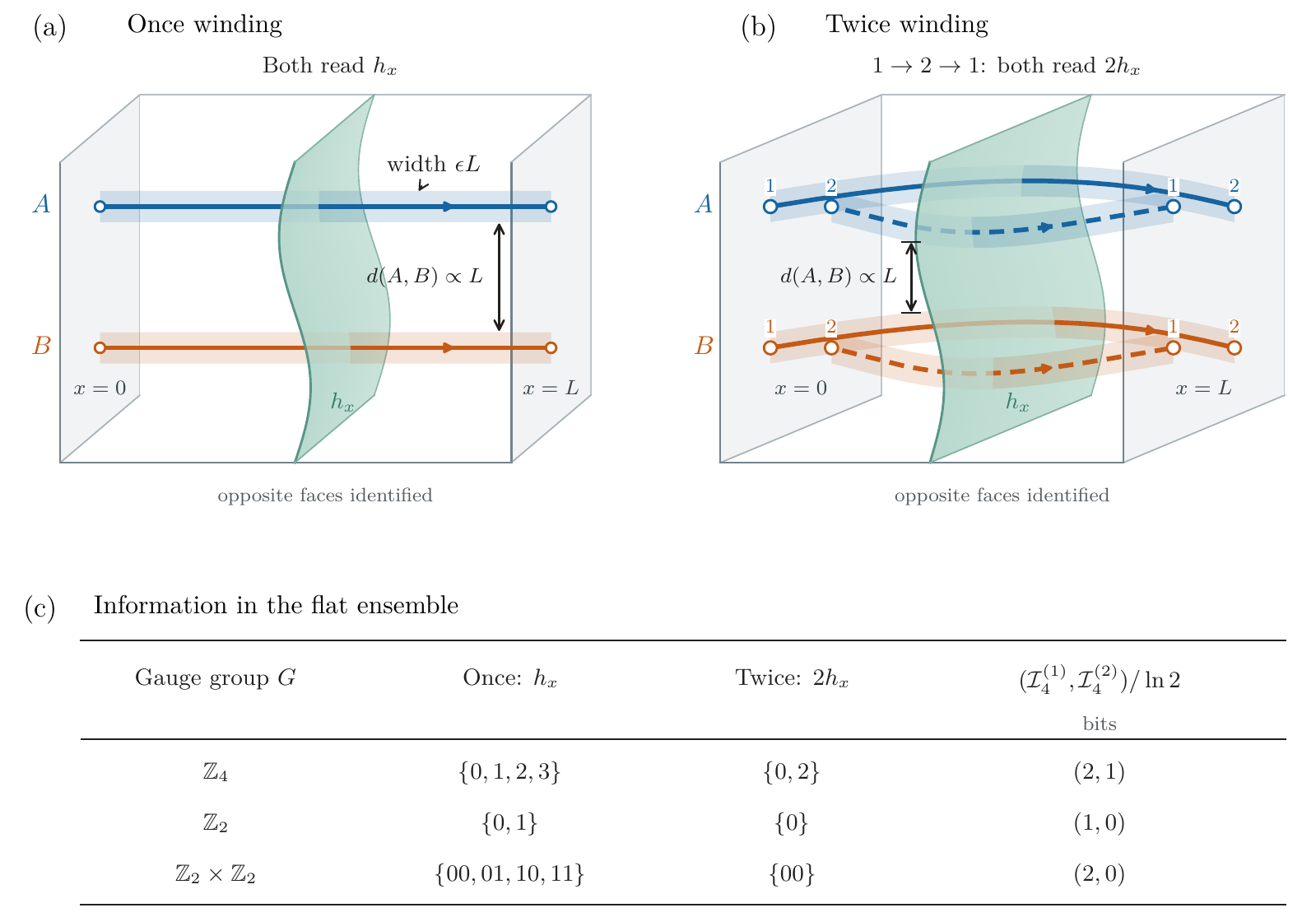}
\caption{Winding geometry distinguishes the composition of shared information. Panels (a) and (b) illustrate the tube geometry used to define the invariant in Eq.~\eqref{main:invariant}, where each loop pierces the sheet once in (a) and twice in (b), with the same orientation at each crossing. (a) Separated once-winding tubes read the same holonomy $h_x$ in the full flat ensemble. The green sheet represents this holonomy. Periodic boundaries along $x$ identify equally numbered endpoints on opposite faces. The system size is $L$, the tube width is $\epsilon L$, and arrows mark the shortest boundary-to-boundary gap $d(A,B)\propto L$ between the tubes. (b) Points 1 and 2 occupy distinct transverse positions. The solid and dashed passages join through the periodic identification: only the route $1\to2\to1$ closes, reading $2h_x$, with no once-winding shortcut. (c) Optimized once-/twice-winding profiles $(\mathcal{I}_4^{(1)},\mathcal{I}_4^{(2)})/\ln2$, in bits, for four-outcome regional readouts.}
\label{fig:composition}
\end{figure*}

We demonstrate this principle in a single four-state cubic-lattice link model whose plaquette interactions realize three flat gauge limits: a cyclic $\Z_4$ gauge field, two decoupled $\Z_2$ gauge fields, and a single $\Z_2$ gauge field with free local bits (Fig.~\ref{fig:composition}). Maximized over all four-outcome regional readouts, once-winding tubes share two bits in both the $\Z_4$ and $\Z_2\times\Z_2$ references, whereas tubes closing only after winding twice share a maximum of one bit in $\Z_4$ and zero in $\Z_2\times\Z_2$, obstructing local-channel conversion of the $\Z_2\times\Z_2$ ensemble into the $\Z_4$ one. Extending local-channel stability~\cite{Haruki,Thorngren} to finite Abelian groups, we prove that these invariants persist throughout open positive-temperature windows under arbitrary weak local perturbations. We then test two consequences numerically: mapping a smooth zero-field interpolation between the $\Z_4$ and $\Z_2\times\Z_2$ endpoints, and showing that under a weak uniform gauge-breaking field both endpoints share the same field-polarized ground configuration yet thermally recover distinct $(2,1)$- and $(2,0)$-bit windows upon warming.

\section{Three gauge models and the winding invariant}\label{sec:main-invariant}\label{sec:main-winding}

We work on an even periodic cubic lattice with $N=L^3$ vertices and $n=3L^3$ links and plaquettes. Every link carries a classical variable $a=r+2t\in\{0,1,2,3\}$ with bits $r,t\in\{0,1\}$, clock phase $Z=i^a$, and upper-bit sign $Z_t=(-1)^t$. In the state basis $a=0,1,2,3$, these observables act diagonally as
\begin{equation}
\begin{aligned}
 Z&=\operatorname{diag}(1,i,-1,-i),\\
 Z_t&=\frac{1-i}{2}Z+\frac{1+i}{2}Z^\dagger=\operatorname{diag}(1,1,-1,-1),
 \label{main:clock}
\end{aligned}
\end{equation}
so $Z$ records the cyclic four-state label $a$, while $(Z^2,Z_t)$ records the binary signs $\bigl((-1)^r,(-1)^t\bigr)$. Around each oriented plaquette $p$, we write the cyclic and upper-bit plaquette products as
\begin{equation}
\begin{aligned}
 B_p&\equiv\plaquetteclock=Z_1 Z_2 Z_3^\dagger Z_4^\dagger,\\
 B_p^t&\equiv\plaquetteclockt=Z_{t,1} Z_{t,2} Z_{t,3} Z_{t,4},
 \label{main:plaquette}
\end{aligned}
\end{equation}
where daggers denote Hermitian conjugation and $(B_p)^2=Z_1^2Z_2^2Z_3^2Z_4^2$ measures the parity curl of $r$. Combining these plaquette interactions defines three unfrustrated zero-field reference Hamiltonians ($K\ge J>0$):
\begin{equation}
\begin{aligned}
 H_{\Z_4}&=-\sum_p\left[\frac{J}{2}(B_p+B_p^\dagger)+K(B_p)^2\right],\\
 H_{\Z_2\times\Z_2}&=-\sum_p\left[K(B_p)^2+JB_p^t\right],\\
 H_{\Z_2}&=-K\sum_p(B_p)^2.
 \label{main:Href}
\end{aligned}
\end{equation}
At temperature $T$ ($k_{\rm B}=1$), a classical spin configuration $\sigma$ has Gibbs probability $\rho_L(\sigma)=e^{-H(\sigma)/T}/{Z_L}$, summed over {all link configurations}, including all gauge-related states and all global winding sectors. Keeping all winding sectors is essential to the phase definition: fixing the global holonomy of a flat reference removes shared winding information without changing observables inside any small region. As $T\to 0$, each Hamiltonian in Eq.~\eqref{main:Href} projects onto a uniform flat ensemble: $H_{\Z_4}$ enforces $\Z_4$ flatness ($B_p=1$), $H_{\Z_2\times\Z_2}$ enforces independent flatness of both $\Z_2$ layers [$(B_p)^2=B_p^t=1$], and $H_{\Z_2}$ enforces parity flatness [$(B_p)^2=1$] while leaving every $Z_t$ sign free.

To compare phases without symmetry assumptions, inspect the spin records $\Sigma_A$ and $\Sigma_B$ in two disjoint regions $A$ and $B$ of the same configuration, and compress each record to at most four labels, $f_A(\Sigma_A),f_B(\Sigma_B)\in\{0,1,2,3\}$. With joint probabilities
\begin{equation*}
 p_{xy}=\sum_{\substack{\sigma:\,f_A(\Sigma_A)=x\\f_B(\Sigma_B)=y}}\rho_L(\sigma)
\end{equation*}
and marginals $p_x=\sum_y p_{xy}$, $p_y=\sum_x p_{xy}$, the mutual information
\begin{equation}
 I\bigl(f_A(\Sigma_A);f_B(\Sigma_B)\bigr)=\sum_{x,y}p_{xy}\ln\frac{p_{xy}}{p_x p_y}
 \label{main:mutualinformation}
\end{equation}
measures how much one readout reveals about the other ($I=\ln 2$ for a shared fair bit and $0$ for a fixed outcome). Optimizing over all four-valued readouts defines
\begin{equation}
 \mathcal{I}_4(A;B)_{\rho_L}
 =\max_{f_A,f_B} I\bigl(f_A(\Sigma_A);f_B(\Sigma_B)\bigr).
 \label{main:regional}
\end{equation}
Maximizing over $f_A$ and $f_B$ ensures that if a local channel dresses or relabels nearby spins, the readout can adjust rather than losing the signal. Taking $A_{L,\epsilon}^{(m)},B_{L,\epsilon}^{(m)}$ to be two separated tubes of width $\epsilon L$ and separation $\propto L$ that close after $m$ turns along $x$ [Fig.~\ref{fig:composition}(a,b)], we define for an ensemble family $\rho=(\rho_L)$
\begin{equation}
 \mathcal{I}_4^{(m)}(\rho)=\lim_{\epsilon\downarrow 0}\limsup_{L\to\infty}
 \mathcal{I}_4\!\left(A_{L,\epsilon}^{(m)};B_{L,\epsilon}^{(m)}\right)_{\rho_L}.
 \label{main:invariant}
\end{equation}
Sending $L\to\infty$ first at fixed $\epsilon$ makes tube widths and separations diverge in lattice units, and sending $\epsilon\downarrow 0$ afterward removes finite-factor widenings.

A local channel is a circuit of local randomized updates using independent auxiliary variables, with no symmetry constraint and arbitrary operations inside each local block, whose block size and depth grow at most as powers of $\log L$ (Appendix~\ref{sec:statements}). Two equilibrium ensembles belong to the same phase if local channels map each to the other with vanishing whole-lattice total-variation error as $L\to\infty$. Because a local channel acts only over distances much shorter than the tube width and separation, output readouts on $A$ and $B$ depend only on disjoint, slightly wider input tubes, while limiting each readout to four outcomes makes mutual information insensitive to vanishing conversion error. Consequently, $\mathcal{I}_4^{(m)}$ cannot increase under a local channel and takes the same value throughout a phase (Appendix~\ref{sec:winding}).

We can evaluate $\mathcal{I}_4^{(m)}$ directly in the uniform flat ensemble of any finite Abelian group $G$ with $|mG|\le 4$, where $mG=\{mh:h\in G\}$. Flatness makes closed Wilson loops depend only on winding: a once-winding loop reads a uniform holonomy $h_x\in G$. In a twice-winding tube [Fig.~\ref{fig:composition}(b)], the two passages sit at different transverse positions and close only after two turns around $x$, reading $2h_x$ rather than $h_x$. Once $mh_x$ is fixed, local vertex shifts fluctuate independently in disjoint tubes, so $mh_x$ captures all correlation between the two spin records and Wilson loops reach $\mathcal{I}_4^{(m)}=\ln|mG|$ (Appendix~\ref{sec:winding}). For $\Z_4$, doubling maps $0,1,2,3$ to $0,2,0,2$, retaining one parity bit, whereas for $\Z_2\times\Z_2$ every element doubles to zero. The flat ensembles of $H_{\Z_4}$, $H_{\Z_2\times\Z_2}$, and $H_{\Z_2}$ therefore have once-/twice-winding profiles $(2,1)$, $(2,0)$, and $(1,0)$ bits [Fig.~\ref{fig:composition}(c)], while contractible regions share zero bits. Converting the $\Z_2\times\Z_2$ reference into the $\Z_4$ reference would raise $\mathcal{I}_4^{(2)}$ from zero to one bit, which local-channel monotonicity forbids even without symmetry constraints.

\section{Stability under thermal fluctuations and perturbations}\label{sec:main-model}

Thermal excitations and symmetry-breaking perturbations need not erase these flat-reference profiles. At positive temperature, plaquette flux defects form closed loops and junctions on the dual lattice, making bare Wilson loops depend on the path. When temperature is small compared with the minimum nonzero flux cost $\Delta$, defects form dilute, small clusters. Subtracting local fillings of these clusters recovers the flat ensemble with vanishing error as $L\to\infty$. Within a wide three-dimensional tube the same correction recovers its winding label (Fig.~\ref{fig:s2-tube-decoding} in Appendix~\ref{sec:mi-numerics})~\cite{Haruki,Thorngren}. For a perturbed reference $H=H_{\mathrm{ref}}+gV$, the bounded, finite-range interaction $gV$ can break microscopic gauge symmetry. Averaging over random vertex gauge shifts removes the local link bias before defect subtraction. For sufficiently small $|g|/T$, the decoded winding labels approach the uniform flat-reference distribution as $L\to\infty$. A reverse local channel restores both thermal defects and link biases.

Let $b_p\in G$ denote the flux through plaquette $p$ for a finite Abelian group $G$. The reference Hamiltonian $H_{\mathrm{ref}}(\sigma)=\sum_p E_{\mathrm{flux}}(b_p)$ has $E_{\mathrm{flux}}(0)=0$, and each nonzero flux costs at least $\Delta>0$. Extending the $\Z_2$ construction of Ref.~\cite{Haruki} to finite Abelian groups (Appendices~\ref{sec:expansion} and~\ref{app:classical}), two-way local equivalence to the flat reference holds throughout an open window
\begin{equation}
 \Delta/T>B,\qquad |g|/T<a_*,
 \label{main:window}
\end{equation}
with size-independent constants $B,a_*>0$ set by $H_{\mathrm{ref}}$ and the locality of $V$. At fixed nonzero $g$, the second inequality requires $T>|g|/a_*$.

Throughout any such window, $\mathcal{I}_4^{(m)}$ retains its flat-reference value ($\ln|mG|$ whenever $|mG|\le 4$), so the three references in Eq.~\eqref{main:Href} retain their winding profiles. Spatial averages of bounded local observables have vanishing variance as $L\to\infty$ (Appendix~\ref{sec:s3-application}). For the interpolation between $H_{\Z_4}$ and $H_{\Z_2\times\Z_2}$ considered below, both endpoints have flux gap $\Delta=2J$. With $B$ and $a_*$ chosen to satisfy both endpoint bounds, the $(2,1)$ and $(2,0)$ profiles remain stable at each fixed $0<T<2J/B$ for perturbations of strength $|g|<a_*T$ (Corollary~\ref{cor:endpoint-window}). At such a temperature, no continuous path of Hamiltonians can connect $H_{\Z_4}$ to $H_{\Z_2\times\Z_2}$ within a single phase. Likewise, adding a sufficiently weak symmetry-breaking field leaves an intermediate temperature window $h/a_*<T<2J/B$ in which the two models belong to distinct phases. We now test both regimes numerically.

\section{Zero-field interpolation and phase diagram}\label{sec:main-numerics}

\begin{figure*}[tbp]
\centering
\includegraphics[width=0.90\textwidth]{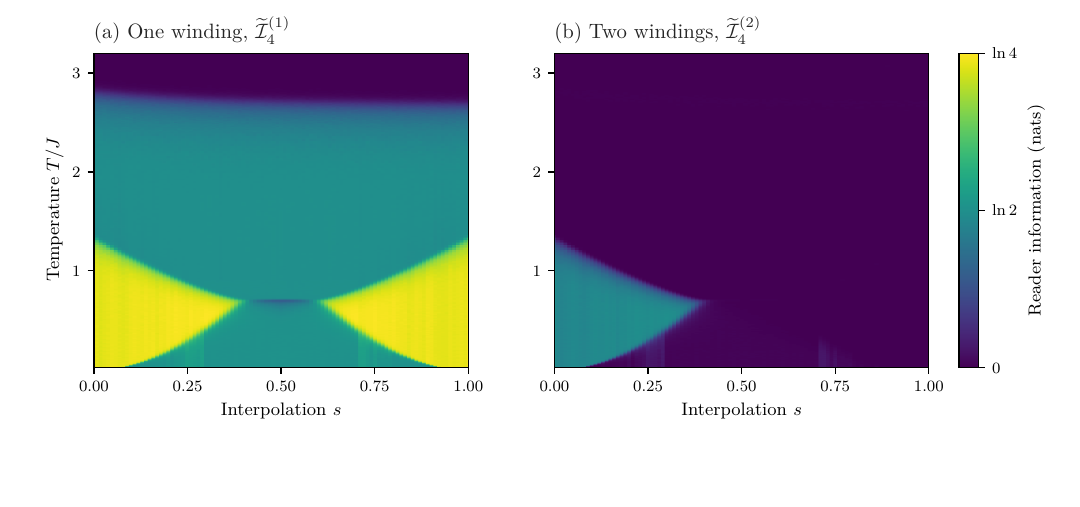}
\caption{Once- and twice-winding reader measurements across the zero-field interpolation.
Panels (a) and (b) show the once- and twice-winding information, respectively,
for $L=8$, $K=2$, $J=1$, and $h=0$, on a common color scale in nats.
At each grid point, we average the four independent run estimates for each
reader and plot $\widetilde{\mathcal I}_4^{(m)}$, the larger of the cyclic and
product-binary reader means. At low temperatures, sensitivity to initialization
and to the sampling protocol limits the interpretation of fine structure near
the edges of the central band ($0.30\leq s\leq0.70$, $T/J\leq0.90$;
see Appendix~\ref{sec:arc-errors}). Figure~\ref{fig:zeroendpoints} follows the two endpoints,
$s=0$ and $s=1$, on heating. Figure~\ref{fig:interpolationcut} shows the interpolation scan at $T/J=0.5$.}
\label{fig:maps}
\end{figure*}

To connect $H_0(0)=H_{\Z_4}$ and $H_0(1)=H_{\Z_2\times\Z_2}$ smoothly at zero field, we study
\begin{equation}
\begin{aligned}
 H_0(s)&=-\sum_p\bigg[\frac{J}{2}\Bigl(1-\sin\frac{\pi s}{2}\Bigr)(B_p+B_p^\dagger)\\
       &\quad +K(B_p)^2+J\Bigl(1-\cos\frac{\pi s}{2}\Bigr)B_p^t\bigg],
 \label{main:H0}
\end{aligned}
\end{equation}
for $0\le s\le 1$ and $K\ge J>0$. At $K=2J$, analytical channel bounds establish at least four distinct thermal phases in the $(s,T)$ plane, including both endpoints (Appendix~\ref{new:diagram} and Fig.~\ref{fig:channel-map}). Along $s=1$, the two decoupled $\Z_2$ gauge fields disorder at $T_1/J=1/\kappa_c\simeq 1.313$ and $T_2/J=2/\kappa_c\simeq 2.627$ ($\kappa_c$ the cubic $\Z_2$ gauge critical coupling), giving exact once-/twice-winding profiles $(2,0)$, $(1,0)$ (the phase of $H_{\Z_2}$), and $(0,0)$ bits below, between, and above these temperatures. At $s=0$, the $\Z_4$ profile $(2,1)$ holds for $T\le J/2$, while parity decoding guarantees at least one once-winding bit for $T<T_+$, with $T_+/J\simeq 2.744$.

For all simulations, we set $J=1$ and $K=2$ and report temperatures and fields in units of $J$. We sample Eq.~\eqref{main:H0} using four independent parallel-tempering Monte Carlo runs (Appendix~\ref{nov:dummy-readers}). To probe finite lattices numerically without assigning a phase in advance, we apply two fixed local decoders, cyclic and product-binary, inside two disjoint tubes on every sampled configuration and estimate their mutual information via Eq.~\eqref{main:mutualinformation}. Both apply the same correction to the link parity $r=a\bmod 2$, so their outputs share the low bit and differ only in the upper bit. Within each run we form the $4\times 4$ joint table, compute Eq.~\eqref{main:mutualinformation}, and average the four run estimates with equal weight. Scans plot both reader means separately, while Fig.~\ref{fig:maps} plots their larger value $\widetilde{\mathcal{I}}_4^{(m)}$. On fixed finite supports, either reader's population mutual information bounds $\mathcal{I}_4$ from below. In the size scans at $L=6,10,14$, the decoder depth increases from one to three rounds while the gap between twice-winding supports remains one lattice spacing rather than growing with $L$ (Tables~\ref{arcnew:tab:geom} and~\ref{nov:tab:geometry}). Heat capacity per site is $C_{\rm site}=(\langle H^2\rangle-\langle H\rangle^2)/(L^3T^2)$, evaluated from the full Hamiltonian.

Figure~\ref{fig:maps} shows $\widetilde{\mathcal{I}}_4^{(m)}$ across the $(s,T)$ plane at $L=8$ for one and two windings: both low-temperature endpoint regions reach roughly two once-winding bits, whereas only the $\Z_4$ side retains one twice-winding bit.

\begin{figure*}[tbp]
\centering
\includegraphics[width=0.84\textwidth]{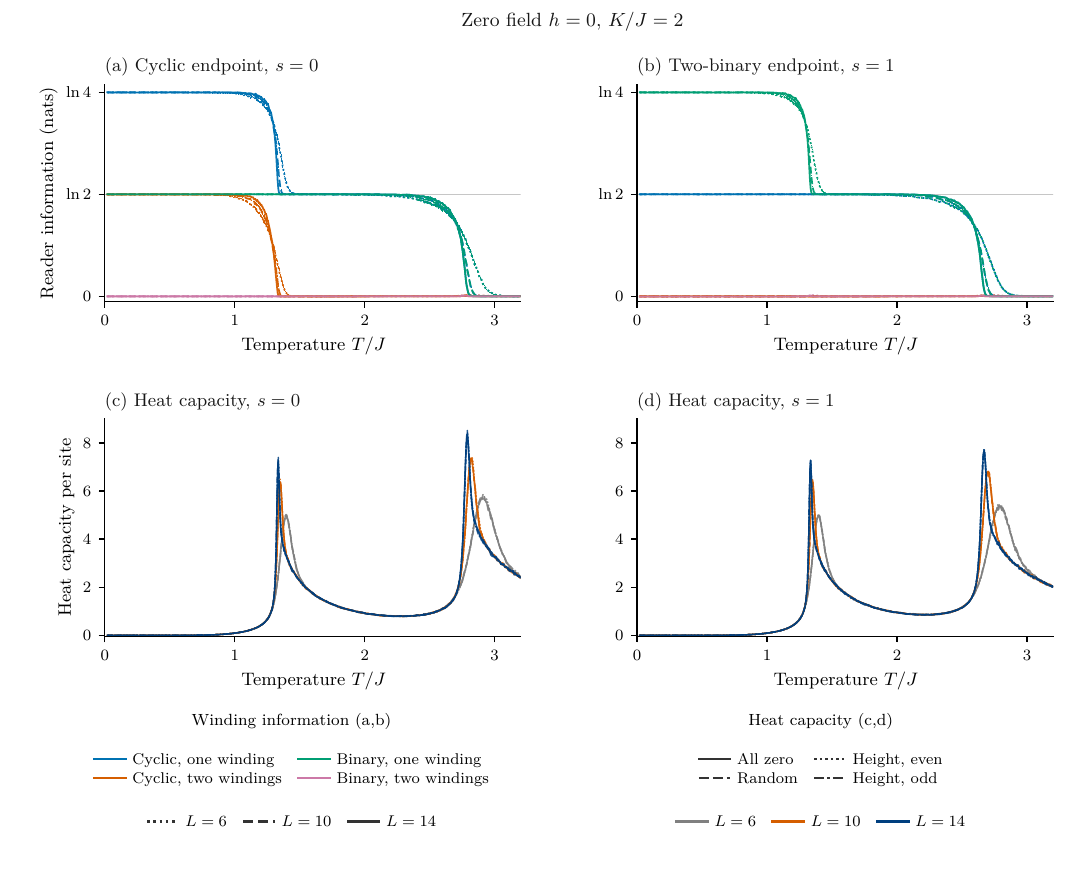}
\caption{Heating the two endpoints at zero field. Columns compare the cyclic ($s=0$) and two-binary ($s=1$) endpoints at $K=2,J=1$, $h=0$, and $L=6,10,14$. (a), (b) At both endpoints the matched reader loses its two once-winding bits in two steps. Only the cyclic endpoint carries a twice-winding bit at low temperature. Reader curves give means over four independent runs with one-standard-error bars. (c), (d) Heat capacity per site on the same temperature scans, shown for each of the four initializations at each size. At each endpoint, the two heat-capacity peaks occur near the two drops in once-winding information.}
\label{fig:zeroendpoints}
\end{figure*}

Figure~\ref{fig:zeroendpoints} compares the two endpoints on heating at $L=6,10,14$. At both, the matched reader (the cyclic reader at $s=0$ and the product-binary reader at $s=1$) loses its once-winding information in two steps, $2\to 1\to 0$ bits, accompanied by two heat-capacity peaks. At $s=1$, the two peaks approach the exact $\Z_2$ transitions $T_1$ and $T_2$ bounding the $(1,0)$ phase, while the twice-winding signal stays near zero throughout. At $s=0$, half-flux plaquettes ($B_p=-1$, cost $2J$) cost less than odd-flux plaquettes ($B_p=\pm i$, cost $J+2K$). The lower cost of half flux (which shifts mod-$4$ loop sums by $2\pmod 4$ without creating odd parity flux) is consistent with the loss of the cyclic twice-winding signal at the first peak, while local correction of odd-flux defects still guarantees at least one once-winding bit for $T<T_+$ (Appendix~\ref{app:map-bounds}).

\begin{figure*}[tbp]
\centering
\includegraphics[width=0.92\textwidth]{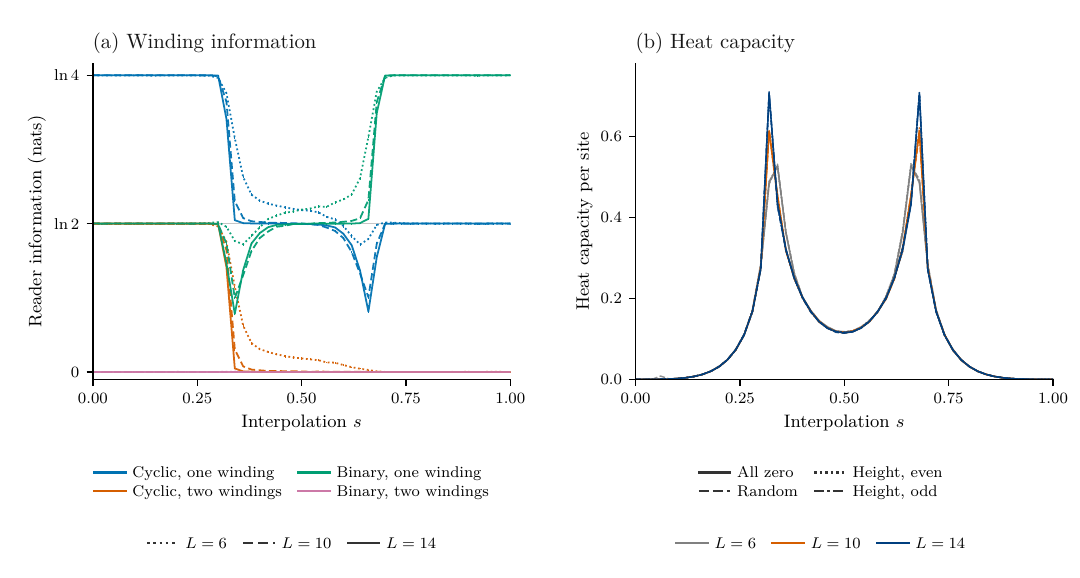}
\caption{Crossing the interpolation at fixed temperature. Panels track winding information and heat capacity as $s$ varies at fixed temperature $T=0.5$ ($K=2,J=1$, $h=0$, and $L=6,10,14$). (a) As $s$ increases from the cyclic endpoint to the two-binary endpoint, the larger once-winding estimate falls from about two bits to one and returns to two. The twice-winding signal falls near zero on leaving the cyclic region. Both readers are shown as means over four independent runs with one-standard-error bars. (b) Heat capacity per site along the same cut, shown separately for the four initializations at each size. Figs.~\ref{arcnew:fig:fss} and~\ref{arcnew:fig:heat} give all four zero-field cuts (Appendix~\ref{sec:arc-numerics}).}
\label{fig:interpolationcut}
\end{figure*}

Fixing $T=0.5$ at $h=0$ and varying $s$ (Fig.~\ref{fig:interpolationcut}), the cyclic reader recovers about two once-winding bits at $s=0$ and the product-binary reader about one, reversing roles at $s=1$. Across the interior, the larger once-winding signal drops to an approximately one-bit plateau flanked by two heat-capacity peaks while the twice-winding signal falls near zero on leaving the $\Z_4$ side.

At the zero-field midpoint ($s=1/2$), we mark each vertex where the three $+x,+y,+z$ link parities agree and oppose the three $-x,-y,-z$ link parities. Let $M_L$ be half the difference between marked fractions on the even and odd sublattices. Because a one-site shift flips the sign of $M_L$, a nonzero large-$L$ limit of $\langle M_L^2\rangle$ signals translation order. Across $L=8,10,12,14$, $\langle M_L^2\rangle$ provides finite-size evidence for low-temperature translation order that drops near $T=0.70$--$0.72$, where the once-winding signal dips between two roughly one-bit shoulders (coinciding with the $L=14$ heat-capacity maximum at $T=0.705$, Appendix~\ref{sec:arc-numerics} and Fig.~\ref{arcnew:fig:m2}). Translation symmetry gives $\langle M_L\rangle=0$, so a positive limit of $\langle M_L^2\rangle$ would violate the variance bound for all four reference phases (Corollary~\ref{new:noorder}) and establish a fifth phase.

\section{Thermal windows under a symmetry-breaking field}\label{sec:main-field}

\begin{figure*}[tbp]
\centering
\includegraphics[width=0.84\textwidth]{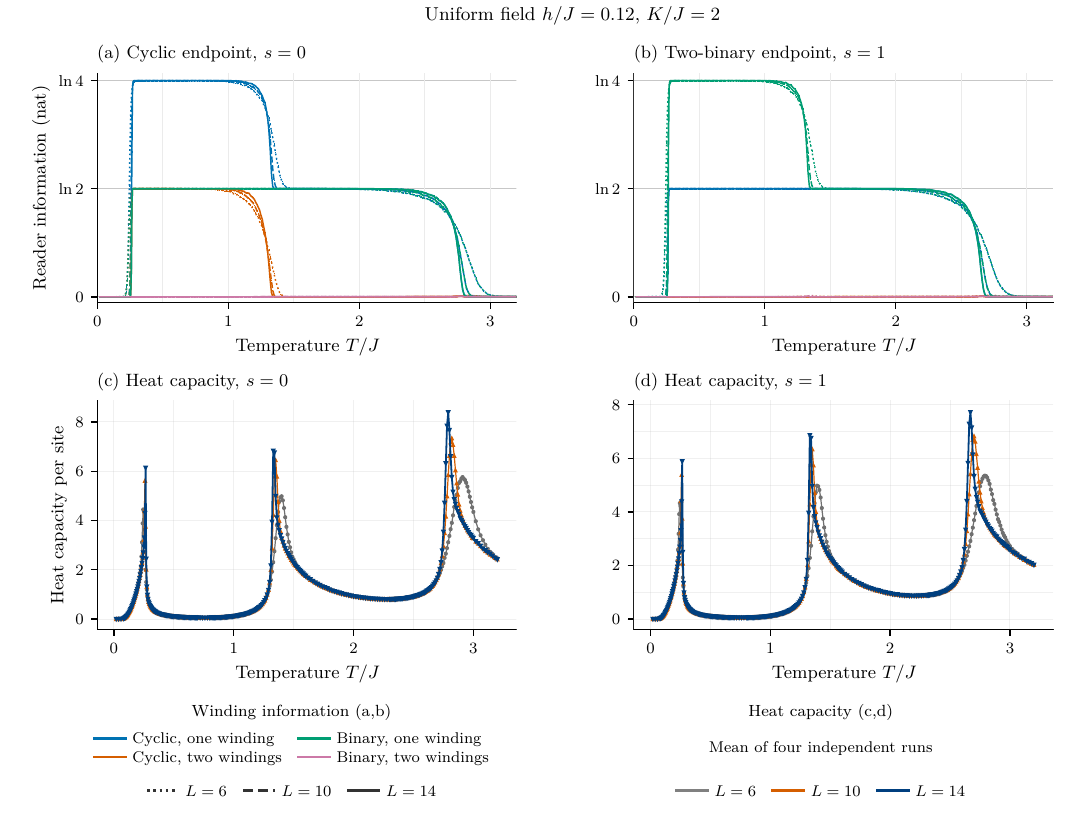}
\caption{Distinct thermal information windows above a common polarized ground configuration. Columns compare the cyclic ($s=0$) and two-binary ($s=1$) endpoints in a uniform field $h=0.12$ ($K=2,J=1$, and $L=6,10,14$). (a), (b) Cyclic and product-binary reader information is suppressed at low temperature, recovers on warming, and is lost at high temperature. The recovered once-/twice-winding profiles are approximately $(2,1)$ and $(2,0)$ bits, respectively. (c), (d) An additional low-temperature heat-capacity peak accompanies the onset of winding information. Figs.~\ref{nov:fig:h0C} and~\ref{nov:fig:h0MI} give the independent zero-field controls. Curves show means over four independent runs, and error bars indicate one standard error. Line style distinguishes sizes for information, and color distinguishes sizes for heat capacity. Appendix~\ref{sec:endpoint-numerics} gives the protocols and finite reader supports.}
\label{fig:thermalwindows}
\end{figure*}

We now add a uniform clock field that explicitly breaks all microscopic gauge symmetries:
\begin{equation}
 H(s,h)=H_0(s)-\frac{h}{2}\sum_e(Z_e+Z_e^\dagger),\qquad h\ge 0.
 \label{main:H}
\end{equation}
For $h>0$, the field assigns link energies $-h,0,h,0$ to $a_e=0,1,2,3$, so $H(s,h)$ selects the same unique, fully polarized ground configuration, $a_e=0$ on every link, at both $s=0$ and $s=1$, removing any zero-temperature topological degeneracy. At sufficiently low temperature ($T\ll h$), dilute local excitations give a phase locally equivalent to the polarized product state. For sufficiently weak fixed $h$, both endpoints enter the stability window $h/a_*<T<2J/B$ of Eq.~\eqref{main:window} on warming. Flux defects remain dilute, and the decoded winding labels approach the uniform flat-reference distribution at each endpoint as $L\to\infty$. The two endpoints are then locally equivalent to their respective flat references before high-temperature disorder sets in (Appendix~\ref{new:field}).

Figure~\ref{fig:thermalwindows} shows both endpoints at $h=0.12$. At the lowest temperatures, link polarization suppresses all winding signals near zero [Fig.~\ref{fig:thermalwindows}(a,b)], in contrast to the zero-field plateaus [Fig.~\ref{fig:zeroendpoints}(a,b)]. On warming, the winding signals turn on sharply together with a low-temperature heat-capacity peak that grows with $L$ [Fig.~\ref{fig:thermalwindows}(c,d)] and is absent at $h=0$. Above this onset, the matched readers recover broad plateaus near $(2,1)$ once-/twice-winding bits at $s=0$ and $(2,0)$ bits at $s=1$, before losing the signal through the same two-step sequence and upper heat-capacity peaks seen at zero field. The stability theorem (Eq.~\eqref{main:window}) guarantees such distinct windows for sufficiently weak fields without supplying a numerical threshold for $h=0.12$. The finite-size plateaus illustrate how inequivalent thermal information phases can emerge upon warming above a common field-polarized ground configuration.

\section{Discussion}\label{sec:main-discussion}

Our results show that thermal phases without local order parameters or protecting symmetries are distinguished not merely by how much nonlocal information they store, but by how that information composes across winding geometries. Realizing the $\Z_4$ and $\Z_2\times\Z_2$ gauge phases in one four-state link family demonstrates this distinction across zero-field transitions and in thermally activated windows above a common field-polarized ground configuration, with finite-size evidence that conventional translation order can also appear along the zero-field path between them. Growing the tube width and inter-tube gap simultaneously at representative temperatures would directly test convergence of the finite-lattice decoders toward the asymptotic invariant $\mathcal{I}_4^{(m)}$.

Although our simulations focus on classical ensembles, the winding-information obstruction extends to local quantum channels with regional quantum measurements~\cite{WatanabeInvariant}, and the quantum stability of the $\Z_2$ gauge phase~\cite{Haruki} suggests that weak noncommuting perturbations also preserve the endpoint phase distinction within a narrower positive-temperature window.

\begin{acknowledgments}
W.C., Z.-F.Z. and H.W. were supported by a start-up grant from the Hong Kong University of Science and Technology. W.C., Z.-F.Z. and H.W. used OpenAI Codex (6.2 Astra) to help draft and organize the manuscript. Codex also assisted with mathematical checks and figure assembly. The authors take responsibility for the scientific content. Numerical data, reader implementations, and supporting analysis scripts are available from the authors upon request.
\end{acknowledgments}

\onecolumngrid
\clearpage
\appendix

\section{Model conventions and local-channel equivalence}\label{sec:statements}

This appendix fixes the lattice conventions, coupling family, and phase-equivalence definition used in the analytical derivations and numerical calculations.
\subsection{Four-state model and equilibrium ensemble}
We use a periodic cubic lattice with $N=L^3$ vertices and $n=3N$ links, for even $L$. Each positively oriented link carries a label $a_e\in\{0,1,2,3\}$. Write $a_e=r_e+2t_e$, with $r_e,t_e\in\Z_2$, and set $Z_e=i^{a_e}$ and $Z_{t,e}=(-1)^{t_e}$. Whenever an integer curl is used, $r_e,t_e$ denote their canonical representatives $0,1$, rather than a curl already reduced modulo two. The oriented plaquette sum is
\[
 (da)_{x,\mu\nu}=a_{x,\mu}+a_{x+\hat\mu,\nu}-a_{x+\hat\nu,\mu}-a_{x,\nu}.
\]
Define the cyclic flux $B_p=i^{(da)_p}$ and the binary fluxes $(B_p)^2=(-1)^{(dr)_p}$ and $B_p^t=(-1)^{(dt)_p}$. Here $\operatorname{Re}B_p=(B_p+B_p^\dagger)/2$ and $\operatorname{Re}Z_e=(Z_e+Z_e^\dagger)/2$.

\subsubsection{Three zero-field reference ensembles}\label{sec:three-flat-references}
For $K\ge J>0$, the three reference Hamiltonians and their ground-state conditions on every plaquette are
\[
\begin{aligned}
 H_{\Z_4} &=-\sum_p\bigl[J\operatorname{Re}B_p+K(B_p)^2\bigr],
       & B_p&=1,\\
 H_{\Z_2\times\Z_2} &=-\sum_p\bigl[K(B_p)^2+JB_p^t\bigr],
       & (B_p)^2=B_p^t&=1,\\
 H_{\Z_2} &=-K\sum_p(B_p)^2,
       & (B_p)^2&=1.
\end{aligned}
\]
Each reference ensemble is uniform over all configurations satisfying its conditions, including all winding sectors. In the cyclic reference, the oriented sum of $a_e$ around each plaquette vanishes modulo four. In the two-binary reference, the sums of $r_e$ and $t_e$ each vanish modulo two. The two flat fields are independent, each with its own winding labels. In the parity-only reference only $r_e$ is constrained. The upper bits are independent fair bits with product law $\tau_t$, independent of the flat parity field. We denote this ensemble by $\rho_{\Z_2,\flat}\otimes\tau_t$. Table~\ref{tab:profiles} gives the winding profiles.

\subsubsection*{Interpolation and field}
Varying the cyclic and upper-bit couplings independently and applying a uniform field $h\ge0$ gives
\begin{equation}
 H(A,D,h)=-\sum_p\left[A\operatorname{Re}B_p+K(B_p)^2+DB_p^t\right]
              -h\sum_e\operatorname{Re}Z_e.\label{eq:coupling-family}
\end{equation}
The smooth path is $H(s,h)=H(A(s),D(s),h)$ with
\begin{equation}
 A(s)=J\left[1-\sin\frac{\pi s}{2}\right],\qquad
 D(s)=J\left[1-\cos\frac{\pi s}{2}\right],\qquad 0\le s\le1.
 \label{new:H}
\end{equation}
At zero field $H_0(s)=H(s,0)$ connects $H_{\Z_4}$ at $s=0$ to $H_{\Z_2\times\Z_2}$ at $s=1$. The parity-only reference lies off this path. The parity interaction of strength $K$ is present throughout. In the interior, $A(s)$ and $D(s)$ constrain the same four link values, and at $s=1/2$ both equal $J(1-1/\sqrt2)$.

At temperature $T>0$ each configuration has Boltzmann weight $e^{-\beta H}$, with $k_{\rm B}=1$ and $\beta=1/T$. We sum over every link configuration and count gauge-related assignments as distinct physical records. The Gibbs sum imposes no flatness or winding-sector constraint and has no additional vertex interaction. The couplings $A,D,K,J,h$ have units of energy and $s$ is dimensionless. The simulations set $K=2,J=1$ and measure temperature and field in units of $J$.

\subsection{What defines a phase here}
We compare families of complete equilibrium distributions as $L$ grows, with temperature and couplings fixed. Throughout the classical sections, $\rho$ denotes a probability law, and
\[
 \TV(P,Q)=\tfrac12\sum_a|P(a)-Q(a)|=\tfrac12\|P-Q\|_1.
\]
\begin{definition}[Classical local-channel equivalence]\label{def:channels}
A permitted channel is a circuit of local stochastic updates whose block diameter and depth grow at most as fixed powers of $\log L$. Auxiliary variables are initially independent of one another and of the input. Communication occurs only through the circuit. There is no postselection, external shared randomness or symmetry restriction. Two families belong to the same phase if channels in both directions reproduce the target distribution with total-variation error tending to zero as $L\to\infty$.
\end{definition}
The resulting causal radius is $\operatorname{polylog}L=o(L)$. The restriction concerns spatial propagation: arbitrary computation within a permitted block is allowed, and finite work-register dimensions may grow with $L$. The total-variation criterion compares complete distributions, including winding-sector probabilities. Conditioning a flat reference on a holonomy gives a different input family even when fixed-small-region statistics agree. The classification does not refer to relaxation under a specified microscopic dynamics.

\paragraph{Notation summary.}
The table below collects the shared symbols used across the main body and appendices.

\begin{center}
\small
\renewcommand{\arraystretch}{1.15}
\begin{tabularx}{\linewidth}{@{}>{\raggedright\arraybackslash\leavevmode}p{.30\linewidth}>{\raggedright\arraybackslash\leavevmode}X@{}}
\toprule
Symbol & Meaning\\
\midrule
$L$, $N=L^3$, $n=3L^3$ & Even periodic cubic lattice side, vertices, and links/plaquettes.\\
$a_e=r_e+2t_e$ & Four-state link label ($r_e,t_e\in\{0,1\}$) with $Z_e=i^{a_e}$ and $Z_{t,e}=(-1)^{t_e}$.\\
$B_p$, $(B_p)^2$, $B_p^t$ & Cyclic, parity, and upper-bit plaquette products with $\operatorname{Re}B_p=(B_p+B_p^\dagger)/2$, $\operatorname{Re}Z_e=(Z_e+Z_e^\dagger)/2$.\\
$H_{\mathrm{ref}}$, $H(A,D,h)$, $H_0(s)$ & General plaquette reference, coupling family in a field, and zero-field interpolation $H_0(s)=H(A(s),D(s),0)$.\\
$\rho_L$, $\rho_{T,g,L}$, $\rho_{G,\flat,L}$ & Equilibrium Gibbs laws (families $\rho,\rho_{T,g}$) and uniform flat $G$-gauge reference ($\rho_{G,\flat}$), summing over all winding sectors.\\
$I(X;Y)$, $\mathcal I_4(A;B)_{\rho_L}$, $\mathcal I_4^{(m)}$ & Mutual information (in nats, using $\ln$), four-label regional optimum, and winding-$m$ spatial invariant.\\
$A_{L,\epsilon}^{(m)},B_{L,\epsilon}^{(m)}$, $A^{(m)},B^{(m)}$ & Growing winding-$m$ tubes of relative width $\epsilon$ and their finite-lattice numerical supports.\\
$\Delta$, $gV$, $B$, $a_*$ & Positive lower bound $\Delta$ on the cost of any nonzero flux, local perturbation $gV$, and stability thresholds ($\Delta/T>B$, $|g|/T<a_*$).\\
$\epsilon$, $\varepsilon$ & Tube-width ratio ($\epsilon$) versus target error tolerance or small expansion parameter ($\varepsilon$).\\
$\widetilde{\mathcal I}_4^{(m)}$, $C_{\rm site}$, $D_v$, $M_L$ & Numerical max-reader estimate, complete-energy heat capacity per site, six-link pattern indicator, and staggered order parameter.\\
\bottomrule
\end{tabularx}
\end{center}

\FloatBarrier

\section{The mutual-information invariant}\label{sec:winding}
Long-range mutual information probes correlations between separated regions~\cite{LRMI}. Watanabe studied the connected correlation of two locally decoded winding Wilson loops and defined a phase invariant by optimizing over observables and recovery channels~\cite{WatanabeInvariant}. Here we define the mutual information of a chosen pair of readers, maximize it within two regions, and take its spatial limit to obtain a phase invariant.

\subsection{From thermal measurements to a phase invariant}\label{sec:mi-experiment}
Consider a classical system with finite-valued spins $\sigma=\{\sigma_i\}$ on a lattice of size $L$. Its equilibrium probability at temperature $T>0$ is
\begin{equation}
 \rho_L(\sigma)=\frac{e^{-H_L(\sigma)/T}}{Z_L},\qquad
 Z_L=\sum_\sigma e^{-H_L(\sigma)/T},
 \label{eq:mi-gibbs}
\end{equation}
with $k_{\rm B}=1$. Alice records all spins in region $A$, and Bob records those in a disjoint region $B$ of the same sampled configuration. Their records $\Sigma_A,\Sigma_B$ are random variables. For the four-label invariant, each applies a fixed function, called a reader, to report one of at most four labels:
\begin{equation}
 X=f_A(\Sigma_A),\qquad Y=f_B(\Sigma_B).
 \label{eq:mi-reports}
\end{equation}
The functions may differ between regions, but each rule is fixed across samples. The joint probabilities follow from the ensemble and these functions:
\begin{equation}
 p_{xy}=\sum_\sigma\rho_L(\sigma)
 \one\{f_A(\sigma_A)=x\}\one\{f_B(\sigma_B)=y\},\qquad
 p_x=\sum_y p_{xy},\quad p_y=\sum_x p_{xy}.
 \label{eq:mi-joint-law}
\end{equation}
Here $\one\{\cdots\}$ is one when its condition holds and zero otherwise. Reports are formed without communication or externally shared randomness, but independent private randomness is allowed.

The mutual information
\begin{equation}
 I(X;Y)=\sum_{x,y}p_{xy}\ln\frac{p_{xy}}{p_xp_y}
       \label{eq:mi-score}
\end{equation}
measures how much one report reduces uncertainty about the other. Identical uniform four-valued reports share $\ln 4$ nats (two bits), whereas identical constant reports share none, so $0\le I(X;Y)\le\ln4$. To characterize the information extractable with at most four reports per region, define
\begin{equation}
 \mathcal I_4(A;B)_{\rho_L}
 =\max_{f_A,f_B}I\bigl(f_A(\Sigma_A);f_B(\Sigma_B)\bigr).
 \label{eq:mi-regional}
\end{equation}
The maximum includes all functions from the complete records to $\{0,1,2,3\}$. There are finitely many such functions. Optimization follows changes in encoding. Ordinary data processing already gives $I(X;Y)\le I(\Sigma_A;\Sigma_B)$.

A measurement made after a local channel can be reproduced before the channel by processing a slightly larger region. The enlargement includes spins brought across the original boundary. We therefore use growing regions $A_{L,\epsilon},B_{L,\epsilon}$, nested in their relative width $\epsilon$. At fixed small $\epsilon>0$, require separation at least $c_\epsilon L$, with $c_\epsilon>0$, and require any $o(L)$ enlargement to fit eventually inside the corresponding $2\epsilon$ regions. We use the same region family for every ensemble being compared. For an ensemble family $\rho=(\rho_L)_L$, its spatial limit is
\begin{equation}
 \mathcal{I}_4(\rho)=\lim_{\epsilon\downarrow0}\limsup_{L\to\infty}
 \mathcal I_4\bigl(A_{L,\epsilon};B_{L,\epsilon}\bigr)_{\rho_L}.
 \label{eq:Ilimit}
\end{equation}
The two limits have separate roles. First, $L\to\infty$ at fixed $\epsilon$ makes the regions wide and far apart in lattice units. The channel's range becomes negligible compared with both their width and separation. Then $\epsilon\downarrow0$ makes them thin relative to the system, removing the change from $\epsilon$ to $2\epsilon$ in the channel comparison.

Temperature, couplings, boundary conditions and ensemble convention stay fixed. Nesting makes the regional maximum nondecreasing in $\epsilon$, so its bound by $\ln4$ ensures the outer limit exists. The inner $\limsup$ allows finite-size values that do not converge.
\begin{lemma}[Monotonicity under local channels]\label{lem:monotone}
For the region families defined above, an allowed conversion
$\rho\to\omega$ implies
$\mathcal I_4(\omega)\le\mathcal I_4(\rho)$.
\end{lemma}

\begingroup\kern0pt 
\begin{proof}
Let $\Phi_L$ be a local channel as in Definition~\ref{def:channels}.
Write $\widetilde\omega_L=\Phi_L(\rho_L)$ for its actual output and
$\omega_L$ for the target ensemble. By assumption, the error on the
whole lattice satisfies
\[
 e_L=\|\widetilde\omega_L-\omega_L\|_1\longrightarrow 0.
\]
We first show how Alice and Bob can reproduce the readings on
$\widetilde\omega_L$ using slightly wider regions of the input.
We then bound the change in mutual information when
$\widetilde\omega_L$ is replaced by $\omega_L$.

\medskip
\noindent\emph{Reproduce the output readings.}
Choose any pair of four-outcome readers on $A_{L,\epsilon}$ and
$B_{L,\epsilon}$. Alice can reproduce her output reading by
running the relevant channel updates on the input spins and
then applying her reader. Tracing the updates backward extends
the region she needs by at most one block diameter per circuit
layer. Since both the block diameter and the number of layers
grow at most as powers of $\log L$, the extra distance is
$r_L=o(L)$. The same holds for Bob.

At fixed $\epsilon>0$, this extra distance is eventually much
smaller than $\epsilon L$. By our choice of region families,
$A_{L,2\epsilon}$ and $B_{L,2\epsilon}$ then contain all the
required input spins and remain disjoint. The two sets of
updates use independent auxiliary variables, so Alice and Bob
can simulate them with private randomness and reproduce the
joint distribution of their reports $X,Y$ on $\widetilde\omega_L$.

Private randomness cannot improve the regional maximum.
Alice's random seed $C$ is independent of the input spins and
Bob's seed, hence of his report $Y$. By the chain rule,
\[
 I(X;Y)\le I((X,C);Y)
 =I(C;Y)+I(X;Y\mid C)
 =I(X;Y\mid C).
\]
The last expression averages over fixed choices of $C$, so
Alice can fix one that does at least as well. Bob can do the
same. Both readers still report at most four labels.

\medskip
\noindent\emph{Bound the effect of conversion error.}
Applying the same output readers to $\widetilde\omega_L$ and
$\omega_L$ gives two joint tables $P$ and $Q$, respectively, at total-variation distance
$u\le e_L/2$, since grouping configurations by their reports
cannot increase this distance.

For a report with $d\ge2$ possible answers, pair draws $R,R'$
from its two distributions by matching their common probability
mass at each answer. The probability $q$ that the draws differ
then equals the total-variation distance between the distributions.

Given $R'$, what remains to be learned about $R$?
First, whether the answers differ. Let $E=1$ if they differ
and $E=0$ if they agree. These two outcomes have probabilities
$q$ and $1-q$, so
\[
 H(E)=-q\ln q-(1-q)\ln(1-q)\equiv h_2(q),
\]
with $0\ln0=0$. Knowing $R'$ can only reduce this uncertainty
on average, so $H(E\mid R')\le h_2(q)$.
Second, if the answers differ, there are $d-1$ alternatives.
If they agree, $R$ is already known. Since $R,R'$ determine
$E$, the chain rule gives
\[
 H(R\mid R')
 =H(E\mid R')+H(R\mid E,R')
 \le h_2(q)+q\ln(d-1).
\]
The same bound holds with $R,R'$ exchanged. It therefore also
bounds $|H(R)-H(R')|$, because
$H(R)-H(R')=H(R\mid R')-H(R'\mid R)$ and both conditional
entropies are nonnegative.

Now use $I(X;Y)=H(X)+H(Y)-H(X,Y)$.
Alice and Bob each have four possible answers, and their
joint report has sixteen. The two marginal distances are
at most $u$, and the joint distance is $u$.
For $0\le q\le u\le1/2$, the entropy bound is nondecreasing
in $q$. We can therefore use $u$ for all three entropies.
Adding their bounds gives
$|I_P(X;Y)-I_Q(X;Y)|\le b_4(u)$, where
\begin{equation}
 \begin{aligned}
 b_4(u)
 &=\underbrace{2\bigl[h_2(u)+u\ln3\bigr]}_
              {\text{two individual reports}}
   +\underbrace{\bigl[h_2(u)+u\ln15\bigr]}_
              {\text{joint report}}\\
 &=3h_2(u)+u(2\ln3+\ln15).
 \end{aligned}
 \label{eq:continuity}
\end{equation}
The bound depends only on the number of possible answers,
however many spins the readers inspect.

\medskip
\noindent\emph{Taking the spatial limits.}
For sufficiently large $L$, we have $u\le e_L/2\le1/2$,
so $b_4(u)\le b_4(e_L/2)$. Both the simulation argument
and the error bound hold for every pair of output readers.
Maximizing over them gives
\begin{equation}
 \mathcal I_4\bigl(A_{L,\epsilon};B_{L,\epsilon}\bigr)_{\omega_L}
 \le
 \mathcal I_4\bigl(A_{L,2\epsilon};B_{L,2\epsilon}\bigr)_{\rho_L}
 +b_4(e_L/2).
 \label{eq:mi-channel-bound}
\end{equation}
First take $\limsup_{L\to\infty}$ at fixed $\epsilon$.
The error term vanishes because $e_L\to0$ and $b_4(u)\to0$
as $u\to0$. Then send $\epsilon\downarrow0$.
Replacing $\epsilon$ by $2\epsilon$ leaves the outer limit
in Eq.~\eqref{eq:Ilimit} unchanged. We conclude that
$\mathcal I_4(\omega)\le\mathcal I_4(\rho)$.
\end{proof}
\par\endgroup
Monotonicity in both directions gives equal invariant values for equivalent phases. Different values therefore distinguish phases. Equality alone leaves equivalence undecided.

\subsection{Flat gauge ensembles and winding information}\label{sec:mi-flat-proof}
Now let the spins $a_e\in G$ live on oriented links of a periodic cubic lattice, where $G$ is a finite Abelian group written additively. Reversing a link changes its sign. A configuration is flat when every oriented plaquette sum vanishes:
\[
 b_p=(da)_p=\sum_{e\in\partial p}\epsilon_{pe}a_e=0,
 \qquad \epsilon_{pe}=\pm1.
\]
The reference is uniform over all flat configurations and all global winding sectors:
\begin{equation}\label{eq:flatstate}
 \rho_{G,\flat,L}(a)=\frac{1}{\mathcal N_{G,L}}\one\{da=0\},
 \qquad \mathcal N_{G,L}=|\{a:da=0\}|.
\end{equation}
Gauge-related configurations remain distinct physical link records. Appendix~\ref{sec:topology} evaluates the normalization.

To construct this ensemble, start with $a_e=0$ on every link. For $\Z_4$, the shift $X_e:a_e\mapsto a_e+1$ applied to links piercing a closed dual surface preserves flatness: the oriented shifts cancel around each plaquette. Use $X_e^{-1}$ for an oppositely oriented crossing. A surface wrapping around the two directions transverse to $x$ changes the sum along a once-winding $x$ loop. Applying its shift $h_x$ times sets this sum to $h_x$. Repeating the operation along $y,z$ sets the other two holonomies. The $4^3$ choices of $\boldsymbol h=(h_x,h_y,h_z)$ give one background $a^{\boldsymbol h}$ in each global sector. The construction extends to finite Abelian $G$ by shifting links by group elements.

The boundary of a dual cube generates the star symmetry at its central vertex. A star at vertex $v$ adds a label $\phi_v$ to incoming links and subtracts it from outgoing links. These shifts change individual spins and can deform the representative surfaces, while their contributions cancel on every closed path. Choose all $\phi_v$ and $h_\mu$ independently and uniformly. Thus the $4^3$ choices for $\Z_4$ count sectors, not all flat configurations. These operations generate a classical probability mixture.
A closed Wilson line, or Wilson loop, reads the oriented group sum
\begin{equation}
 f_\gamma(a)=\sum_{e\in\gamma}\epsilon_ea_e\in G.
 \label{eq:mi-wilson-holonomy}
\end{equation}
For $G=\Z_q$, with fixed group order $q$, the usual Wilson value $W_\gamma=\exp[2\pi i f_\gamma(a)/q]$ contains the same information. Moving the path across a plaquette changes its sum by that plaquette's flux. Flatness therefore makes the readout depend only on winding: a once-winding path along $x$ measures a holonomy $h_x$. The three holonomies $h_x,h_y,h_z$ are independent and uniform in the full flat ensemble.

\begin{figure}[!htbp]
\centering
\includegraphics[width=0.72\textwidth]{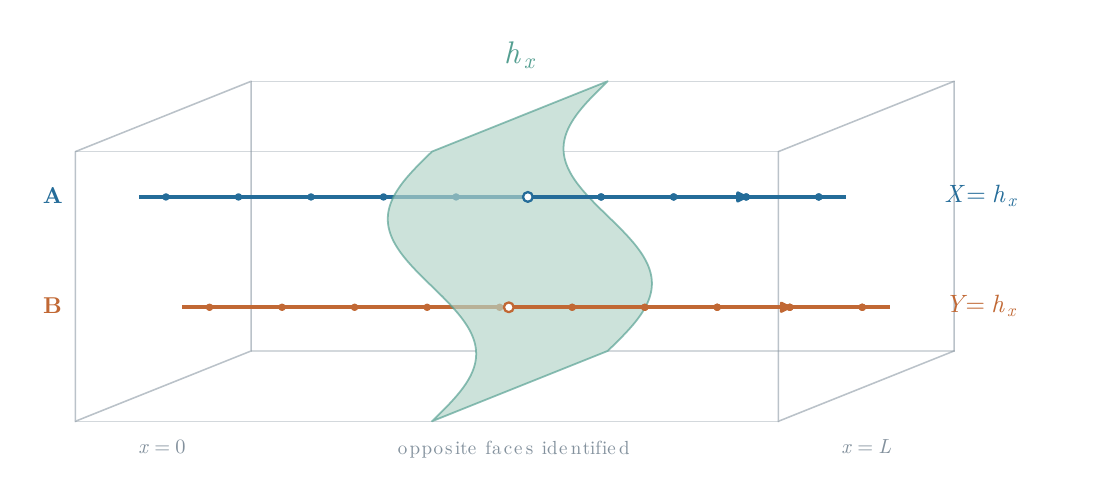}
\caption{Two winding paths reading the same holonomy. Opposite faces of the box are identified. The green surface represents a wrapping dual sheet with group weight $h_x$. Both paths have oriented intersection number one with this sheet, giving $X=Y=h_x$. Dots indicate measured links schematically. Local vertex shifts may deform the sheet without changing these closed-path readouts.}
\label{fig:s2-wrapping-sheet}
\end{figure}

Figure~\ref{fig:s2-wrapping-sheet} represents $h_x$ by a dual sheet of group weight $h_x$ wrapping around the two transverse directions. A closed path reads its oriented intersections with this sheet, weighted by $h_x$. Local vertex contributions cancel. Because local vertex shifts deform this sheet without changing closed-path sums, both paths have oriented intersection number one with this sheet and report the same fluctuating label $h_x$.

\FloatBarrier

When both Wilson readers report the full holonomy on their once-winding tubes, each uses $|G|$ labels and returns the same $h_x$. Its uniform distribution gives
\begin{equation}
 p_{xy}=\frac1{|G|}\one\{x=y\},\qquad
 p_x=p_y=\frac1{|G|},\qquad I(X;Y)=\ln|G|.
 \label{eq:mi-once-table}
\end{equation}
Only the $|G|$ diagonal pairs contribute: each contributes $|G|^{-1}\ln|G|$. For $\Z_4$, the shared label carries two bits even though $\langle W_A\rangle=\langle W_B\rangle=0$. This proves what the Wilson reader obtains. To establish the maximum, we must also bound what any reader of the complete records can obtain.

\emph{Winding tubes.} Choose two connected, vertex-disjoint tubes $A$ and $B$. Each contains an embedded core that winds $m\ge1$ times along $x$. Every closed path in either tube has winding $(\ell m,0,0)$ for some integer $\ell$. For $m=2$, the core closes after its second turn and the tube contains no once-winding shortcut that could reveal $h_x$ (Fig.~\ref{fig:composition}(b)). Stopping after one passage along $x$ leaves an open path between distinct transverse positions, whose link sum is randomized by independent vertex shifts at its endpoints. Take the tubes to have width of order $\epsilon L$ and separation proportional to $L$. We denote the spatial invariant of Eq.~\eqref{eq:Ilimit} for this family by $\mathcal I_4^{(m)}$.

\begin{theorem}[Information in flat winding regions]\label{thm:flatinfo}
For the full uniform flat ensemble with $|mG|\le 4$, the winding tubes above satisfy
\begin{equation}
 \mathcal I_4(A;B)_{\rho_{G,\flat,L}}
 =\mathcal I_4^{(m)}(\rho_{G,\flat})=\ln|mG|,
 \qquad mG=\{mh:h\in G\}.
 \label{eq:flatinfo}
\end{equation}
\end{theorem}
\begingroup\kern0pt 
\begin{proof}
Write $K_{\rm loop}=mh_x$. The Wilson sum around either tube
core equals $K_{\rm loop}$. We show that once this label is
known, the two tubes share no further information.

First fix all three holonomies $\boldsymbol h=(h_x,h_y,h_z)$.
Choose a flat background $a^{\boldsymbol h}$ in this sector.
As explained above, we sample the sector uniformly by setting
\[
 a_{uv}=a^{\boldsymbol h}_{uv}+\phi_v-\phi_u
\]
on each oriented link $u\to v$, with independent uniform
$\phi_v\in G$. The tubes have no vertices in common, so their
spin records are independent at fixed $\boldsymbol h$.

Compare two sectors with the same $mh_x=k$. Every closed path
in either tube has winding $(\ell m,0,0)$ for some integer
$\ell$. By flatness, its link sum is $\ell k$ in both sectors.
The difference $\delta a$ between the two backgrounds therefore
sums to zero around every closed path in the tube.

Starting at a fixed vertex in the tube, sum $\delta a$ along
a path to $v$ and call the result $\psi_v$. Any two such paths
give the same sum, since following one out and the other back
forms a closed path. Hence $\delta a_{uv}=\psi_v-\psi_u$.
Changing backgrounds thus amounts to replacing each $\phi_v$
by $\phi_v+\psi_v$, which leaves the vertex variables
independent and uniform.

Consequently, every sector with the same $k$ gives the same
distribution of spin records in each tube. Averaging over
these sectors leaves their product unchanged,
\begin{equation}
 P(\sigma_A,\sigma_B\mid k)
 =P(\sigma_A\mid k)\,P(\sigma_B\mid k).
 \label{eq:mi-record-probabilities}
\end{equation}

Any regional reports $X,Y$ are therefore independent given
$K_{\rm loop}$. By the chain rule,
\[
 I(X;Y)\le I(X;K_{\rm loop})+I(X;Y\mid K_{\rm loop})
 =I(X;K_{\rm loop})\le H(K_{\rm loop}).
\]
Since $h_x$ is uniform and every $k\in mG$ has the same
number of preimages under $h\mapsto mh$, we have
$H(K_{\rm loop})=\ln|mG|$.

The Wilson readers report $X=Y=K_{\rm loop}$ and attain
this bound. Their answers fit in four labels because
$|mG|\le4$. Equality holds at every admissible $L,\epsilon$
and therefore also in the spatial limit.
\end{proof}
\par\endgroup

For twice winding, $2\Z_4=\{0,2\}$ leaves one shared bit, while $2(\Z_2\times\Z_2)=\{(0,0)\}$ leaves zero (Table~\ref{tab:profiles}). For separated contractible regions every closed-path sum vanishes, so the same independence argument gives $\mathcal I_4^{(0)}=0$ for these references.

\begin{table}[htbp]\centering
\begin{tabular}{lccc}
\toprule
Reference ensemble & $\mathcal{I}_4^{(1)}/\ln2$ & $\mathcal{I}_4^{(2)}/\ln2$ & $\mathcal{I}_4^{(0)}/\ln2$\\
\midrule
Full flat $\Z_4$ & 2 & 1 & 0\\
Full flat $\Z_2$ with independent local bits & 1 & 0 & 0\\
Full flat $\Z_2\times\Z_2$ & 2 & 0 & 0\\
Product & 0 & 0 & 0\\
\bottomrule
\end{tabular}
\caption{Information profiles in bits. The entries are optimized values in the ordered geometric limits of Eq.~\eqref{eq:Ilimit}. Two-way conversion transfers them to the thermal regions proved in Appendix~\ref{sec:expansion}. Appendix~\ref{sec:mi-numerics} explains this transfer and its relation to numerical measurements.}\label{tab:profiles}
\end{table}
\FloatBarrier

\subsection{Thermal fluctuations, decoding and numerical measurement}\label{sec:mi-numerics}
\begin{figure}[!htbp]
\centering
\includegraphics[width=0.82\textwidth]{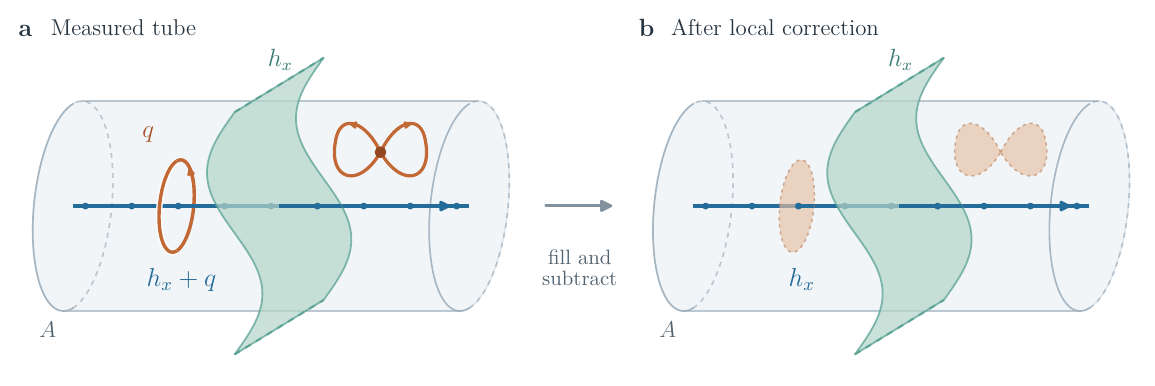}
\caption{Local decoding inside the measured tube. (a) The loop of charge $q$ threads the blue core once, giving $h_x+q$ in the indicated orientation. Two unit-flux loops meet at a four-valent vertex above the core. (b) Subtracting the pale local fillings inside $A$ restores $h_x$. The blue line is muted behind the green wrapping sheet and the pierced filling disk, and returns to full color at each crossing.}
\label{fig:s2-tube-decoding}
\end{figure}

At positive temperature, a bare Wilson loop depends on its path. Nonzero plaquette flux forms conserved currents on the dual lattice, including loops and junctions (Fig.~\ref{fig:s2-tube-decoding}). A defect loop contributes its flux to the Wilson reading once per signed crossing of a filling surface by the core. To correct the reading, the decoder uses the links in a thickened tube to identify small defect components and find local surfaces that fill them. Each surface assigns a signed correction to the links that pierce it. Subtracting these corrections before summing along the core defines a particular reader.

\FloatBarrier

Appendix~\ref{sec:expansion} controls this procedure in a dilute-defect regime. In the stability window of Theorem~\ref{thm:thermal}, local channels with polylogarithmic causal radius provide both decoding and thermal reconstruction:
\begin{equation}
 \begin{aligned}
 e_D(L)&:=\|\mathcal D_L(\rho_L)-\rho_{G,\flat,L}\|_1\longrightarrow0,\\
 e_E(L)&:=\|\mathcal E_L(\rho_{G,\flat,L})-\rho_L\|_1\longrightarrow0.
 \end{aligned}
 \label{eq:mi-two-errors}
\end{equation}

Decoding constructs a reader that extracts the reference information, while reconstruction bounds every thermal reader from above. These two bounds together determine the invariant.

\begingroup
Let $v_m=\ln|mG|$, with $|mG|\le4$. Fix a sufficiently small
$\epsilon>0$ and take $L$ large enough that the reach of both
channels is much smaller than $\epsilon L$.

\emph{Lower bound.}
Alice and Bob each apply the decoder $\mathcal D_L$ and read
the Wilson loop along the core of an inner tube of width
$\epsilon L/2$.
If a residual defect puts this loop sum outside $mG$, the reader reports $0\in mG$.
All the thermal spins needed for this procedure
lie inside their respective tubes of width $\epsilon L$.
In the uniform flat ensemble, the two Wilson readings share
$v_m$ by Theorem~\ref{thm:flatinfo}. By the continuity bound
in Eq.~\eqref{eq:continuity}, the decoded readings therefore
share at least $v_m-b_4(e_D(L)/2)$.

\emph{Upper bound.}
Choose any pair of four-outcome readers on the thermal tubes
of width $\epsilon L$. Starting with flat tubes of width
$2\epsilon L$, Alice and Bob can each simulate the relevant
updates of the reconstruction channel $\mathcal E_L$ and
then apply their chosen reader. This gives a pair of readers
on the wider flat tubes, so their reports share at most $v_m$
by Theorem~\ref{thm:flatinfo}. By Eq.~\eqref{eq:continuity},
the same readers on the true thermal ensemble can share
at most $b_4(e_E(L)/2)$ more.

The decoded Wilson readers give the lower bound, and the
upper bound holds for every pair of readers. Hence
\begin{equation}
 v_m-b_4(e_D(L)/2)
 \le
 \mathcal I_4\bigl(A_{L,\epsilon}^{(m)};B_{L,\epsilon}^{(m)}\bigr)_{\rho_L}
 \le
 v_m+b_4(e_E(L)/2).
 \label{eq:mi-decoder-squeeze}
\end{equation}
As $L\to\infty$ at fixed $\epsilon$, both error
terms vanish. The regional maximum and the mutual information
of the decoded Wilson readers therefore both approach $v_m$.
Taking $\epsilon\downarrow0$ gives
$\mathcal I_4^{(m)}(\rho)=v_m$, attained in the spatial limit
by decoding followed by a Wilson-loop measurement.
\par\endgroup

\begin{corollary}[Thermal obstruction]\label{cor:obstruction}
Under Theorem~\ref{thm:thermal}, including separate permitted classical perturbations, the cyclic and two-binary families have $\mathcal{I}_4^{(2)}=\ln2$ and $0$, respectively. An allowed local channel cannot convert the two-binary family into the cyclic family with vanishing whole-distribution error.
\end{corollary}
In our numerical simulations, fixed cyclic and product-binary readers are applied to the same configurations, with twice-winding reports measured on their own supports rather than obtained by doubling once-winding reports. Appendix~\ref{nov:dummy-readers} defines the empirical plug-in estimators, finite reader supports, correction rules and sampling diagnostics.
\FloatBarrier

\subsection{Additivity under stacking}\label{sec:mi-stacking}
\begingroup
Suppose we add an independent, uniform flat $\Z_2$ gauge field
to the $\Z_4$ flat ensemble. Each link now carries two spins.
On a once-winding tube, Alice and Bob can each read the same
pair of holonomies $(h_x,b_x)$, with $h_x\in\Z_4$ and
$b_x\in\Z_2$. The eight pairs are equally likely, so the two
tubes share three bits. A four-outcome reader can report at
most two bits. On a twice-winding tube, the two Wilson sums give
$(2h_x,2b_x)=(2h_x,0)$. The added layer contributes no
twice-winding information. However, with eight outcomes available,
the once- and twice-winding profile therefore changes from
$(2,1)$ to $(3,1)$ bits. Adding the same layer to the
$\Z_2\times\Z_2$ flat ensemble changes $(2,0)$ to $(3,0)$.
The twice-winding distinction survives.

Therefore we need to allow enough labels for stacking more layers.
Let $\mathcal I_d^{(m)}$ be the spatial invariant in
Eq.~\eqref{eq:Ilimit} with at most $d$ answers per tube.
To compare stacks, define
\begin{equation}
 \mathcal I_*^{(m)}(\rho)
 =\sup_{2\le d<\infty}\mathcal I_d^{(m)}(\rho).
 \label{eq:stack-capacity}
\end{equation}
We keep each integer $d$ fixed through both spatial limits
and take the supremum afterward. The proof of
Lemma~\ref{lem:monotone} applies to every fixed $d$, so
$\mathcal I_*^{(m)}$ is also monotone under local channels.

We now show that the information adds.
Let the original ensemble $\rho$ be arbitrary. Add an
independent uniform flat layer with finite Abelian group $H$.
We claim that
\begin{equation}
 \mathcal I_*^{(m)}(\rho\otimes\rho_{H,\flat})
 =\mathcal I_*^{(m)}(\rho)+\ln|mH|.
 \label{eq:stack-addition}
\end{equation}

At fixed $L,\epsilon$, write $M_d(\rho)$ for the largest
mutual information with at most $d$ answers per tube.
In the added layer, both Wilson loops read
$K_{\rm loop}=mh_x^H$, uniform on $d_m=|mH|$ values.

First, let $X,Y$ be optimal reports for the original layer.
Alice and Bob can each append $K_{\rm loop}$ to their report.
Since this label is independent of $(X,Y)$, the chain rule gives
\[
 I\bigl((X,K_{\rm loop});(Y,K_{\rm loop})\bigr)
 = I(X;Y)+H(K_{\rm loop})
 = M_d(\rho)+\ln d_m.
\]
Each combined report uses at most $d\,d_m$ labels.

Could Alice and Bob gain more by processing the two layers
together? Let $X',Y'$ be any $d$-outcome reports from the
stack. Giving both observers $K_{\rm loop}$ along with their
reports can only increase their mutual information, so
\[
 I(X';Y')
 \le H(K_{\rm loop})+I(X';Y'\mid K_{\rm loop}).
\]
For each fixed $K_{\rm loop}=k$, the two flat-layer records
are independent by Eq.~\eqref{eq:mi-record-probabilities}.
They are also independent of the original layer. Alice and
Bob could therefore reproduce these conditional reports
using only their original spins and private randomness.
By Lemma~\ref{lem:monotone}, such randomness cannot improve
the maximum. Hence
$I(X';Y'\mid K_{\rm loop}=k)\le M_d(\rho)$ for every $k$.

Averaging over $k$ and combining the two bounds gives
\[
 M_d(\rho\otimes\rho_{H,\flat})
 \le M_d(\rho)+\ln d_m
 \le M_{d\,d_m}(\rho\otimes\rho_{H,\flat}).
\]
Take both spatial limits at fixed $d$, then the supremum
over $d$. The two outer terms give the same supremum because
$d_m$ is fixed and allowing more labels cannot decrease the
maximum. This proves Eq.~\eqref{eq:stack-addition}.

For the added $\Z_2$ layer, the gain is one bit for odd $m$
and zero for even $m$. Independent fair spins on individual
links add nothing. More generally, if the flat sectors have
size-independent weights and are uniform internally, the
same proof gives a gain of $H(K_{\rm loop})$, which vanishes
for a fixed holonomy.

\emph{Thermal layers.}
The result also holds if the added layer is locally equivalent
to the flat reference, since the conversion channels can act
on that layer alone. For two weakly coupled gauge layers,
Theorem~\ref{thm:thermal} gives the same additive profile
in the stability window of the product group $G\times H$.
A strong constraint can lock the two labels together.
For example, requiring two flat binary fields to agree on
every link leaves only one shared once-winding bit.
The argument above does not establish additivity for two
arbitrary thermal phases.
\par\endgroup

\FloatBarrier

\section{Thermal stability of the reference ensembles}\label{sec:expansion}
Appendix~\ref{sec:winding} computes the information invariant in a uniform flat ensemble. To use that result at positive temperature, we must convert the thermal distribution and the flat distribution into one another by the allowed local operations. Removing flux defects supplies one direction. The reverse channel restores their equilibrium probabilities and the local bias caused by a perturbation. We state the conversion theorem, give the two channels in Eqs.~\eqref{eq:s3-decoder} and~\eqref{eq:s3-encoder}, and derive their consequences for the reference ensembles. Appendix~\ref{app:classical} supplies the detailed estimates.

The full Hamiltonian with perturbation is
\begin{equation}\label{eq:generalH}
 H=H_{\mathrm{ref}}+gV,
\end{equation}
where $H_{\mathrm{ref}}$ sums the energies of the individual plaquettes, and $V=\sum_\alpha v_\alpha$ is a sum of bounded local terms. 
Each perturbing term has $\|v_\alpha\|_\infty\le1$, involves at most $b_0$ links, and has diameter at most $R_0$. Each link belongs to at most $n_0$ terms. The reference energy and these locality bounds are fixed independently of $L$. 

We keep the group $G$ of Appendix~\ref{sec:mi-flat-proof} fixed as $L$ grows. Plaquettes with the same flux $b_p=(da)_p$ have the same reference energy. We set this energy to zero at $b_p=0$ and assume that every nonzero flux costs at least $\Delta>0$. Let $\rho_{T,g,L}$ denote the Gibbs law of $H$.
\begin{theorem}[Classical thermal stability]\label{thm:thermal}
For the fixed reference and locality data above, there exist $B>0$ and $a_*>0$ such that the conditions
\begin{equation}\label{eq:coldwindow}
 \Delta/T>B,\qquad \lambda:=|g|/T<a_*
\end{equation}
\begin{figure}[!t]
\centering
\includegraphics[width=13cm]{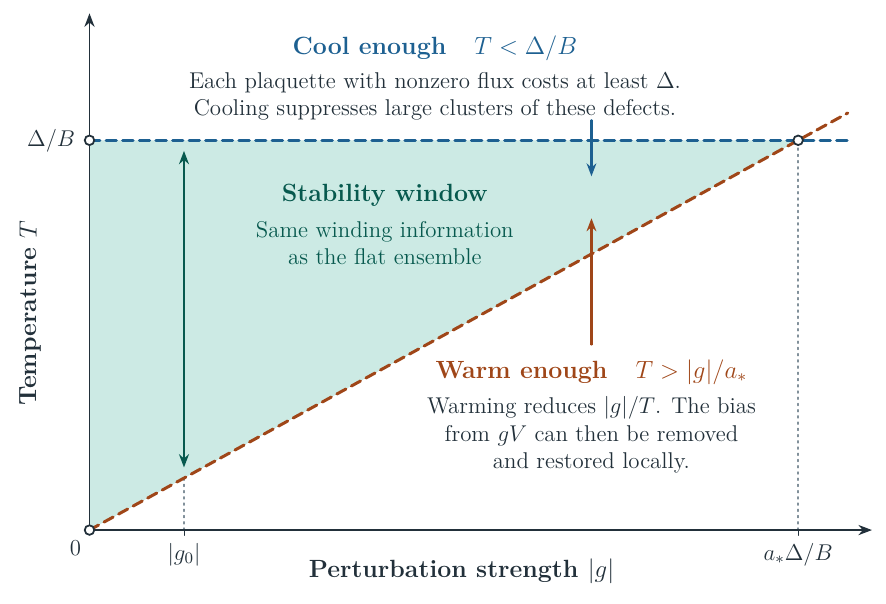}
\caption{Thermal stability of a flat gauge ensemble under a local perturbation. For $H=H_{\mathrm{ref}}+gV$, the shaded region satisfies both conditions in Eq.~\eqref{eq:coldwindow}. Below the blue line, the flux cost $\Delta$ suppresses large defect clusters. Above the orange line, the bias from $gV$ is weak enough to remove and restore locally. In the overlap, local channels convert the thermal and flat ensembles into one another, preserving their winding information. The vertical arrow shows the window $|g_0|/a_*<T<\Delta/B$ at fixed $g_0$. It is nonempty for $|g_0|<a_*\Delta/B$. The dashed lines mark the limits of the sufficient conditions.}\label{fig:stability-window}
\end{figure}
(equivalently $\beta\Delta>B$ and $\beta|g|<a_*$) imply two-way local-channel equivalence of $\rho_{T,g,L}$ and $\rho_{G,\flat,L}$. For every fixed $p>0$, a decoder $\mathcal D_L$ and a reverse channel $\mathcal E_L$ of Definition~\ref{def:channels} can be chosen with
\begin{equation}\label{eq:s3-conversions}
 \begin{split}
 \TV\!\left(\mathcal D_L \rho_{T,g,L},\rho_{G,\flat,L}\right)&\le C_pL^{-p},\\
 \TV\!\left(\mathcal E_L\rho_{G,\flat,L},\rho_{T,g,L}\right)&\le C_pL^{-p}.
 \end{split}
\end{equation}
Circuit constants and powers may depend on $p$ and the fixed couplings. The thresholds $B,a_*$ do not depend on $L$ or $p$.
\end{theorem}
The inequalities give the sufficient temperature window $|g|/a_*<T<\Delta/B$ (Fig.~\ref{fig:stability-window}). The upper bound suppresses large defects, while the lower bound keeps the perturbation weak relative to thermal fluctuations. At fixed nonzero $g$, this window does not reach $T=0$.

The proof builds on the $\Z_2$-gauge conversion of Ref.~\cite{Haruki}, Theorem~1 (see Section~III and Supplementary Section~II of that reference). We use that theorem directly for the $\Z_2$ reference and Theorem~3 of the same reference for additional local bits (Proposition~\ref{prop:spectator}). Appendix~\ref{app:classical} extends the construction to any fixed finite Abelian group, including $\Z_4$ and $\Z_2\times\Z_2$. Combining this extension with the optimal regional bounds of Appendix~\ref{sec:winding} gives the thermal information distinction without a symmetry restriction on the channels. The companion result on analyticity concerns the bulk free energy~\cite{ThermodynamicStability}. The conversion here controls the complete distribution, including the winding labels.

\subsection{Local channels between the thermal and flat ensembles}\label{sec:s3-channels}
Both channels use the same local correction. The small flux loop in Fig.~\ref{fig:s2-tube-decoding} bounds a surface. Subtracting its signed labels from the links that pierce the surface removes the loop. Flux conservation also allows junctions, such as three outgoing labels $1,1,2$ in $\Z_4$. Appendix~\ref{sec:topology} gives a fixed local filling for each such connected defect of size at most $\ell<L/10$. For a flux pattern $b$, let $c_\ell(b)$ be the sum of the fillings of all fully identified components with at most $\ell$ occupied dual links.

\begingroup
At $g=0$ both vertex-shift steps can be omitted. For fixed $b$ on the event $\mathcal G_\ell$ that all defect components have size at most $\ell$, $a=f+c_\ell(b)$ pairs each flat field $f$ with exactly one link configuration of flux $b$. All these configurations have the same reference energy. The corrected field is therefore uniform over all flat configurations, including all winding sectors. Its joint law with the defects factorizes as
\begin{equation}\label{eq:s3-unperturbed-factor}
 \rho_{T,0,L}(b,f\mid\mathcal G_\ell)
 =\rho_{T,0,L}(b\mid\mathcal G_\ell)\,\rho_{G,\flat,L}(f).
\end{equation}
\par\endgroup
A weak perturbation $gV$ can change both the joint probabilities of the defect components and the relative weights within each vertex-shift orbit. The decoder $\mathcal D_L$ averages over the orbit and removes the small defects, while the reverse channel $\mathcal E_L$ samples the defects and restores the conditional orbit weights.

\begin{subequations}\label{eq:s3-flat-coordinate}
\noindent\textbf{Thermal to flat.} Start with a thermal link field $a$. Draw an independent uniform $\eta_v\in G$ at each vertex and add $\eta_v-\eta_u$ to each link $u\to v$. These shifts preserve the flux $b=da$. The decoder then subtracts the local fillings,
\begin{equation}\label{eq:s3-decoder}
 \mathcal D_L:\quad a\longmapsto a+d\eta-c_\ell(b),\qquad b=da.
\end{equation}
On $\mathcal G_\ell$, $dc_\ell(b)=b$ and the output is flat. On other inputs the decoder still removes every small component it can identify.

\noindent\textbf{Flat to thermal.} Start with a field $f$ from the full uniform flat ensemble. Independently of $f$, build a defect pattern from the empty configuration. A small component can be inserted if it shares no vertex with the current pattern. Its insertion rate is the ratio of Gibbs weights in Eq.~\eqref{eq:birthrate}. Each present component is deleted at rate one. These local moves sample the joint law of the retained defects, including their interactions, to the required accuracy (Appendix~\ref{app:sampler}). Add the fillings of the sampled flux $b$ to $f$ to obtain $a_0$. With $a_0$ fixed, draw the vertex shifts $\xi$ by local sweeps, updating each shift with the others held fixed according to Eq.~\eqref{eq:orbit}. The encoder returns
\begin{equation}\label{eq:s3-encoder}
 \mathcal E_L:\quad f\longmapsto a_0+d\xi,\qquad
 a_0=f+c_\ell(b),\qquad Q_{a_0}(\xi)\propto e^{-\beta gV(a_0+d\xi)} .
\end{equation}
\end{subequations}
The winding labels come from the flat input. The defects are sampled afresh, and the final shifts restore the local bias due to $gV$.

Gauge averaging also underlies the stability argument of Ref.~\cite{Thorngren}. For weak $g$, the decoder's uniform shifts average the perturbing weight to $\mathcal A(a)=\mathbb E_\eta e^{-\beta gV(a+d\eta)}$. In a box that does not wind around the torus, two fields with the same flux differ by vertex shifts. Summing their link differences from a fixed vertex gives the shift at the endpoint, independently of the path because the differences sum to zero around every plaquette. A term in $\log\mathcal A$ supported inside such a box therefore depends only on its fluxes. Only contributions reaching around the torus can distinguish windings. Extending the binary estimate of Ref.~\cite{Haruki}, Supplementary Eqs.~(S27)--(S30), Appendix~\ref{app:effective} obtains
\begin{equation}\label{eq:s3-action-overview}
 \log\mathcal A(a)=c_L-U(da)+R_L(a),\qquad
 \|R_L\|_\infty\le C L^3\beta|g|e^{-cL}.
\end{equation}
Here $c_L$ is a constant. The interaction $U$ between fluxes is weak and has exponentially decaying tails. Up to the exponentially small remainder $R_L$, the averaged Gibbs weight depends only on $b$. On $\mathcal G_\ell$ the fixed-flux correspondence then gives the uniform flat law when we subtract the fillings and the averaged thermal law when we add them with their sampled probabilities. The conditional shifts in the encoder restore the original Gibbs weights within each set of fields related by vertex shifts (Appendix~\ref{app:orbit}).

A component of $k$ dual links costs at least $k\Delta$ in reference energy. In the window~\eqref{eq:coldwindow}, choosing $\ell=C_p\log L$ makes the probability of any larger component $O(L^{-p})$ (Appendix~\ref{app:tails}). The local sampling and cutoff estimates in Appendix~\ref{app:completion} give both channels polylogarithmic causal radius and whole-distribution error $O(L^{-p})$ for each fixed $p>0$. By the monotonicity in Appendix~\ref{sec:winding}, the two directions give
\begin{equation}\label{eq:s3-invariant-transfer}
 \mathcal{I}_4^{(m)}(\rho_{G,\flat})\le \mathcal{I}_4^{(m)}(\rho_{T,g})
 \le \mathcal{I}_4^{(m)}(\rho_{G,\flat}).
\end{equation}
The first inequality follows from decoding and the second from reconstruction. Thus the thermal and flat families have the same invariant. For $|mG|\le 4$ its value is $\ln|mG|$ by Theorem~\ref{thm:flatinfo}.

\subsection{Thermal stability of the three gauge references}\label{sec:s3-application}\label{sec:encoded}
For the three references defined in Appendix~\ref{sec:three-flat-references}, write $E_{\mathrm{flux}}(b)$ for the energy of one plaquette with flux $b$ relative to its energy at zero flux. In the cyclic reference ($s=0$), the plaquette flux takes values in $\Z_4$ with energies
\begin{equation}\label{eq:s3-cyclic-endpoint-costs}
 E_{\mathrm{flux}}(0)=0,\qquad E_{\mathrm{flux}}(1)=E_{\mathrm{flux}}(3)=J+2K,\qquad E_{\mathrm{flux}}(2)=2J.
\end{equation}
In the two-binary reference ($s=1$), the flux is a pair $(b_r,b_t)\in\Z_2\times\Z_2$ with energy
\begin{equation}\label{eq:s3-binary-endpoint-costs}
 E_{\mathrm{flux}}(b_r,b_t)=K[1-(-1)^{b_r}]+J[1-(-1)^{b_t}].
\end{equation}
Since $K\ge J>0$, the minimum nonzero flux cost is $2J$ for each of these two references. The individual costs enter the rates for restoring defects in Eq.~\eqref{eq:birthrate}.

\begin{proposition}[Stability of the parity-only reference]\label{prop:spectator}
For the parity-only Hamiltonian of Appendix~\ref{sec:three-flat-references} with any $K>0$, a nonzero parity flux costs $2K$. Add a perturbation $gV(r,t)$ with the locality and norm bounds stated after Eq.~\eqref{eq:generalH}. For sufficiently large $2K/T$ and sufficiently small $|g|/T$, the Gibbs family is two-way locally equivalent to $\rho_{\Z_2,\flat}\otimes\tau_t$, with the error and circuit bounds of Theorem~\ref{thm:thermal}. The perturbation may couple the two fields.
\end{proposition}
\begin{proof}
Apply Theorem~3 of Ref.~\cite{Haruki} (Supplementary Sections~IV.B--C) to the three-dimensional binary gauge field with a two-state variable of zero onsite energy on each link. These variables have the product law $\tau_t$ in the reference, and the theorem permits the stated local couplings.
\end{proof}
In the flat reference, the upper bits add no information shared between the tubes. Two-way conversion therefore transfers the $\Z_2$ winding profile $(1,0)$ bits of Table~\ref{tab:profiles} to the thermal ensemble.

\begin{corollary}[Stability of the two endpoints at a common temperature]\label{cor:endpoint-window}
Fix $K\ge J>0$ and the locality bounds of Theorem~\ref{thm:thermal}. There is a common open temperature interval around some $T_*>0$ in which sufficiently weak local perturbations of the cyclic and two-binary endpoint Hamiltonians preserve two-way local equivalence to their respective flat references.
\end{corollary}
\begin{proof}
Apply the two inequalities of Eq.~\eqref{eq:coldwindow} at each endpoint $i$, with thresholds $B_i,a_i$. Since both flux gaps are $2J$, choose $T_*$ with $2J/T_*>\max_i B_i$. Choose a common bound on the total perturbation strength, including changes in the plaquette couplings, strictly below $T_*\min_i a_i$. Both inequalities then hold throughout an open interval about $T_*$.
\end{proof}

\paragraph{Consequence for local order.}
Consider counting the local six-link pattern in two small boxes far apart on the lattice. If this pattern orders on one sublattice, the translation-symmetric ensemble samples states favoring either the even or the odd sublattice. Within one sample, counts in both boxes tend to favor the same sublattice.

Now start from a flat reference and reconstruct a thermal sample. To measure the spins in each box, we need only the flat input in a box enlarged by the range of the reconstruction and the local randomness used there. At large separation the enlarged boxes are disjoint and contractible. Their flat records are independent, even though two winding tubes can read the same holonomy (Fig.~\ref{fig:s2-wrapping-sheet}). The reconstruction thus gives a bound on the fluctuations of any spatial average of bounded local observables.

\begin{corollary}[No fluctuating local order label]\label{new:noorder}\label{new:reverse}
Let $\rho_L$ be a thermal law reconstructed above from the full flat reference, including independent local bits when present. Let the reconstruction have causal radius $R_L=\operatorname{polylog}L$ and total-variation error $\varepsilon_L\to0$. For real local functions $O_x$ with $|O_x|\le1$, fixed support radius $r_0$, and real weights $|f_x|\le1$,
\begin{equation}\label{new:variance}
 \operatorname{Var}_{\rho_L}\!\left(\frac1{L^3}\sum_x f_xO_x\right)
 \le C\frac{(R_L+r_0)^3}{L^3}+6\varepsilon_L\longrightarrow0.
\end{equation}
The optimized information between macroscopically separated contractible regions also vanishes: $\mathcal{I}_4^{(0)}=0$.
\end{corollary}
\begin{proof}
The regional probability law derived in Appendix~\ref{sec:winding} factorizes on vertex-disjoint contractible balls because their loop labels are constant. Additional free local bits preserve this independence.

For sufficiently separated $O_x,O_y$, their backward causal regions lie in disjoint contractible balls. Their input records and circuit randomness are independent, so their covariance in the reconstructed law is zero. Total-variation error $\varepsilon_L$ changes the joint expectation by at most $2\varepsilon_L$ and the product of means by at most $4\varepsilon_L$. Only $O(L^3(R_L+r_0)^3)$ pairs are too close for this argument. Bounding those covariances by a constant proves Eq.~\eqref{new:variance}. For separated contractible readers, the same independence and the fixed-output continuity bound in Appendix~\ref{sec:winding} give $\mathcal{I}_4^{(0)}=0$, uniformly over readers and after the stated geometric limits.
\end{proof}

A canonical mixture of branches with nonvanishing weights and distinct macroscopic averages of local observables would retain a nonzero variance, and is therefore excluded. Explicit polarization is allowed. A manually selected ordered branch is a different ensemble. The corollary neither prohibits nonlocal dual order nor proves a volume-uniform exponential correlation length.

At the zero-field midpoint a one-site translation reverses the sign of the staggered pattern density $M_L$, so $\langle M_L\rangle=0$ in the translation-symmetric ensemble. A nonzero limiting $\langle M_L^2\rangle$ would therefore exclude reconstruction from any of the three flat references. Appendix~\ref{sec:arc-results} tests this second moment at finite sizes (Fig.~\ref{arcnew:fig:m2}).

\subsection{The high-temperature product reference}
\begin{proposition}[Classical high-temperature window]\label{prop:hot}
For a classical finite-range Hamiltonian $H=\sum_X h_X$ on a fixed finite local alphabet, a sufficiently small dimensionless interaction bound, as specified in Eq.~\eqref{eq:HT}, gives local-channel equivalence to a product state. These statements apply to all the four-state models above, with weak or strong gauge breaking provided the total high-temperature interaction bound holds.
\end{proposition}
\begin{proof}
One sufficient mixing condition is
\begin{equation}\label{eq:HT}
 \vartheta:=2\beta\sup_{L,i}\sum_{X\ni i}(|X|-1)\norm{h_X}<1.
\end{equation}
As in Eq.~\eqref{eq:orbitinfluence}, the single-site heat-bath influence $c_{ij}\le2\beta\sum_{X\ni i,j}\norm{h_X}$ has row and column sums at most $\vartheta$, so rate-one maximal coupling contracts the expected Hamming distance at rate at least $1-\vartheta$ and reaches whole-state error $\eps$ in time $O(\log(n/\eps))$. Appendix~\ref{app:circuits}, with fixed event range, gives a local preparation circuit, while discarding the input and preparing a product state supplies the reverse channel.
\end{proof}

\FloatBarrier

\section{Thermal phases along the interpolation}
\subsection{Zero-field channel bounds}\label{new:diagram}
\begin{figure}[!ht]\centering
\includegraphics[width=.72\linewidth]{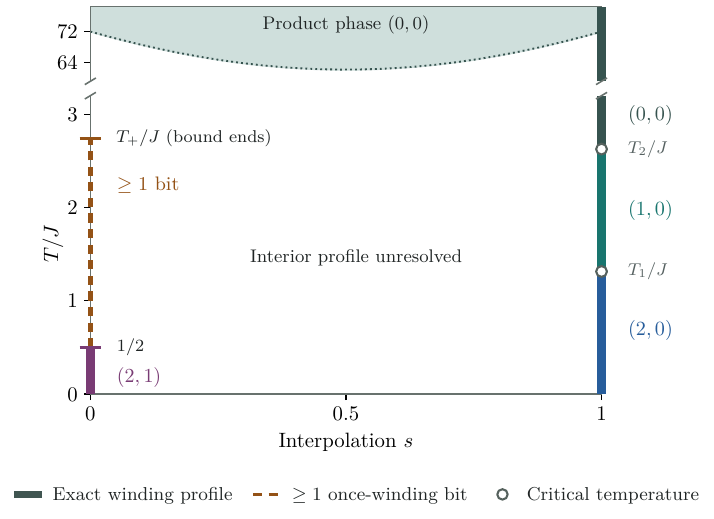}
\caption{Analytical bounds on the zero-field winding profile at $K=2J$.
Solid endpoint segments give exact profiles. The brown dashes at $s=0$ guarantee at least one once-winding bit. At $s=0$ the short bars end the proofs of the cyclic profile ($T\le J/2$) and the parity bound ($T<T_+$). Open circles mark the two critical temperatures at $s=1$, where the full profiles remain open. Shading above the axis break gives the sufficient product condition $T>24[K+A(s)+D(s)]$ from Eq.~\eqref{eq:HT}.}\label{fig:channel-map}
\end{figure}

At $K=2J$ the zero-field interpolation, including its endpoints, realizes at least four channel phases. Figure~\ref{fig:channel-map} gives the analytical bounds. Ordered pairs give the optimized once- and twice-winding information $(\mathcal I_4^{(1)},\mathcal I_4^{(2)})/\ln 2$ in bits. The once-winding measurement at $L=8$ appears in Fig.~\ref{fig:once-winding-map}.

At $s=1$ the two independent binary fields have critical temperatures $T_1=J/\kappa_c$ and $T_2=K/\kappa_c$, where $\kappa_c$ is the cubic binary gauge critical coupling~\cite{Ferrenberg,Wegner}. Below, between and above these temperatures the exact profiles are $(2,0)$, $(1,0)$ and $(0,0)$, respectively (Appendix~\ref{app:map-bounds}). The binary layer with coupling $K$ supplies the intervening bit and still gives a one-bit lower bound at $T_1$. At $s=0$ the cold cyclic profile is $(2,1)$. Decoding guarantees a parity bit for $T<T_+$. The full profile for $T_1<T<T_2$ on this edge remains open.

All four reference phases have $\mathcal I_4^{(0)}=0$. Persistent sublattice order at the midpoint would distinguish a further phase (Corollary~\ref{new:noorder} and Appendix~\ref{sec:arc-results}).

\clearpage

\subsection{Thermal windows in a uniform field}\label{new:field}
\noindent\textbf{Low temperature.} A uniform field $h>0$ breaks the common gauge transformation $a\mapsto a+2d\chi$ and preserves translation. Along the entire interpolation, $a_e=0$ on every link minimizes every plaquette term and uniquely minimizes the field energy. A configuration with $k$ nonzero links costs at least $kh$ above this ground state. Connect nonzero links that share a plaquette. Distinct components have additive excess energies. If at most $A_0^k$ connected supports of $k$ links contain a given link, the three nonzero labels per link bound their total activity by $q^k$, with $q=3A_0e^{-h/T}$. {\kern0pt For sufficiently small $T/h$, the sum $\sum_{k\ge 1}kq^k$ is small, large islands of plaquette-adjacent nonzero links are polynomially rare, and a logarithmic cutoff suffices. The local birth-death component sampler and circuit compilation of Appendices~\ref{app:sampler} and~\ref{app:circuits}, applied to plaquette adjacency, then prepare their equilibrium distribution from the polarized product state with vanishing whole-distribution error.} Discarding the input and preparing the product state gives the reverse channel.

\noindent\textbf{Intermediate temperature.} At both endpoints the flux gap is $2J$ and the field is a local perturbation of strength $h$. For sufficiently weak fixed $h$, there is a common interval where $2J/T$ exceeds both flux thresholds and $h/T$ lies below both perturbation thresholds (Corollary~\ref{cor:endpoint-window}). The two Gibbs families are locally equivalent to their respective flat references there, with profiles $(2,1)$ bits at $s=0$ and $(2,0)$ bits at $s=1$.

\noindent\textbf{High temperature.} For fixed $h>0$ and sufficiently large $T$, the whole interpolation satisfies Eq.~\eqref{eq:HT}, so Proposition~\ref{prop:hot} gives local equivalence to a product state for every $s$.

\FloatBarrier

\section{Numerical evidence and methods}\label{nov:dummy-readers}

Two sets of simulations contribute to the figures. Appendix~\ref{sec:arc-numerics} follows the interpolation in Eq.~\eqref{new:H} and measures local order at its midpoint. Appendix~\ref{sec:endpoint-numerics} compares the two endpoints with and without a field in an independent set of runs. Both use $K=2$, $J=1$ and $k_{\rm B}=1$, with temperature and field in units of $J$.

Each simulation has four independent parallel-tempering runs. Each run evolves one replica (spin configuration) per slot of its own ladder. Each slot specifies the temperature and couplings, and replicas exchange slots within a run. A start is the initial condition for a run. The interpolation campaign uses three sampling protocols. Family A adds an auxiliary branch with modified couplings, Family B uses a finite-temperature ladder ending at $T=4$, and Family C adds a conditional-cluster update and an infinite-temperature slot whose spins are periodically redrawn. The endpoint campaign uses its own temperature ladders.

Figures~\ref{fig:maps}--\ref{fig:interpolationcut} and Figs.~\ref{fig:once-winding-map}--\ref{arcnew:fig:m2} come from the smooth-interpolation campaign (Appendix~\ref{sec:arc-numerics}), whereas Fig.~\ref{fig:thermalwindows} and its zero-field controls (Figs.~\ref{nov:fig:h0C} and~\ref{nov:fig:h0MI}) come from the independent endpoint campaign (Appendix~\ref{sec:endpoint-numerics}). Tables~\ref{arcnew:tab:mapruns}, \ref{tab:smooth-cut-sources} and~\ref{nov:tab:runs} summarize the run lengths per start. The accompanying numerical records give the plotted grids and document the ladder schedules.

Appendices~\ref{sec:arc-results} and~\ref{sec:endpoint-numerics} present the physical finite-size scans and midpoint order measurements first. The finite reader supports, Sweep update rules, parallel-tempering ladders and sampling diagnostics follow each set of results.

\paragraph{Common measurement and estimator.}\label{sec:common-reader-estimator}
In each snapshot, fix the winding number $m$ and take the link records from the two tubes. Run the same cyclic reader on each tube to obtain a pair of labels. Repeat with the product-binary reader on the same records. Both rules are fixed before sampling and each reports one of four values even when flux remains after correction. For reader $g$ and winding $m$, let $I_g^{(m)}$ be the mutual information of the two reports. In run $c$, let $n_{xy,c}$ count the snapshots in which this reader reports $x$ on the first tube and $y$ on the second. The measured joint frequencies are
\begin{equation}
 \widehat p_{xy,c}=\frac{n_{xy,c}}{\sum_{x',y'} n_{x'y',c}}.
 \label{nov:eq:MI}
\end{equation}
Substituting these frequencies and their marginals into Eq.~\eqref{eq:mi-score} gives the estimate for that run $\widehat I_{g,c}^{(m)}$. Pairs with zero counts contribute zero. We average the four run estimates for each reader, then take the larger reader mean for the maps,
\begin{equation}
 \widehat I_g^{(m)}=\frac14\sum_{c=1}^4\widehat I_{g,c}^{(m)},
 \qquad
 \widetilde{\mathcal{I}}_4^{(m)}=\max\{\widehat I_{\mathrm{cyc}}^{(m)},\widehat I_{\mathrm{prod}}^{(m)}\}.
 \label{arcnew:eq:map}
\end{equation}
The scan curves display the two means separately. Computing information before averaging matters because pooling the counts first generally gives a different value. Each run is intended to sample the same equilibrium law. Comparisons across initializations and time windows test this assumption for each observable.

\paragraph{Interpreting the finite-size measurements.}\label{sec:numerical-scope}
For the exact joint probabilities, each prescribed reader obeys $I_g^{(m)}\le\mathcal I_4(A^{(m)};B^{(m)})_{\rho_L}$. A different reader could recover more. The empirical values carry plug-in bias, and selecting the larger estimate can introduce additional bias. The plotted maximum therefore gives no certified lower bound. We display every map cell.

The error bars estimate sampling variation, conditional on representative runs and adequate blocking. Comparing the results with the spatial invariant also requires control of decoding and of how the tube geometry scales with $L$. The limiting profiles in the proved stability windows follow from two-way local conversion. The numerical winding readers do not separately measure $\mathcal{I}_4^{(0)}$ outside the proved regions.

\subsection{Numerical phase diagram and midpoint order}\label{sec:arc-numerics}
\begin{figure}[htbp]\centering
\includegraphics[width=\textwidth,height=.77\textheight,keepaspectratio]{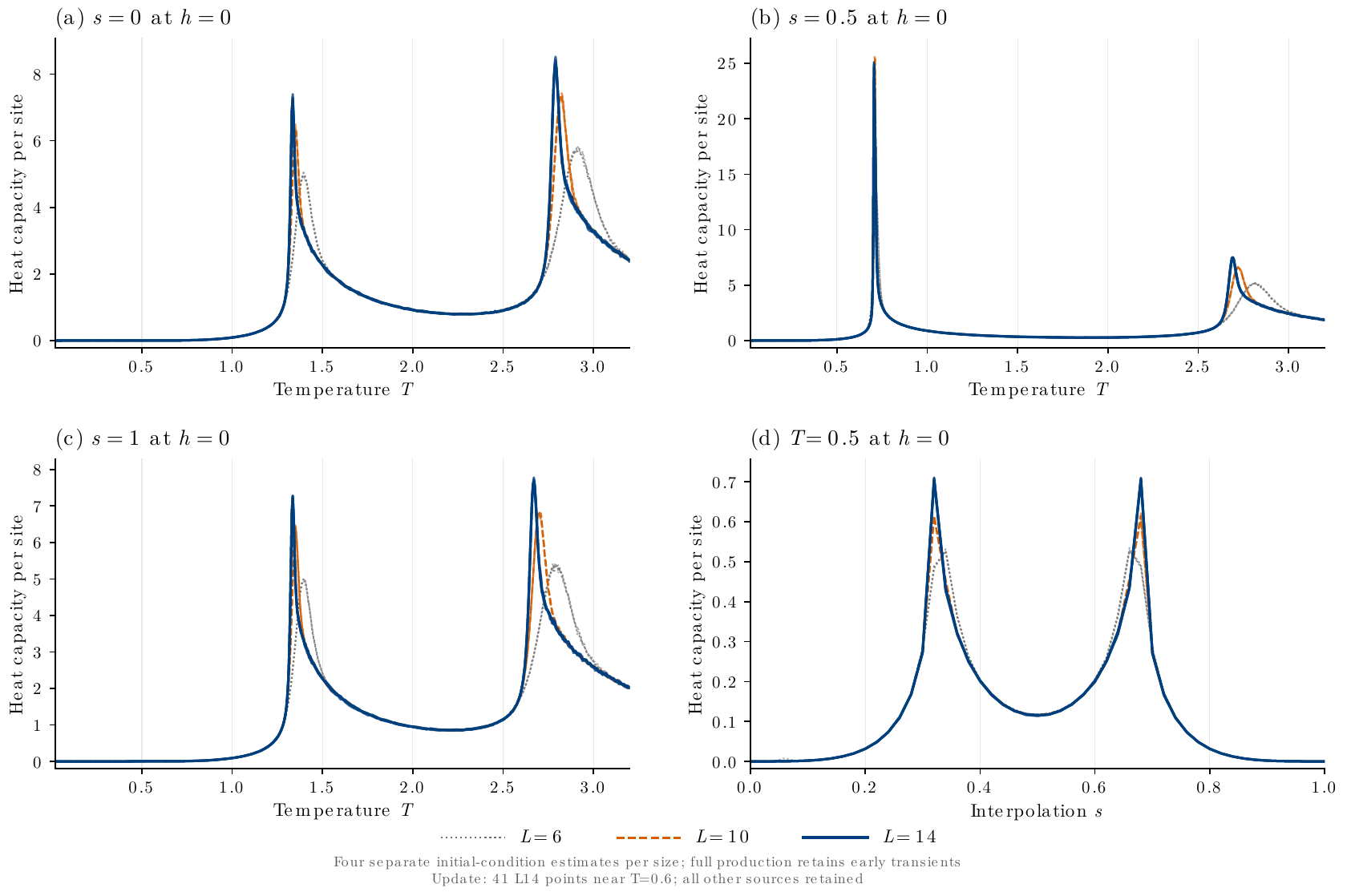}
\caption{Heat capacity per site for the same four zero-field cuts and sizes. The full Hamiltonian variance is normalized by $L^3T^2$. Four initial-condition results are shown separately at each size, without error bars or pooling configurations from different starts. The two endpoint cuts (a,c) appear in Figs.~\ref{fig:zeroendpoints}(c) and~\ref{fig:zeroendpoints}(d) and the fixed-temperature cut (d) in Fig.~\ref{fig:interpolationcut}(b). The central low-temperature peak is not monotonically increasing between $L=10$ and $L=14$. Start-specific grid maxima are given in Table~\ref{arcnew:tab:Cpeaks}.}\label{arcnew:fig:heat}
\end{figure}

This subsection documents the zero-field maps, finite-size cuts, and midpoint order measurements shown in Figs.~\ref{fig:maps}--\ref{fig:interpolationcut} and Figs.~\ref{fig:once-winding-map}--\ref{arcnew:fig:m2}. We present their physical interpretation first, then specify the observables, complete reader supports, sampling and diagnostics. Additional endpoint temperature scans in a field appear in Appendix~\ref{sec:endpoint-numerics}.

\subsubsection{Results and physical interpretation}\label{sec:arc-results}
\begin{figure}[htbp]\centering
\includegraphics[width=\textwidth,height=.77\textheight,keepaspectratio]{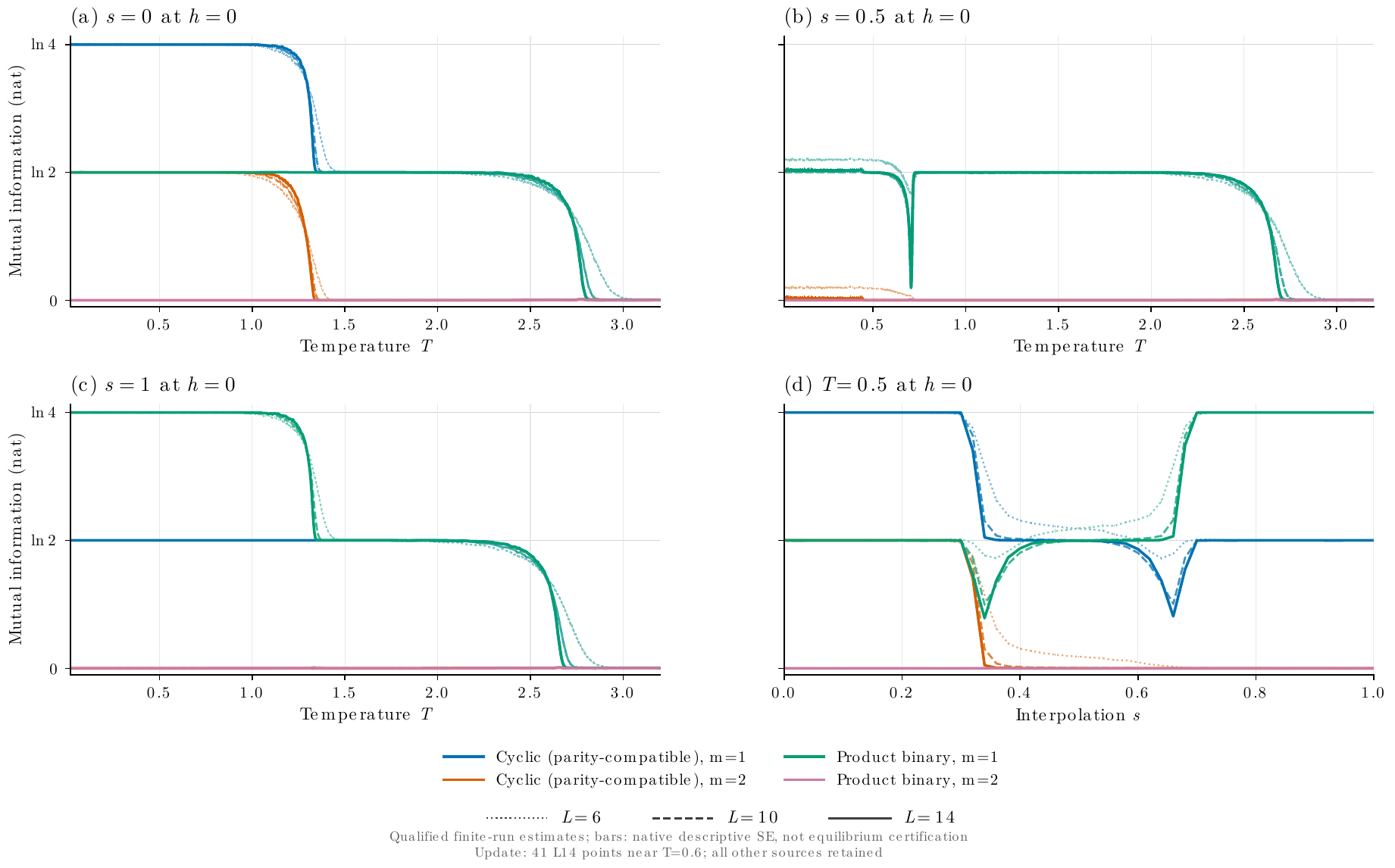}
\caption{Zero-field finite-size comparison of the four prescribed-reader information estimates at $L=6,10,14$: (a) $s=0$, (b) $s=0.5$, (c) $s=1$, and (d) $T=0.5$. All four reader quantities are shown, rather than their map maximum. Each point is the equal-weight mean of four separate-start plug-in estimates, with the estimated sampling standard error, conditional on stationarity and adequate blocking. The $L=14$ midpoint includes the 41-point low-temperature refinement. Connecting lines guide the eye. The two endpoint cuts (a,c) appear in Figs.~\ref{fig:zeroendpoints}(a) and~\ref{fig:zeroendpoints}(b) and the fixed-temperature cut (d) in Fig.~\ref{fig:interpolationcut}(a). The reader supports and decoder depths for each $L$ are listed in Table~\ref{arcnew:tab:geom}.}\label{arcnew:fig:fss}
\end{figure}

\paragraph{Endpoint benchmarks and the role of the reader.}
At $h=0$, the endpoint temperature scans in Fig.~\ref{arcnew:fig:fss}a,c recover the expected low-temperature profiles: approximately two once-winding bits in both cases, with a twice-winding bit on the cyclic side. Comparing the two readers shows why a fixed readout differs from the optimized regional information: at $L=14$, $T=0.5$, the matched reader recovers $1.38620$ nats ($\simeq 2$ bits) at either endpoint, whereas the mismatched reader recovers $0.69320$ nats at $s=0$ and $0.69325$ nats at $s=1$ ($\simeq 1$ bit).

\begin{figure}[!ht]\centering
\includegraphics[width=.68\linewidth]{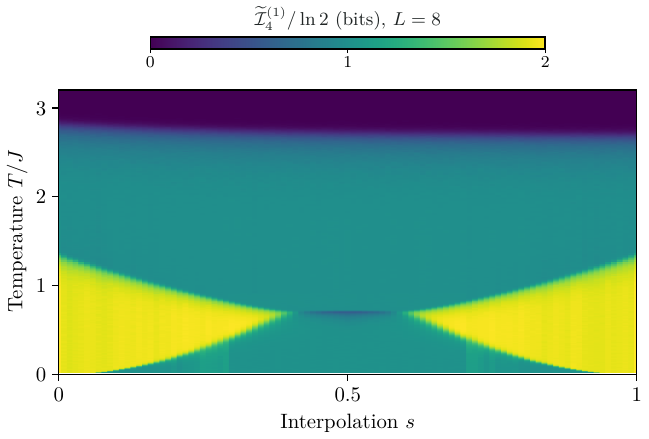}
\caption{Measured once-winding information across the zero-field interpolation. At $K=2$, $J=1$, $h=0$ and $L=8$, each cell shows the larger of the two reader estimates averaged across runs in Fig.~\ref{fig:maps}(a), divided by $\ln 2$ to give bits [Eq.~\eqref{arcnew:eq:map}].}\label{fig:once-winding-map}
\end{figure}

The endpoint temperature scans further show an approximate $2\to1\to0$ progression of the matched once-winding signal. On the cyclic side, the twice-winding bit is lost with the first step. Figure~\ref{fig:maps} takes the larger of the two reader estimates at each point along the interpolation. Figure~\ref{fig:once-winding-map} shows the once-winding estimate in bits. The cuts in Fig.~\ref{arcnew:fig:fss} give the two reader estimates separately.

\begin{figure}[htbp]\centering
\includegraphics[width=\textwidth]{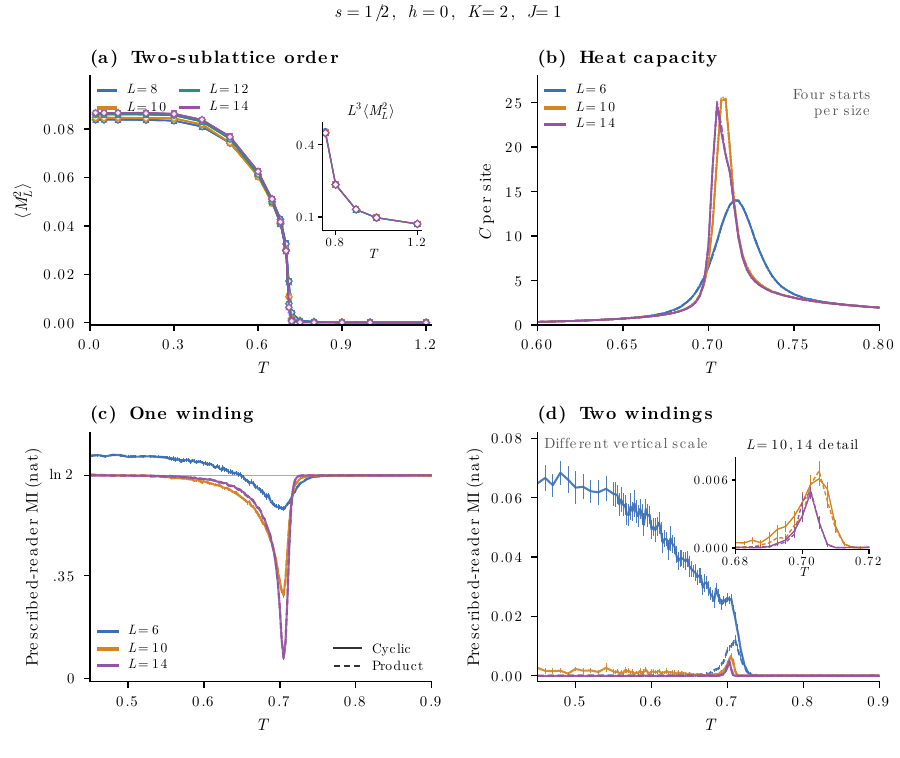}
\caption{Local order and winding information at the smooth midpoint ($s=1/2$, $K=2$, $J=1$, $h=0$). (a) Second moment of the staggered pattern density [Eqs.~\eqref{arcnew:eq:D} and \eqref{eq:arc-local-order}] for $L=8,10,12,14$. Circles, squares, triangles and diamonds denote the all-zero, random and two opposite-sublattice height starts, shown separately. The inset shows $L^3\langle M_L^2\rangle$ from equal-start means at $T\ge0.75$, without derived error bars. Its approximate collapse is consistent with inverse-volume fluctuations. (b) Heat capacity per site for $L=6,10,14$, with solid, dashed, dotted and dash-dot curves for the same four starts. (c), (d) Once- and twice-winding information for $L=6,10,14$, averaging four separate-start estimates. Solid and dashed curves denote cyclic and product-binary readers. Panel (d) has a smaller vertical scale and an inset resolving the $L=10,14$ structure near the heat-capacity peak. Error bars in (a) use the larger native lag- and block-based standard error. Those in (c), (d) use the information-error estimate defined in Appendix~\ref{sec:arc-errors}. Lines guide the eye. Table~\ref{arcnew:tab:geom} gives the reader supports, Table~\ref{tab:smooth-cut-sources} summarizes the cut sampling, and Appendix~\ref{sec:arc-errors} gives the uncertainty estimates and sampling diagnostics.}\label{arcnew:fig:m2}\label{fig:arc-order}
\end{figure}

\paragraph{Midpoint translation order and its size dependence.}
At $s=0.5$, $h=0$, Fig.~\ref{arcnew:fig:m2}a shows $\langle M_L^2\rangle$, where $M_L$ is the staggered density of a six-link parity pattern defined in Eqs.~\eqref{arcnew:eq:D} and \eqref{eq:arc-local-order}. A one-site translation changes the sign of $M_L$, so a nonzero limiting second moment diagnoses translation order even when the symmetric ensemble has $\langle M_L\rangle=0$.

\begingroup
For vertex $v$, define the binary pattern indicator
\begin{equation}
 D_v=\sum_{b=0}^{1}\prod_{\mu=x,y,z}
       \one[r_{v,\mu}=b]\,\one[r_{v-\hat\mu,\mu}=1-b].\label{arcnew:eq:D}
\end{equation}
When $D_v=1$, the three $r$ bits on the $+x,+y,+z$ sides of $v$ share one binary value and those on the $-x,-y,-z$ sides carry the opposite value. Equivalently, the six signed outward increments $2r_{v,\mu}-1$ and $-(2r_{v-\hat\mu,\mu}-1)$ all agree. The staggered pattern density is
\begin{equation}
 M_L=\frac{1}{L^3}\sum_v(-1)^{v_x+v_y+v_z}D_v
 =\frac{\overline D_{\rm even}-\overline D_{\rm odd}}{2},
 \label{eq:arc-local-order}
\end{equation}
so $|M_L|\le1/2$ and $0\le M_L^2\le1/4$. We square $M_L$ before time averaging, with no additional factor of four or background subtraction. 

A one-site translation exchanges the two sublattices and sends $M_L\mapsto-M_L$. This measures a $(\pi,\pi,\pi)$ pattern-density imbalance. It is invariant under the common upper-bit gauge transformation at $h=0$ because it depends only on $r$. Figure~\ref{arcnew:fig:m2} keeps all four starts separate. The size comparison in Appendix~\ref{sec:arc-results} tests whether this second moment behaves as an ordered signal or a finite-volume fluctuation tail.
\par\endgroup

At $T=0.02$, $\langle M_L^2\rangle$ persists with weak size dependence across $L=8,10,12,14$ (Table~\ref{arcnew:tab:order-scaling}) and falls sharply near $T\simeq0.7$--$0.72$, contrasting with the high-temperature fluctuation tail.

For $\boldsymbol Q=(\pi,\pi,\pi)$, define the staggered structure factor
\begin{equation}
 S_D(\boldsymbol Q)=\frac{1}{L^3}\sum_{v,w}
 (-1)^{v_x+v_y+v_z-w_x-w_y-w_z}\langle D_vD_w\rangle
 =L^3\langle M_L^2\rangle.
 \label{arcnew:eq:structure-factor}
\end{equation}
The identity holds on the even periodic lattice. A spatially constant one-point contribution cancels in the staggered sum. In a translation-invariant ensemble with uniformly absolutely summable connected pattern correlations, $S_D(\boldsymbol Q)$ remains bounded and $\langle M_L^2\rangle$ is $O(L^{-3})$. Persistent staggered order would instead yield a nonzero limiting second moment.

\begin{table}[htbp]\centering\small
\begin{tabular}{rrrrr}
\toprule
$L$ & $\langle M_L^2\rangle$, $T=0.02$ & $\langle M_L^2\rangle$, $T=0.50$ & $S_D$, $T=0.75$ & $S_D$, $T=0.80$\\
\midrule
8&0.083875&0.074178&0.456799&0.234849\\
10&0.084816&0.074385&0.451482&0.235173\\
12&0.085988&0.075909&0.449152&0.235298\\
14&0.086672&0.076854&0.449469&0.234568\\
\bottomrule
\end{tabular}
\caption{Contrasting size trends below and above the midpoint heat-capacity peak. Entries are arithmetic means of the four start-specific estimates at $s=0.5$, $h=0$. Figure~\ref{fig:arc-order}a shows the separate starts and their sampling errors.}\label{arcnew:tab:order-scaling}
\end{table}
The second moment remains of order $10^{-1}$ below the heat-capacity peak, while $S_D(\boldsymbol Q)\simeq0.235$ at $T=0.80$ is nearly independent of size. The latter behavior is consistent with an ordinary $L^{-3}$ fluctuation tail. Together these trends support loss of staggered pattern-density order near $T=0.70$--$0.72$. They do not determine a critical exponent or transition temperature, and no quantized value is assigned to the low-temperature plateau.

\paragraph{The information dip and the heat-capacity peak.}
The midpoint once-winding signal is close to one bit on either side of the heat-capacity peak, but develops a pronounced dip between them. Within the sampled interval $0.65\le T\le0.75$, both prescribed readers have their grid minimum at $T=0.705$ for each of $L=6,10,14$. Table~\ref{arcnew:tab:Cpeaks} compares this dip with the heat-capacity maxima. The cyclic and product-binary estimates at $T=0.705$ agree closely and decrease strongly with size.

\begin{table}[htbp]\centering\small
\begin{tabular}{rcrrr}
\toprule
$L$ & Cyclic $\widehat I^{(1)}$ (nats) & $T_{I,\min}$ & $T_{C,\max}$ & $C_{\rm site,\max}$\\
\midrule
6 & $0.58134\pm0.00697$ & $0.705$ & $0.7150$--$0.7175$ & $13.955$--$14.117$\\
10& $0.28435\pm0.00854$ & $0.705$ & $0.7075$--$0.7100$ & $25.424$--$25.594$\\
14& $0.06879\pm0.00409$ & $0.705$ & $0.7050$ & $24.635$--$25.097$\\
\bottomrule
\end{tabular}
\caption{Information dips and heat-capacity peaks at $s=0.5$, $h=0$. The information column is evaluated at the common sampled temperature $T=0.705$, which is also the minimum of each once-winding reader on the grid in $0.65\le T\le0.75$. Its errors are the native pointwise sampling standard errors, not uncertainties on a selected minimum. Heat-capacity ranges describe the four separately maximized start-specific curves. All temperatures refer to points on the sampled grid.}\label{arcnew:tab:Cpeaks}
\end{table}

The heat-capacity peak moves toward the information dip as $L$ increases, and both occur at $T=0.705$ on the $L=14$ grid, connecting the information dip to the ordering scale without determining transition order or excluding nearby split transitions. A chosen-reader dip does not bound the optimized invariant from above.

A persistent second moment $\langle M_L^2\rangle$ places the translation-symmetric ensemble outside the no-local-order window of Corollary~\ref{new:noorder}.
\subsubsection{Hamiltonian conventions used in the simulation}
The sampled energy is Eq.~\eqref{eq:coupling-family} with the coefficients of Eq.~\eqref{new:H}, with $K=2,J=1$. No star-energy term or flatness projection is imposed. The code stores the cyclic flux $F_p=(da)_p\bmod4$ and the binary fluxes $F_p^r=(dr)_p\bmod2$, $F_p^t=(dt)_p\bmod2$, using the link orientation of Appendix~\ref{sec:statements}. Thus $F_p^r=F_p\bmod2$, whereas $F_p^t$ is generally not $\lfloor F_p/2\rfloor$. The plaquette observables are $B_p=i^{F_p}$, $(B_p)^2=(-1)^{F_p^r}$ and $B_p^t=(-1)^{F_p^t}$. Their fluxes obey the Bianchi identities because they are curls.

At $s=1/2$, the two variable plaquette coefficients both equal $J(1-1/\sqrt2)\simeq0.292893J$, so the upper bits interact. At $s=1$, $h=0$, the two binary plaquette Hamiltonians instead factorize with couplings $2$ and $1$. The uniform field is $-h\operatorname{Re}Z=-(h/2)(Z+Z^\dagger)$, so $h=0.12$ gives a link term $-0.06(Z+Z^\dagger)$. Every proposal includes its energy change. It breaks the common local gauge transformation $a\mapsto a+2d\chi$ but preserves translations, and is not a staggered field conjugate to the pattern order.
\subsubsection{Heat capacity per site}
The heat capacity is evaluated using the \emph{complete} Hamiltonian of Eq.~\eqref{eq:coupling-family}:
\begin{equation}
 C_{\rm site}=\frac{\langle H^2\rangle-\langle H\rangle^2}{L^3T^2}.
 \label{arcnew:eq:C}
\end{equation}
All component-energy covariances are thereby included. The denominator is the number of vertices, rather than links or plaquettes (which would reduce the normalization by three).

The heat-capacity figure displays the four \emph{separate} initial-condition estimates at each size. Each is the within-run central second moment (divisor $n$) divided by $L^3T^2$. Variance from differences between start means is not included by pooling configurations.

\subsubsection{Finite readers and mutual information}
\paragraph{Classical outputs and local supports}
For winding $m=1,2$, write $X_g^{(m)},Y_g^{(m)}\in\{0,1,2,3\}$ for the reports obtained by applying the same reader $g$ separately to $A^{(m)}$ and $B^{(m)}$ in one snapshot. This section specifies which links enter each report and how they are corrected.

The core loops wind along the $x$ direction. For $m=1$ they are straight loops through $(0,0,0)$ and $(0,L/2,0)$. For $m=2$ they are embedded rectangular helices, not a once-winding loop traversed twice. All dependencies of the synchronous decoder are included in the support, not just the core. Complete support graphs are connected, vertex-disjoint in each pair, and have ambient winding image exactly $m\Z\hat x$, with no transverse winding. Table~\ref{arcnew:tab:geom} gives the finite certificates used in the plotted information data.

\begin{table}[htbp]\centering\small
\begin{tabular}{rrrrrr}
\toprule
$L$ & Sweep rounds & $|A^{(1)}|=|B^{(1)}|$ & $|A^{(2)}|=|B^{(2)}|$ & Gap, $m=1$ & Gap, $m=2$\\
\midrule
6&1&48&140&2&1\\
8&1&64&172&3&3\\
10&2&210&637&3&1\\
14&3&560&1720&4&1\\
\bottomrule
\end{tabular}
\caption{Prescribed reader geometry. Support sizes count links. Gaps are the minimum periodic vertex Manhattan distances between the two supports. Exact oriented paths, signed Sweep directions and certificates are supplied in the geometry catalog.}\label{arcnew:tab:geom}
\end{table}

The rectangular helices at $L=10,14$ use cores chosen to preserve the required support topology at the larger decoder depths. Extending the smaller-size cores to these depths would not suffice. A complete support is constructed recursively from the twelve-edge cube stencil for each round and checked through the winding of all graph cycles. The same prescribed geometry is used at every $(s,T,h)$ for a given $L$. The finite-size curves consequently vary both system size and decoder depth/support. In particular, the twice-winding gaps at $L=6,10,14$ stay at one lattice spacing. They do not implement the growing-separation limit used to define the invariant.

\paragraph{Charged Sweep and the parity-compatible cyclic reader}\label{sec:charged-reader-rules}
For completeness, the positive-direction charged Sweep primitive at modulus $q=2$ or $4$ uses the pre-round current
\begin{equation}
 j(v)=(F_{yz}(v),-F_{xz}(v),F_{xy}(v))\pmod q.
\end{equation}
At an anchor with $j(v)=0$, write $\eta_\mu=j_\mu(v+\hat\mu)$. An update is eligible if at least one $\eta_\mu$ is nonzero and $\sum_\mu\eta_\mu=0\pmod q$. The first occupied axis in $x,y,z$ order is the fixed pivot $\alpha$. For each remaining occupied axis $\beta>\alpha$, set $c=-\eta_\beta\pmod q$ and add $\epsilon_{\alpha\beta\gamma}c$ to the correction on the $\gamma$ link at $v+\hat\alpha+\hat\beta$. All proposals use the same input and are applied simultaneously as $a'=a-C\pmod q$. Signed directions are implemented by oriented spatial reflection, followed by this rule and pullback. There is no stochastic tie breaking.

The cyclic reader used in these figures is the \emph{parity-compatible} version, not the original charged-$4$ rule alone. If $S_q(u)$ denotes the ordinary one-round output, its correction is $C_q=u-S_q(u)\pmod q$. Within each reflected-frame round, compute $C_4\in\{0,1,2,3\}$ and $C_2\in\{0,1\}$ from the same current field $a$ and its parity $r$. Apply
\begin{equation}
 C_{\rm pc}=2\left\lfloor C_4/2\right\rfloor+C_2,
 \qquad a'=a-C_{\rm pc}\pmod4.\label{arcnew:eq:pc}
\end{equation}
The two proposals are simultaneous, not successive decoder passes. The product-binary reader applies the binary Sweep independently to $r$ and $t$.

For an oriented core $\gamma_A^{(m)}$, the outputs are
\begin{align}
 X_{\mathrm{cyc}}^{(m)}&=\sum_{e\in\gamma_A^{(m)}}\epsilon_e a'_e\pmod4,\\
 X_{\mathrm{prod}}^{(m)}&=\left(\bigoplus_{e\in\gamma_A^{(m)}}r'_e\right)
                   +2\left(\bigoplus_{e\in\gamma_A^{(m)}}t'_e\right),
\end{align}
with analogous definitions of $Y$ on $B^{(m)}$. Their low bits agree configuration by configuration. Recovery of the remaining bit requires a separate performance check. Every sampled configuration receives an output. Nonzero residual syndromes neither remove samples nor change their assigned labels. Full-lattice implementation of the rule is a computational convenience: the corresponding output depends only on its certified support.

\paragraph{Diagnostics from the paired reports.}
Figure~\ref{arcnew:fig:fss} plots both readers for each winding number using Eq.~\eqref{arcnew:eq:map}. The data files also retain the individual estimates, with their errors and values for each start where available. For a pair of reports $X,Y$, the identity $I(X;Y)=H(X)-H(X\mid Y)$ helps interpret a small signal. The reports may agree but have little marginal randomness, or one may remain uncertain given the other. We record both entropies and the joint tables to distinguish these effects. These quantities alone do not give the probability of a decoding error.
\subsubsection{Monte Carlo sampling and replica transport}
\paragraph{Four independent starts and the common native kernel}
The four independent runs start from all-zero links (cold), independent uniform four-state links (hot), and two height states with opposite sublattice choices. For the latter, let $\phi$ be zero on the chosen sublattice and independently $\pm1$ on the other, and set
\begin{equation}
 r_{v,\mu}=\frac{1+\phi(v+\hat\mu)-\phi(v)}2.
\end{equation}
The upper bit is a binary vertex gradient with three independent binary holonomies. The four starts have different initial pattern populations. We compare their estimates after sampling. Random streams are separated by task, run, slot and purpose, using SeedSequence and PCG64DXSM.

A native sweep first performs exact four-state heat-bath updates on all $3L^3$ links. Each conditional probability includes the four incident plaquettes and the link field. It then visits vertices with a symmetric parity-star proposal: a null move with probability $1/2$, toggling the six incident lower bits with probability $1/4$, or an oriented cyclic star of either sign with probability $1/8$ each. Acceptance uses the full Hamiltonian. The null moves are part of the kernel and prevent deterministic cancellation of successive star operations.

The native kernel also refreshes gauge and winding orbits, with transformations selected according to the active couplings. Throughout the interpolation, the common upper-bit binary gradient and cut-sheet transformations preserve the plaquette energy. Their field energy is included at nonzero $h$. A field-weighted binary Fortuin--Kasteleyn (FK) update samples gauge components and compatible twists. In this representation the link field becomes signed \emph{pair} couplings between gauge variables, so this native orbit update has no ghost node. The special two-Ising cyclic-flat update is used only when $D=0$ and all cyclic plaquette fluxes vanish. Nonflat configurations retain their flux. At $h=0$ the appropriate orbit moves are unweighted, whereas at $h=0.12$ they are not uniform shuffles.

\paragraph{Sampling protocols for the interpolation campaign}
All three interpolation protocols use the updates described above. They differ in their ladders and collective moves.

\textbf{Family A (auxiliary branch).} The physical temperature path reaches $T=4$. A separate auxiliary branch attached at physical $T=0.5$ scales the coupling vector as
\begin{equation}
 (A,K,D,h)\longmapsto(\zeta A,K,\zeta D,\zeta h),\qquad \zeta\to0.
\end{equation}
The scale $\zeta$ is an auxiliary sampling parameter. The $K$ term remains active, so the $\zeta=0$ branch is not an independent infinite-temperature reservoir. The Family A map ladders contain 360 slots at $h=0$ and 462 at $h=0.12$, including temperature guards and 50 auxiliary slots. These totals include slots used only for transport.

\textbf{Family B (finite-temperature ladder).} These runs use the common sweep on a fixed-coupling temperature ladder ending at $T=4$. They use neither the auxiliary branch of Family A nor the cluster stage and resets of Family C. The $L=8$ order-parameter data use a 94-slot path of this type.

\textbf{Family C (cluster updates and an infinite-temperature slot).} The additional conditional-cluster stage described below follows every block of eight native sweeps. The temperature path keeps the physical coefficients fixed, extends through a finite high-temperature tail up to $T=200$, and ends at an exact $\beta=0$ slot. There are 32 random-order full-edge exchange passes per block. After passes 8, 16, 24 and 32, every link in the $\beta=0$ slot is independently redrawn uniformly from four states and its energy statistics are recomputed. The reset is valid because all reduced couplings vanish there. It is never applied to a physical low-temperature slot. At $h=0.12$, these paths retain that fixed physical field throughout the run.

Families A and B attempt every exchange edge once per eight-sweep block in fixed nonoverlapping matchings. Exchanges always remain within each independently seeded run. For all paths, write the extensive component energies as
\begin{equation}
 \boldsymbol E=\left(-\sum_p\operatorname{Re}B_p,
 -\sum_p (B_p)^2,-\sum_p B_p^t,-\sum_e\operatorname{Re}Z_e\right),
 \qquad \boldsymbol\kappa_i=\beta_i(A_i,K_i,D_i,h_i),
\end{equation}
where $\beta_i=1/T_i$ for a finite-temperature slot and $\beta_i=0$ for the exact infinite-temperature slot.
Exchanging configurations in slots $i,j$ has acceptance probability
\begin{equation}
 P_{\rm swap}=\min\left\{1,\exp\left[(\boldsymbol\kappa_i-\boldsymbol\kappa_j)
 \mathbin{\cdot}(\boldsymbol E_i-\boldsymbol E_j)\right]\right\}.
\end{equation}
Only the physical slots designated for measurement contribute to the figures. Auxiliary and guard slots help replicas move through the ladder. Walker-label round trips and exchange rates are useful diagnostics, but a label surviving an infinite-temperature reset does not represent uninterrupted configuration ancestry. Neither round trips nor an exact invariant distribution prove mixing of the finite trajectories.

\paragraph{Additional conditional-cluster stage}
The additional stage in Family C begins with two checkerboard lower-bit star updates, in random sublattice order. On one vertex color, a relative Ising variable $\sigma_v=-1$ toggles the six incident $r$ bits, holding $t$ fixed. Every plaquette couples its two same-color diagonal vertices. If $e_p^+$ is its current energy and $e_p^-$ its energy after one of these stars, the pair coupling is $(e_p^--e_p^+)/2$. The parity and upper-bit plaquette terms are invariant under this restricted star operation. The physical field contributes
\begin{equation}
 H_v^{\rm eff}=\frac h2\sum_{e\ni v}(-1)^{r_e+t_e}
\end{equation}
to the relative Ising variable.

Next, the six choices of bit ($r$ or $t$) and link orientation are updated in random order, holding the other variables fixed. The $L^3$ selected link variables have an exact conditional Ising energy. If a plaquette involving two selected links has energies $e_{++},e_{+-},e_{-+},e_{--}$, its contributions are
\begin{align}
 J_{ij}&=-\tfrac14(e_{++}-e_{+-}-e_{-+}+e_{--}),\\
 H_i&=-\tfrac14(e_{++}+e_{+-}-e_{-+}-e_{--}),\\
 H_j&=-\tfrac14(e_{++}-e_{+-}+e_{-+}-e_{--}).
\end{align}
For variables $\sigma=(-1)^r$ or $(-1)^t$, the link field adds $h(-1)^t/2$ or $h[1+(-1)^r]/2$, respectively. The resulting conditional energy has form $E_0-\sum J_{ij}\sigma_i\sigma_j-\sum H_i\sigma_i$.

Signed satisfied pair bonds are occupied with probability $1-e^{-2\beta|J_{ij}|}$. Satisfied fields are connected to a fixed positive ghost spin with probability $1-e^{-2\beta|H_i|}$. Each component not connected to the ghost is flipped with probability $1/2$. Ghost-connected components remain unflipped. Unlike the native orbit FK representation, these conditional updates do use a ghost. The stage ends with a symmetric full-sheet Metropolis proposal, including its complete energy change. These steps preserve the conditional Gibbs distribution, including at $h=0.12$, although successive configurations remain correlated. Composition of invariant kernels preserves the target distribution, without requiring the entire ordered sweep to be reversible.

\subsubsection{Physical grids, retained data and measurement lengths}
\paragraph{Information maps}
The two zero-field winding maps use $L=8$, 101 values $s=0,0.01,\ldots,1$, and a common 280-temperature grid:
\begin{equation}
 \mathcal G_T=\{0.02:0.005:0.35\}\cup\{0.36:0.01:1.20\}
 \cup\{1.225:0.025:2.40\}\cup\{2.41:0.01:3.20\},
\end{equation}
where the notation denotes inclusive arithmetic sequences (28,280 physical cells per panel). The zero-field data use Family C runs on the 5,002-cell band $0.30\le s\le0.70$, $T\le0.9$. Table~\ref{arcnew:tab:mapruns} summarizes the sampling lengths per start. The numerical records identify the source of each map point.

\begin{table}[htbp]\centering\small
\begin{tabular}{lrrrr}
\toprule
Retained source & Cells & Warmup & Production & Reader records\\
\midrule
Family A &23,270&16,384&65,536&2,048\\
Family C &5,002&262,144&393,216&12,288\\
Family B &6&131,072&393,216&12,288\\
Family B, saved labels &2&262,144&786,432&12,288\\
\bottomrule
\end{tabular}
\caption{Zero-field map sampling per independent start. Warmup and production are counts of native sweeps. The sweep count excludes the additional Family C cluster stage. Reader labels are recorded every 32 native sweeps, except at two $L=8$ map points where the interval is 64 sweeps.}\label{arcnew:tab:mapruns}\label{tab:arc-data-status}
\end{table}

\paragraph{Four cuts and finite-size comparisons}
The information and heat-capacity figures use $L=6,10,14$ on the same four cuts: (a) $s=0$ (365 temperatures), (b) $s=0.5$ (410 temperatures), (c) $s=1$ (365 temperatures), and (d) $T=0.5$ (51 values $s=0,0.02,\ldots,1$), giving 3,564 distinct $(L,s,T)$ points summarized in Table~\ref{tab:smooth-cut-sources}. Thermal and order statistics are recorded every eight native sweeps and reader labels every 32 sweeps (after block updates and before replica exchange).
\begin{table}[htbp]\centering\small\begin{tabular}{lrrr}
\toprule
Retained source & Distinct cut points & Warmup sweeps & Production sweeps\\
\midrule
Family A &2,309&65,536&131,072\\
Family B &68&131,072&393,216\\
Family C &878&262,144&393,216\\
Family C, longer warmup &309&524,288&393,216\\
\bottomrule
\end{tabular}
\caption{Zero-field cut sampling. Counts are distinct $(L,s,T)$ points, each with four independent starts. Sweep counts are per start. Points appearing in two panels are counted once.}\label{tab:smooth-cut-sources}
\end{table}
\paragraph{Four-size order-parameter comparison}
Figure~\ref{arcnew:fig:m2}a evaluates 18 temperatures at each of $L=8,10,12,14$:
\begin{equation}
\begin{split}
 &0.02,0.05,0.10,0.20,0.30,0.40,0.50,0.60,0.65,\\
 &0.68,0.70,0.71,0.72,0.75,0.80,0.90,1.00,1.20.
\end{split}
\end{equation}
The $L=8$ curve uses Family B with 262,144 warmup and 786,432 production sweeps, giving 98,304 thermal records per run. The $L=10,12,14$ curves use Family C with 262,144--524,288 warmup and 393,216--786,432 production sweeps, giving 49,152--98,304 records per run.

\subsubsection{Uncertainty estimates and sampling diagnostics}\label{sec:arc-errors}
\paragraph{What the error bars represent}
For the mean reader information across four runs in Fig.~\ref{arcnew:fig:fss}, the retained standard error is the maximum of the standard error of the mean across the four independent runs, a within-run contiguous-block bootstrap error for the equal-weight mean, and a hierarchical bootstrap error that also resamples runs. Blocks account for serial dependence using the native autocorrelation estimate. These standard errors estimate sampling variation conditional on representative trajectories and adequate blocking. This maximum does not establish stationarity or calibrate confidence coverage. In particular, a large effective sample count inside a trapped branch cannot bound the missing weight of another branch.

Blocking is reader-specific. For all its marginal and joint-label indicators in all four starts, define $\tau_{\rm int}=1/2+\sum_{k>0}\rho(k)$ using the initial-positive, monotone paired autocorrelation sum, and take the largest defined estimate $\tau_{\max}$. For $n$ records per start, the target block length is $\ell=\max(8,\lceil10\tau_{\max}\rceil)$ and the number of blocks is $B=\min(B_{\max},\lfloor n/\ell\rfloor)$, with boundaries $\lfloor jn/B\rfloor$. Undefined constant-indicator estimates are excluded. If none are defined, $\tau_{\max}=1/2$ is the blocking fallback, not a measured correlation time. Fewer than two blocks make the bootstrap unavailable. Family A cut estimates use 2,048 bootstrap realizations and $B_{\max}=64$. Families B and C use 128 realizations and $B_{\max}=32$. These native settings are retained, rather than recomputing uncertainties solely for the figure.

For each separate-start $M_L^2$ curve, the error bar is the larger of the native lag-based and block-based standard errors. These are conditional on the sampled trajectory being representative. The accompanying numerical records index the saved time-window diagnostics. Autocorrelation truncation flags are preserved. The full $L=8$ hot-start windows at $T=0.71,0.72$ carry such flags. The absence of a flag in another run is not an equilibrium certificate. The heat-capacity figure shows the separate-start central estimates without error bars. Its line spread is neither a bootstrap interval nor a substitute for energy time-series analysis.

We compare independent starts, first and second halves, all four quarters, exchange rates and high-temperature visits. Agreement is assessed separately for information, heat capacity and $M_L^2$. No requirement that $M_L^2$ exactly match a proposed quantized value is used. Agreement of the order parameter alone does not establish convergence of the information estimates. Near a constant-energy low-temperature window, cancellation in $\langle H^2\rangle-\langle H\rangle^2$ can leave a tiny numerical residual with an uninformative zero estimated error. Such records are not evidence for a precisely measured tiny heat capacity.

\paragraph{Quantified improvement and remaining start dependence}
Table~\ref{arcnew:tab:m2diag} summarizes the observed stability of $\langle M_L^2\rangle$ across the 18 midpoint temperatures. Agreement is observable dependent: order estimates can be stable while information and heat-capacity estimates retain larger start spreads (up to $0.00975$ nats and $0.01090$, respectively, on the refined $L=14$ low-temperature midpoint segment).

\begin{table}[htbp]\centering\small
\begin{tabular}{rrrr}
\toprule
$L$ & Largest full-window start span & Largest half shift & Largest quarter span\\
\midrule
8 & $7.60\times10^{-4}$ & $8.75\times10^{-4}$ & $2.19\times10^{-3}$\\
10& $4.81\times10^{-4}$ & $1.26\times10^{-3}$ & $1.54\times10^{-3}$\\
12& $3.30\times10^{-4}$ & $4.22\times10^{-4}$ & $6.47\times10^{-4}$\\
14& $3.16\times10^{-4}$ & $4.48\times10^{-4}$ & $7.82\times10^{-4}$\\
\bottomrule
\end{tabular}
\caption{Native $M_L^2$ stability summaries. The start span is the largest difference among the four full-production means at one temperature. The half shift and quarter span are computed within a start and maximized over starts and temperatures. They do not by themselves define an equilibrium error bound.}\label{arcnew:tab:m2diag}
\end{table}

In the zero-field maps of Fig.~\ref{fig:maps}, the range across the four starts for the
reader with the larger mean exceeds 0.10 nats at 1,643 of 28,280 grid
points for $m=1$ and at 1,142 for $m=2$. At $(s,T/J)=(0.30,0.020)$,
$(\widetilde{\mathcal I}_4^{(1)},\widetilde{\mathcal I}_4^{(2)})$ changes from
$(0.810,0.117)$ nats with Family~A to $(0.708,0.014)$ nats with
Family~C. This protocol dependence limits the interpretation of sharp
features at the edges of the Family~C band.

The separate $h=0.12$ interior runs showed strong initialization dependence. At $(s,T)=(0.43,0.03)$, the full-window one-winding information spans about $1.38629$ nats across starts, essentially the entire $\ln4$ range. At $(0.57,0.035)$, a product-reader half-window shift reaches about $1.33325$ nats. We therefore draw no equilibrium phase boundary from these finite-field interior runs.

\paragraph{Sampling the translation-related branches.}
Agreement of $M_L^2$ across runs does not establish that each run samples both translation-related branches, because $M_L^2$ is even under branch exchange. A one-site translation along $x$ exchanges the two staggered branches and leaves both straight once-winding reports unchanged. The two branches therefore give identical equilibrium joint tables for these readers.

\subsubsection{Data and code records}
The numerical records include the plotted map arrays and cut coordinates, four-size midpoint order data, reader definitions, and certified tube supports. The accompanying numerical protocol documents the plotted grids and the available ladder schedules. These records are available from the authors upon request.

\FloatBarrier

\subsection{Endpoint temperature scans with and without a field}\label{sec:endpoint-numerics}\label{sec:shared-endpoint-scans}
\begin{figure}[htbp]\centering
\includegraphics[width=\linewidth]{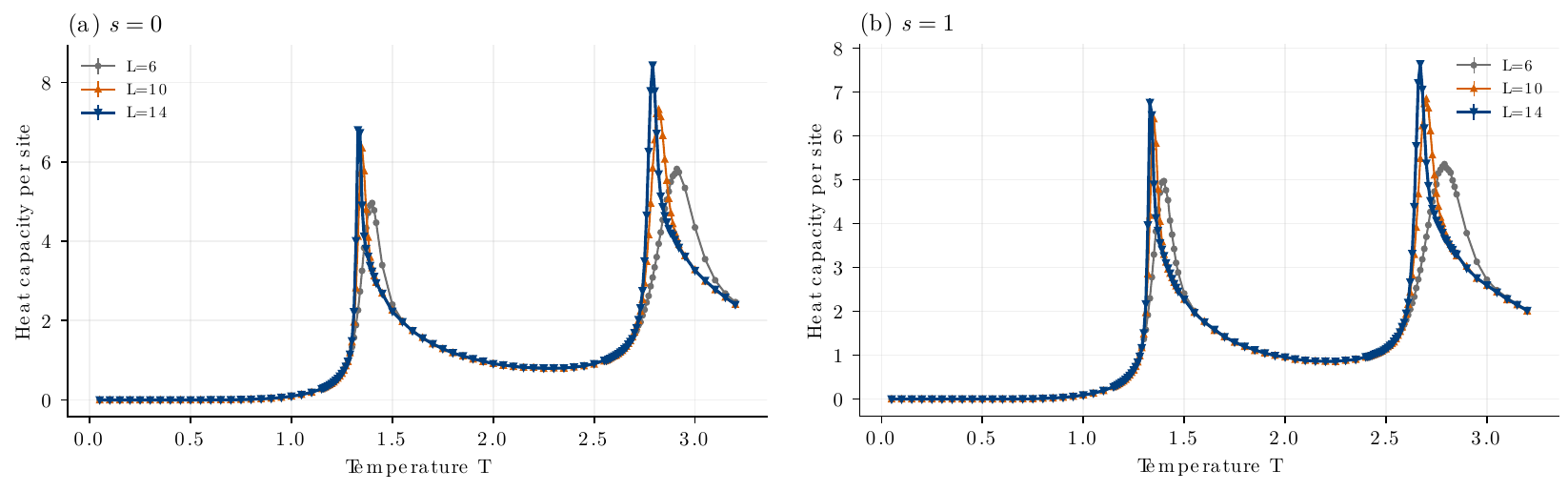}
\caption{Endpoint heat capacity at zero field from the independent endpoint campaign. $K=2,J=1$, $L=6,10,14$ in gray, vermilion and dark blue. Panels (a) and (b) show $s=0$ and $s=1$. Each curve is the mean of four within-run variances of the complete energy divided by $L^3T^2$. Error bars show one standard error (Appendix~\ref{sec:endpoint-errors}). The corresponding $h=0.12$ endpoint heat-capacity scans appear in Figs.~\ref{fig:thermalwindows}(c) and~\ref{fig:thermalwindows}(d).}\label{nov:fig:h0C}
\end{figure}

\begin{figure}[htbp]\centering
\includegraphics[width=\linewidth]{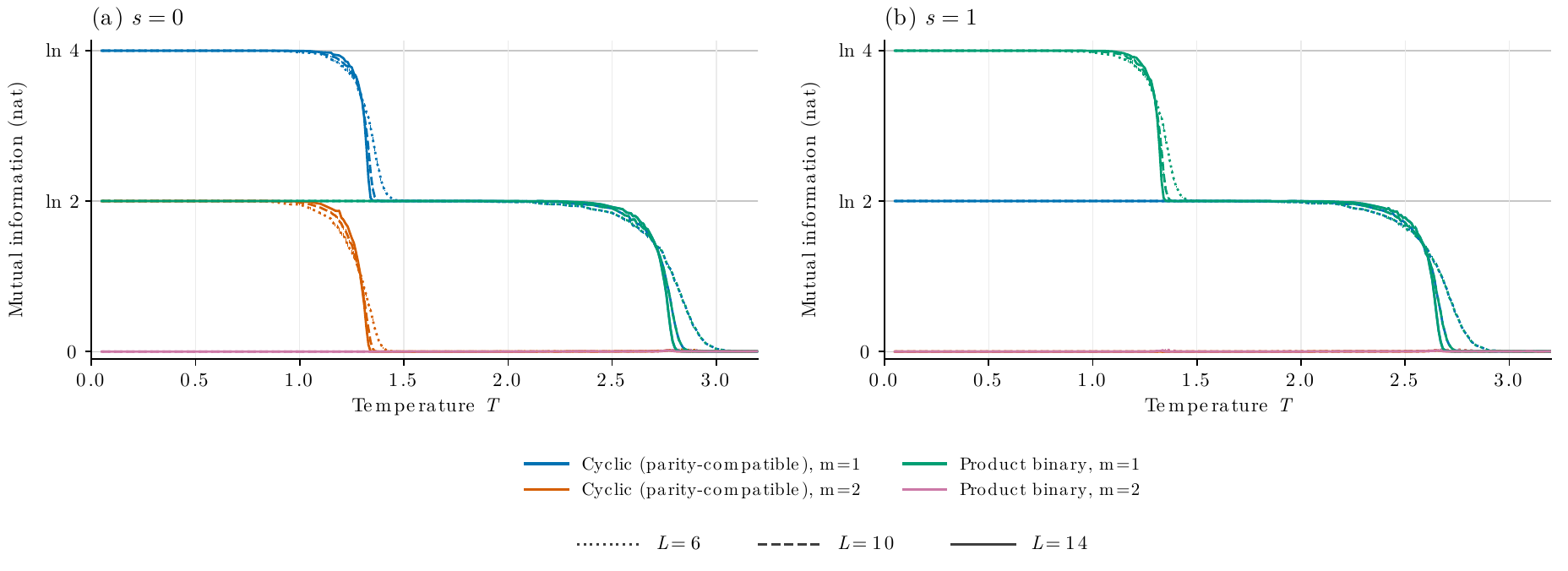}
\caption{Endpoint winding information at zero field from the independent endpoint campaign. $K=2,J=1$, $L=6,10,14$. Panels (a) and (b) show $s=0$ and $s=1$. Colors distinguish cyclic/product-binary readers and once/twice winding. Line styles distinguish sizes. The reader depths are one, two and three for the three sizes, with supports in Table~\ref{nov:tab:geometry}. We average the within-run information estimates in nats as in Eq.~\eqref{arcnew:eq:map}. Error bars show one standard error (Appendix~\ref{sec:endpoint-errors}). The corresponding $h=0.12$ endpoint information scans appear in Figs.~\ref{fig:thermalwindows}(a) and~\ref{fig:thermalwindows}(b).}\label{nov:fig:h0MI}
\end{figure}

For this comparison we hold the Hamiltonian at $s=0$ or $s=1$ and scan temperature at $h=0$ and $h=0.12$, with $K=2$ and $J=1$. Figures~\ref{nov:fig:h0C} and~\ref{nov:fig:h0MI} give the zero-field control for the field scans in Fig.~\ref{fig:thermalwindows}. Fig.~\ref{fig:zeroendpoints} measures the same zero-field endpoints in the separate interpolation campaign of Appendix~\ref{sec:arc-numerics}.

At zero field the matched once-winding signal falls from about two bits to one and then to zero on heating. With the field applied it is small at the lowest temperatures, recovers at intermediate temperatures and disappears again at high temperature. An additional low-temperature heat-capacity peak accompanies the recovery.

\subsubsection{Reader supports and measured quantities}
Both endpoints use the cyclic and product-binary rules of Appendix~\ref{sec:charged-reader-rules}, including the parity correction in Eq.~\eqref{arcnew:eq:pc}. The core is a straight loop for one winding and a rectangular helix for two. Table~\ref{nov:tab:geometry} gives the complete supports, including every spin accessed by a correction. Changing spins outside a support leaves that report unchanged. The supplied geometry files specify the correction directions for each round and verify the support winding.
\begin{table}[htbp]\centering\small\begin{tabular}{rrrrrr}
\toprule
$L$ & Sweep rounds & $|A^{(1)}|=|B^{(1)}|$ & $|A^{(2)}|=|B^{(2)}|$ & Gap, $m=1$ & Gap, $m=2$\\
\midrule
6&1&48&140&2&1\\
8&1&64&172&3&3\\
10&2&210&637&3&1\\
12&2&252&721&4&3\\
14&3&560&1720&4&1\\
\bottomrule
\end{tabular}
\caption{Reader geometry for the endpoint campaign. Support sizes count links. Gaps are minimum periodic vertex Manhattan distances. Complete supports are vertex-disjoint, have zero transverse winding and longitudinal winding image exactly $m\Z$. The displayed figures use $L=6,10,14$. The catalog also retains $L=8,12$. Geometry is unchanged between zero field and $h=0.12$.}\label{nov:tab:geometry}
\end{table}
\FloatBarrier

At the displayed sizes, the twice-winding tubes remain one lattice spacing apart as the decoding depth increases. We plot the two reader means in Eq.~\eqref{arcnew:eq:map} for each winding, using every snapshot and applying no bias correction or clipping. The stored controls include residual flux, bare loops, the original cyclic reader and a parity reader. Marginal and conditional entropies help interpret biased labels and disagreement (Appendix~\ref{sec:arc-numerics}). A delete-block jackknife estimate is available where the deletion groups have equal size. These diagnostics do not measure the probability of a wrong logical label.

For heat capacity we compute the energy variance within each run, using divisor $n$ for its $n$ records, and divide by $L^3T^2$ as in Eq.~\eqref{arcnew:eq:C}. The endpoint figures average these four heat capacities with equal weight. The interpolation heat-capacity panels show each starting configuration separately.

\subsubsection{Sampling and temperature grids}\label{sec:endpoint-sampling}
At each endpoint and field, two runs start with all links zero and two with independent uniform four-state links. Replicas exchange temperatures at fixed $s$ and $h$.

A heat-bath sweep visits all $3L^3$ links in deterministic order and samples each from its four-state conditional Boltzmann law. The stored component energies are
\[
 \boldsymbol E=\left(-\sum_p\operatorname{Re}B_p,-\sum_p(B_p)^2,
 -\sum_pB_p^t,-\sum_e\operatorname{Re}Z_e\right),
 \qquad H=(A,2,D,h)\mathbin{\cdot}\boldsymbol E.
\]
At zero field, exact gauge and winding-sheet symmetry refreshes follow every sweep. A sheet changes links crossing a periodic cut, rather than all parallel links. At $h=0.12$, gauge and sheet proposals include the field-energy acceptance factor. Field-weighted Fortuin--Kasteleyn orbit updates incorporate noncontractible cochains. Binary updates allow arbitrary flux backgrounds. An additional cyclic update is used only on fully $\Z_4$-flat configurations with $D=0$, and never projects a charged configuration onto that subspace. Nonflat snapshots are characterized by the specified decoded reports, not by assumed path-independent holonomies.

After every block of eight sweeps, measurements precede nearest-temperature exchange proposals in nonoverlapping edge matchings. With $\boldsymbol\kappa_i=\beta_i(A,2,D,h)$, an exchange is accepted with probability
\[
 P_{\rm swap}=\min\{1,\exp[(\boldsymbol\kappa_i-\boldsymbol\kappa_j)
 \mathbin{\cdot}(\boldsymbol E_i-\boldsymbol E_j)]\}.
\]
Thermal quantities are recorded every eight sweeps and reader labels every 32. All ladders reach $T=3.4$. The field ladders ($h=0.12$) have 414 slots, with spacings of $0.001$--$0.0025$ on $0.02\le T\le0.35$ and 293 displayed temperatures in $[0.02,3.2]$. At $h=0$, the $s=0$ and $s=1$ scans display 116 and 126 temperatures, respectively, in $[0.05,3.2]$, with spacing $0.01$ near the peaks. The accompanying numerical records document the endpoint grids, transport slots and random-stream indexing.

\begin{table}[htbp]\centering\small\begin{tabular}{rrrrr}
\toprule
$h$ & Warmup sweeps & Production sweeps & Thermal records & Reader records\\
\midrule
0&32,768&131,072&16,384&4,096\\
0.12&65,536&262,144&32,768&8,192\\
\bottomrule
\end{tabular}
\caption{Temperature-scan lengths per endpoint, size, temperature and independent run. Each task uses four parallel-tempering runs.}\label{nov:tab:runs}
\end{table}

\subsubsection{Uncertainty and sampling checks}\label{sec:endpoint-errors}
For thermal quantities, blocking uses the largest defined stored integrated autocorrelation time among energy, centered squared-energy and other recorded thermal indicators. For each reader it uses the marginal and joint-category indicators. The target block length is $\max[8,\lceil10\tau_{\rm int,max}\rceil]$ records, with at most 32 contiguous blocks. Constant traces have uninformative effective sample sizes and are flagged, while all finite stored estimates are retained. Autocorrelation is estimated by positive, monotonically truncated adjacent-lag pairs, with $\tau_{\rm int}=1/2+\sum_{k\ge1}\rho(k)$ and effective sample size $n/(2\tau_{\rm int})$.

Blocks are resampled within runs, and hierarchical bootstrap replicates also resample the four runs. The reported error is the largest of the standard error of the mean across the four independent runs, within-run block-bootstrap error of the mean, and hierarchical-bootstrap error. There are 256 bootstrap replicates at zero field and 128 at $h=0.12$. With fewer than two suitable blocks, only the between-run error is reported and the fallback is recorded. Bars show one standard error, conditional on representative trajectories and adequate blocking. Taking the largest estimate does not calibrate coverage or account for unvisited configurations, estimator bias or decoder error.

Stored checks include unranked split-$\widehat R$ from eight half-chains, effective sample sizes, cold/hot and time-half comparisons, component-energy fluctuations, joint-report indicators, residual syndromes, exchange acceptance and round trips. For $h=0.12$, the largest defined energy and primary-reader joint-cell split-$\widehat R$ values are below $1.00050$ over a larger set of temperature scans containing both endpoints. This upper bound therefore holds on the endpoint subset without serving as an independent endpoint diagnostic or equilibrium certificate. Complete diagnostic counts and remaining small or undefined effective sample sizes are retained in the accompanying numerical records.

\FloatBarrier

\section{Proofs of classical thermal reconstruction}\label{app:classical}

The binary construction removes thermal defects and restores them with their equilibrium probabilities~\cite[Theorem~1 and Supplementary Section~II]{Haruki}. We extend the construction to the gauge references of Appendix~\ref{sec:expansion}, where different flux labels can have different energies. We use the lattice conventions of Appendix~\ref{sec:statements}. The dimensionless perturbation strength is $\lambda=\beta|g|=|g|/T$.

\begingroup
\textbf{Proof roadmap.} We show that throughout the stability window, local operations can convert the thermal ensemble into the full uniform flat ensemble and back again.
\textbf{\ref{sec:topology}} gives the geometric starting point.
Every realizable flux pattern comes from the same number of spin configurations, and a small connected defect can be removed by changing only nearby spins, even where several branches meet.
To see whether we can remove \emph{every} defect in a thermal sample, \textbf{\ref{sec:cluster-bound}} counts the possible shapes and labels of a defect of a given size.
It also introduces the rooted cluster bound, which helps us estimate how much a weak perturbation can favor these defects.

\textbf{\ref{app:orbit}} shows how to remove and restore the perturbation's preference for particular spin arrangements.
Random vertex shifts make all configurations within each gauge orbit equally likely while preserving the flux.
Local heat-bath updates can restore their relative Gibbs weights.
\textbf{\ref{app:effective}} then asks whether, at fixed flux, the perturbation can still favor one global winding sector over another.
Only contributions large enough to wrap around the torus can distinguish the sectors.
The rooted bound from \ref{sec:cluster-bound} shows that their combined effect is exponentially small in the lattice size.
What remains is a weak interaction among fluxes that decays rapidly with distance.

\textbf{\ref{app:tails}} brings these results together.
In the stability window, the energy cost of a large defect outweighs both the number of ways it can form and any preference the perturbation gives it.
With probability tending to one, every defect on the lattice is small enough for \ref{sec:topology}'s local removal procedure.
\ref{app:tails} also shows that we can neglect sufficiently long-range interactions with vanishing error.
This gives the reverse channel a distribution of small, interacting defects to recreate.

\textbf{\ref{app:sampler}} shows how to sample that distribution by randomly inserting and deleting small components.
Starting with no defects, the process approaches equilibrium in a time growing only logarithmically with the lattice size.
\textbf{\ref{app:circuits}} shows that long chains of updates carrying information over large distances are rare enough for a local circuit to reproduce the process accurately.

Finally, \textbf{\ref{app:completion}} assembles the two channels.
The decoder averages over vertex shifts and removes the defects, recovering a uniform flat field with all winding sectors represented.
The encoder samples the defects, adds their fillings to a flat field and restores the spin preferences within each orbit.
In both directions, the error in the probability distribution of the entire lattice tends to zero.
This two-way local equivalence ensures that the thermal ensemble retains the winding-information profile of the flat reference.
\par\endgroup

\subsection{Flat fields, conserved currents and local fillings}\label{sec:topology}

\begin{figure}[!ht]
\centering
\makeatletter
\def\fnum@figure{\figurename~\thefigure}
\makeatother
\includegraphics[width=16cm]{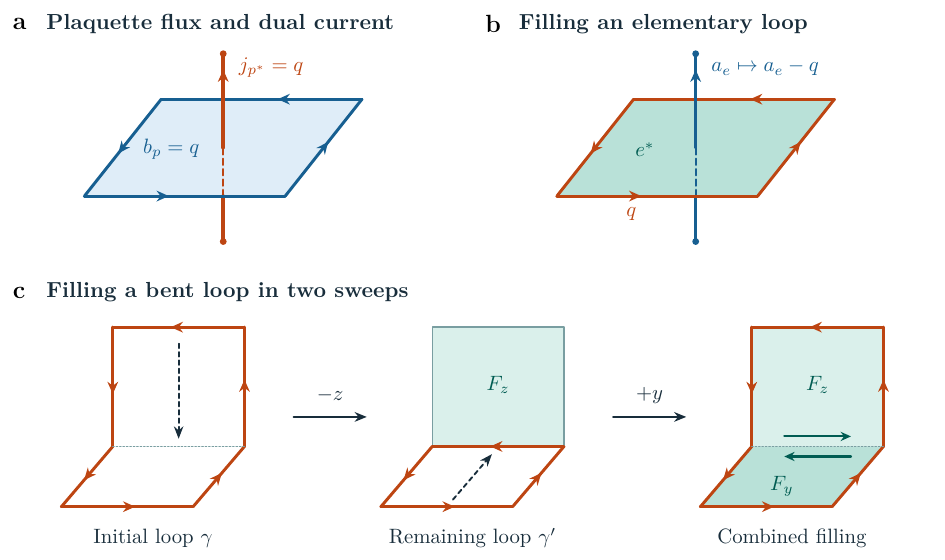}
\caption{\textbf{Plaquette flux and local fillings on the dual lattice.}
\textbf{a}, The oriented sum of link spins around plaquette $p$ gives the flux $b_p=q$. The dual link $p^*$ piercing $p$ carries the same label, $j_{p^*}=q$.
\textbf{b}, A current $q$ around the four edges of the dual plaquette $e^*$ is removed by subtracting $q$ from the spin on the original link $e$ piercing it.
\textbf{c}, Sweeping the bent loop $\gamma$ along $-z$ traces the face $F_z$ and leaves the planar loop $\gamma'$. Sweeping $\gamma'$ along $+y$ fills it with $F_y$. The two faces contribute opposite currents along their shared edge, so $\partial(F_z+F_y)=\gamma$. Orange arrows show currents. Dashed arrows show the sweeps.}
\label{fig:flux-fillings}
\end{figure}

On the periodic cubic lattice, each link carries a spin $a_e$ in a finite Abelian group $G$. The oriented sum of the spins around a plaquette gives its flux $b_p=(da)_p$. We can draw the same flux $b$ as a current $j=*b$ on the dual link piercing that plaquette, oriented by the right-hand rule (Fig.~\ref{fig:flux-fillings}a). Summing $b=da$ over the six faces of a cube or across a periodic coordinate plane cancels every link in pairs, so $j=*b$ is conserved at every dual vertex and has zero net winding across all three transverse planes. Conversely, on the three-torus these three plane sums are the only global obstructions ($H^2(T^3;G)\simeq G^3$), so any conserved current with zero net winding in all three directions comes from periodic link spins.

\begingroup
\textit{Counting link configurations for a given flux.} We now count the link configurations that give the same flux $b$. Choose one such configuration $a_b$. Every other configuration with this flux differs from $a_b$ by a flat field, since $d(a - a_b) = b - b = 0$. Conversely, adding any flat field to $a_b$ leaves the flux unchanged. Thus every configuration with flux $b$ has a unique representation
\[
a=a_b+f,\qquad df=0.
\]

As explained in Appendix~\ref{sec:mi-flat-proof}, the flat field $f$ can have any triple of winding labels $(h_x, h_y, h_z) \in G^3$. Two flat fields with the same winding labels differ by a vertex shift, denoted by $\{\eta_v\}$. On a link from $v$ to $w$, the difference is then $\eta_w-\eta_v$. Only a uniform change of all $\eta_v$ leaves these link shifts unchanged. With $N = L^3$ vertices, the number of configurations is therefore
\[
\underbrace{|G|^3}_{\text{winding labels}}\ \times\
\underbrace{|G|^N/|G|}_{\text{distinct vertex shifts}}
=|G|^{N+2}.
\]
In particular, every realizable flux has the same number of link configurations.

\textit{Removing a small defect locally.} We next show how to remove a small connected component of the current by changing only nearby spins. Consider first a current $q$ around the four edges of a dual square (Fig.~\ref{fig:flux-fillings}b). A single original link pierces this square. With the indicated orientation, subtracting $q$ from the spin on this link cancels the current on all four edges.

For a larger component $\gamma$, we look for a collection of labeled dual squares whose combined boundary is $\gamma$. Suppose $\gamma$ occupies $k < L/10$ links. A loop winding around the lattice needs at least $L$ links, so we can unwrap the connected component consistently into the infinite cubic lattice. There it fits inside a box of diameter at most $Ck$, with $C$ independent of $L$. The factor $1/10$ is a convenient choice that keeps the box small compared with the lattice.

Following the binary construction~\cite[Supplementary Section~II.A]{Haruki}, we sweep the current onto a face of the box, then onto an edge and finally to a point. Each square swept out by a moving edge carries that edge's signed current. Along the path traced by a vertex, the incoming and outgoing contributions cancel by current conservation, even at a junction. The boundary of the squares swept out in each step is therefore the current before the sweep minus the current after it. When we add the three steps, the intermediate currents cancel. The final point carries no current, so the combined boundary is $\gamma$. Figure~\ref{fig:flux-fillings}c shows a bent loop for which two sweeps suffice.

Assign each square's signed label to the original link piercing it, adding contributions in $G$. This gives a link correction $c_\gamma$ supported in the same box and satisfying
\[
*dc_\gamma=\gamma.
\]
Subtracting $c_\gamma$ from $a$ thus removes exactly $\gamma$ and leaves all other current components unchanged. Fixing the starting vertex, the unwrapping convention and the order of the sweeps makes $c_\gamma$ a deterministic function of $\gamma$ alone.
\par\endgroup

\FloatBarrier

\subsection{Counting defects and bounding the effect of a weak perturbation}\label{sec:cluster-bound}

\begingroup
Appendix~\ref{sec:topology} shows how to remove a small flux defect by changing nearby spins. How likely are we to find a defect too large to remove this way? We first count the possible defects and then bound how much a weak perturbation changes their weights.

\textit{Counting large defects.} Fix a dual link. We first count the shapes of connected sets of $k$ links containing it, then count the current labels on each shape.

To count the shapes, regard each link as a node and join two nodes when their links share a vertex. A spanning tree connecting the $k$ nodes has $k-1$ edges. Starting at the fixed link and following each tree edge out and back visits all $k$ links in $2(k-1)$ steps. At each step there are at most ten choices. Six links meet at each end of the current link, leaving five other links at each end. Every shape can be traced this way, so there are at most $10^{2(k-1)}$ shapes.

Each of the $k$ links can carry any of the $|G|-1$ nonzero current labels. This gives $(|G|-1)^k$ labelings per shape before imposing current conservation. Multiplying the two counts bounds the number $N_k$ of labeled, connected defects of size $k$ through the fixed link,
\begin{equation}\label{eq:animal}
 N_k\le
 \underbrace{10^{2(k-1)}}_{\text{shapes}}\,
 \underbrace{(|G|-1)^k}_{\text{labelings per shape}}
 \le [100(|G|-1)]^k .
\end{equation}
Thus we may take $A_G=100(|G|-1)$ in the bound $N_k\le A_G^k$, independently of $k$ and $L$. For either four-state group, this gives $A_G=300$. The bound is loose because several walks can trace the same shape and some labelings violate current conservation.

\textit{How a weak perturbation changes defect weights.} Each defect of size $k$ costs at least $k\Delta$ in the reference Hamiltonian. At low temperature its Boltzmann factor is at most $e^{-k\Delta/T}$ and falls faster than the count grows.

To see how a perturbation changes the weights, consider four binary spins $\sigma_e = \pm1$ on the links of a square. In a field $g$, each link contributes a factor proportional to $1+t\sigma_e$, where $t = \tanh(g/T)$. Expanding the product means choosing either $1$ or $t\sigma_e$ on each link. Each connected group of selected $t\sigma_e$ terms is a \emph{polymer}. Its weight after averaging over vertex shifts is called its \emph{activity}.

Give each vertex an independent fair sign $s_v$. A shift replaces $\sigma_{vw}$ by $s_v \sigma_{vw} s_w$. For two adjacent links $AB$ and $BC$, the two signs at $B$ cancel. At the open ends, $s_A$ and $s_C$ each appear once, so the average is zero. The same holds for every nonempty selection short of the full square. Around the full square every sign appears twice. Including the empty selection, the average up to a spin-independent factor is
\[
 1+z,\qquad z=t^4B_p,\qquad B_p=\sigma_{AB}\sigma_{BC}\sigma_{CD}\sigma_{DA}.
\]
The square polymer contributes even when $B_p = +1$ and there is no flux defect.

The effective interaction comes from the logarithm of the averaged weight. In $\log(1+z) = z - z^2/2 + \cdots$, the square appears twice in the second term. Either copy can be marked as the \emph{root}. At order $m$ there are $m$ choices, so the sum of the absolute weights with one copy marked is
\[
 \sum_{m\ge1}m\,\frac{|z|^m}{m}=\frac{|z|}{1-|z|},\qquad |z|<1 .
\]

On the full lattice, marking a polymer $P$ lets us bound all contributions involving $P$. In the vertex average, polymers sharing a vertex are incompatible ($Q \not\sim P$). The partition function $\Xi$ sums products of activities over all sets of mutually compatible polymers, including the empty set. In $\log \Xi$, only groups connected by incompatibility contribute. We call each such group a \emph{cluster} $\Gamma$ and its contribution $\Phi_\Gamma$. As on the square, a polymer can occur more than once.

In general, assign each polymer $P$ an upper bound $\rho_P$ on $|z_P|$ (playing the role of $|z|$ in the square example) and a positive integer size cost $\nu(P)$. Let $m_P(\Gamma)$ count the copies of $P$ in $\Gamma$, and sum $\nu(P)$ over all copies to obtain $\nu(\Gamma)$. If for some $S\ge 0$ and every $P$,
\begin{equation}\label{eq:KP}
 \sum_{Q\not\sim P}\rho_Q e^{(1+S)\nu(Q)}\le\nu(P),
\end{equation}
with $Q=P$ included in the sum, then applying the Koteck\'y--Preiss bound~\cite{KP} with activities bounded by $\rho_Q e^{S\nu(Q)}$ gives an absolutely convergent expansion $\log \Xi = \sum_\Gamma \Phi_\Gamma$ on each finite lattice and the rooted bound
\[
 \sum_\Gamma m_P(\Gamma)\,|\Phi_\Gamma|\,e^{S\nu(\Gamma)}
 \le \rho_P e^{(1+S)\nu(P)} .
\]

The factor $m_P(\Gamma)$ counts the choices of root. For $S > 0$, clusters of cost at least $m$ carry an extra weight of at least $e^{Sm}$. For the chosen root, their absolute sum without this weight is therefore bounded by the right-hand side times $e^{-Sm}$.

Appendix~\ref{app:effective} verifies Eq.~\eqref{eq:KP} for small $|g|/T$, taking the cost to be the number of selected terms. Summing over roots near a link bounds the perturbation there uniformly in $L$ (see also Ref.~\cite{Haruki}, Supplementary Eqs.~(S24)--(S25), for the binary case). Appendix~\ref{app:tails} combines this bound with Eq.~\eqref{eq:animal}. When $T/\Delta$ and $|g|/T$ are sufficiently small, the probability that every defect can be removed locally tends to one as $L \to \infty$.
\par\endgroup

\subsection{Averaging and recovering the gauge-orbit distribution}\label{sec:thermalproof}\label{app:orbit}

In the square example of Appendix~\ref{sec:cluster-bound}, we averaged over vertex shifts. The two channels of Appendix~\ref{sec:s3-channels} use these shifts in opposite ways. The decoder averages over them before removing defects with the local fillings of Appendix~\ref{sec:topology}. The encoder restores the bias due to the perturbation after putting the defects back.

\textit{Averaging weights within each gauge orbit.} The fields $a+d\eta$ obtained by shifting the vertices form the gauge orbit of $a$. They all have the same reference energy, but the perturbation can give them different Gibbs weights. Independent uniform vertex shifts spread the weight of each orbit evenly over its members. Coloring overlapping vertex stars implements these shifts in constant depth.

Only the perturbing Boltzmann factor changes under a shift. Its average $\mathcal A(a)$ enters both the averaged Gibbs law $\overline\rho$ and the shift distribution $Q_a$ used to recover the original law,
\begin{align}
 \mathcal A(a)&=|G|^{-N}\sum_{\eta\in G^N} e^{-\beta gV(a+d\eta)},\notag\\
 \overline\rho(a)&=Z^{-1}e^{-\beta H_{\mathrm{ref}}(a)}\mathcal A(a),\label{eq:twirled}\\
 Q_a(\eta)&=\frac{e^{-\beta gV(a+d\eta)}}{|G|^N\mathcal A(a)}.\label{eq:orbit}
\end{align}

Appendix~\ref{app:effective} uses the rooted bound of Appendix~\ref{sec:cluster-bound} to show that for sufficiently small $\lambda$, up to an exponentially small error in $L$, $\log\mathcal A(a)$ depends only on the flux $da$. Here we use $Q_a$ to recover the weights within each orbit.

\textit{Restoring orbit weights by local heat-bath sweeps.} Draw $a$ from $\overline\rho$, then $\eta$ from $Q_a$, and output $a'=a+d\eta$. For each $\eta$, the unique input giving $a'$ is $a'-d\eta$, which has the same reference energy as $a'$. The factors $\mathcal A$ cancel, leaving
\[
 \sum_{\eta\in G^N}\overline\rho(a'-d\eta)\,Q_{a'-d\eta}(\eta)
 =\sum_{\eta\in G^N}\frac{e^{-\beta H(a')}}{|G|^N Z}
 =\rho_{T,g,L}(a').
\]
All $|G|^N$ shifts enter the sum, including those that give the same link field~\cite[Supplementary Eqs.~(S17)--(S19)]{Haruki}.

To sample $Q_a$ locally, hold $a$ fixed. Let $c_{vw}$ be the largest change in the conditional law of $\eta_v$, measured in total variation, when only $\eta_w$ changes. Only perturbing terms touching both vertices contribute. For each such term, the change in log weight lies between $-2\lambda$ and $2\lambda$, so its oscillation over $\eta_v$ is at most $4\lambda$.

The heat-bath estimate of Ref.~\cite{Haruki}, Eq.~(S107), gives, for $v\ne w$,
\begin{equation}\label{eq:orbitinfluence}
 c_{vw}\le 2\lambda\,\#\{\alpha:v,w\text{ are endpoints of links in }\supp v_\alpha\},
 \qquad \theta:=\sup_v\sum_{w\ne v}c_{vw}\le C\lambda<1 .
\end{equation}
The last inequality holds for sufficiently small $\lambda$ because the range and incidence of the terms are bounded. Because each perturbing term has bounded range, a fixed finite number of vertex colors ensures that no term couples two vertices of the same color. In each sweep, update the colors in turn, drawing the shifts of each color in parallel from their conditional laws.

Couple each pair of updates to minimize the probability of disagreement, with one copy started in equilibrium. A full sweep reduces the largest single-vertex disagreement probability by a factor of at most $\theta$. Summing over the $N$ vertices gives a total-variation error at most $N\theta^k$ after $k$ sweeps, uniformly in $a$~\cite[Supplementary Section~II.C, Eqs.~(S20)--(S22)]{Haruki}. Appendix~\ref{app:completion} uses this estimate to choose $O(\log L)$ sweeps for the encoder in Eq.~\eqref{eq:s3-encoder}.

\subsection{Why gauge averaging produces a small local flux action}\label{app:effective}
\begingroup
The average $\mathcal A(a)$ gives the same value on every field in a gauge orbit. Can it distinguish two orbits with the same plaquette flux but different global winding? We show that only contributions large enough to wrap around the torus can do so.

For sufficiently small $\lambda$, the factor $\mathcal A(a)$ in Eq.~\eqref{eq:twirled} has the form
\begin{equation}\label{eq:effective}
 \mathcal A(a)=\exp\{c_L-U(da)+R_L(a)\},\qquad
 \norm{R_L}_\infty\le CN\lambda e^{-cL}.
\end{equation}
Here $c_L$ is independent of $a$. We write $U(da)$ and $U(j)$ interchangeably for $j=*da$. The real interaction $U(j)=\sum_X\Psi_X(j_X)$ is defined on all current assignments.

Each term has a supporting box $X$ and a generating cost $\nu_X\ge1$, with $\diam X\le C_0\nu_X$. Distinct clusters are counted separately even when their boxes coincide. For any fixed $\mu,\tau>0$, one can choose $\lambda$ small enough that
\begin{equation}\label{eq:Mmu}
 M_{\mu,\tau}:=\sup_e\sum_{X\ni e}|X|e^{\mu\diam X+\tau\nu_X}\norm{\Psi_X}_\infty\le C\lambda .
\end{equation}
Thus the interaction is weak per link and its contributions decay exponentially in box diameter and generating cost.

\textit{Expanding the orbit average in gauge-invariant clusters.} As in the square example of Appendix~\ref{sec:cluster-bound}, write each perturbing Boltzmann factor as
\[
 e^{-\beta g v_\alpha}=1+u_\alpha,\qquad
 \|u_\alpha\|_\infty\le u=e^\lambda-1 .
\]
Separate the field-independent factors. In each term of the product expansion, join the selected labels whenever their supports share a vertex. Each connected set $P$ of labels is a polymer.

Distinct components use disjoint sets of independent vertex shifts, so their averages multiply. Each polymer has activity
\[
 z_P(a)=\E_\eta\prod_{\alpha\in P}u_\alpha(a+d\eta),
 \qquad |z_P(a)|\le u^{|P|}.
\]
Shifting $a$ by $d\xi$ simply relabels the averaging variable $\eta$ by $\eta+\xi$. Hence every activity is gauge invariant.

Polymers with overlapping vertex supports are incompatible. Bounded range and incidence give at most $A^k$ connected sets of size $k$ through a given label and at most $D|P|$ labels in or adjacent to $P$. For fixed $S$ and sufficiently small $\lambda$, the left side of Eq.~\eqref{eq:KP} with cost $|P|$ is therefore bounded by
\[
 D|P|\sum_{k\ge1}(Au e^{1+S})^k\le |P|.
\]
The rooted cluster bound in Appendix~\ref{sec:cluster-bound} then gives $\log\mathcal A=c_{\rm sc}+\sum_\Gamma\Phi_\Gamma$, with scalar part $c_{\rm sc}$ and real, gauge-invariant cluster terms $\Phi_\Gamma$.

Let $k_\Gamma$ count the interaction labels in a cluster, including repetitions. Because each perturbing term has bounded diameter, connecting the links of each support inside its ball gives a single connected link set $K_\Gamma$ of at most $Ck_\Gamma$ links carrying the cluster. Marking a polymer through a given label costs at most $\sum_{k\ge1}(Au e^{1+S})^k=O(\lambda)$. Only a bounded number of labels can contribute a given link to $K_\Gamma$, so
\begin{equation}\label{eq:rootbound}
 \sup_e\sum_{\Gamma:\,e\in K_\Gamma}e^{S k_\Gamma}\|\Phi_\Gamma\|_\infty\le C_S\lambda .
\end{equation}
The activity bounds apply term by term, uniformly in the link field and the volume.

\textit{Separating the local flux interaction from the winding remainder.} For $k_\Gamma<c_0L$ and small enough $c_0$, $K_\Gamma$ fits in a contractible box. If two fields have the same flux in the box, their difference sums to zero around every loop there. Summing the difference from a fixed vertex gives a vertex shift relating the two fields throughout the box.

Extend the shift arbitrarily outside the box. Since $\Phi_\Gamma$ is gauge invariant and uses only links in the box, it gives the same value on both fields. We call this function of the box flux $F_\Gamma$ and extend it by zero to box currents with no local link realization so that $U(j)$ is defined on all conserved currents in Appendix~\ref{app:tails}. This extension preserves the supremum bound.

For the corresponding dual box $X$, set
\[
 \Psi_X=-[F_\Gamma-F_\Gamma(0)],\qquad \nu_X=k_\Gamma .
\]
The constants $F_\Gamma(0)$ together with $c_{\rm sc}$ give $c_L$.

A box of cost $k$ contains $O((1+k)^3)$ links. For each box containing a specified link, some link of $K_\Gamma$ lies within distance $O(k)$ of it. Summing Eq.~\eqref{eq:rootbound} over the $O((1+k)^3)$ possible nearby links gives
\[
 M_{\mu,\tau}\le C\lambda\sum_{k\ge1}(1+k)^6 e^{-(S-C_0\mu-\tau)k}.
\]
Choosing $S>C_0\mu+\tau$ proves Eq.~\eqref{eq:Mmu}.

Put the remaining clusters, with $k_\Gamma\ge c_0L$, into $R_L$. These clusters can reach around the torus. Summing Eq.~\eqref{eq:rootbound} over all lattice links gives $\|R_L\|_\infty\le CN\lambda e^{-S c_0L}$. This extends the binary estimates of Ref.~\cite{Haruki}, Supplementary Eqs.~(S26)--(S30), to finite Abelian groups.
\par\endgroup

\subsection{Why large defects and net current windings are negligible}\label{app:tails}
Dropping $R_L$ in Eq.~\eqref{eq:effective} leaves a weight depending only on flux and changes $\overline\rho$ by $O(N\lambda e^{-cL})$ in total variation. We show that large defects are rare and that the encoder can sample a truncated local defect law.

\textit{Why large defects and net current windings are rare.} Two components can have opposite nonzero windings. Deleting one would leave a current that no periodic link spins can realize. We first allow all conserved currents,
\begin{equation}\label{eq:muU}
 \pi(j)\propto \exp\!\left[-\beta\sum_p E_{\mathrm{flux}}((*^{-1}j)_p)-U(j)\right].
\end{equation}
By Appendix~\ref{sec:topology}, all realizable currents have equally many fillings. Conditioning $\pi$ on zero total current winding thus recovers the flux law without $R_L$ and keeps all link holonomies.

In this larger ensemble, removing a specified labelled component $\gamma$ saves at least $\Delta|\gamma|$ in bare energy. Only interaction terms meeting it can change, by at most $2M_0|\gamma|$ in total, where $M_0=\sup_e\sum_{X\ni e}\|\Psi_X\|_\infty$. The deleted component can be put back uniquely. Combining the weight comparison of Ref.~\cite{Haruki}, Supplementary Eqs.~(S31)--(S36), with the count in Eq.~\eqref{eq:animal} and summing over the $n$ dual links gives
\begin{equation}\label{eq:componenttail}
 \pi(\exists\,\text{component of size at least }m)
 \le n\sum_{k\ge m}A_G^k e^{-\kappa k},\qquad
 \kappa=\beta\Delta-2M_0 .
\end{equation}
For $\kappa>\log A_G$ the tail decays exponentially in $m$. Nonzero total current winding requires a component of at least $L$ links. Its probability under $\pi$ is therefore $O(ne^{-cL})$, which also bounds the total-variation error from conditioning on zero total current winding.

{\kern0pt \textit{Logarithmic cutoffs for a local defect distribution.}} Let $U_r$ be the sum of flux interactions with generating cost $\nu_X\le r$. Write $\pi_{\ell_c,r}$ for the law with this interaction restricted to currents whose components each have at most $\ell_c$ links. Equation~{\kern0pt \eqref{eq:Mmu}} gives $\|U-U_r\|_\infty\le nM_{\mu,\tau}e^{-\tau r}$. A uniform log-weight change of $\delta$ changes total variation by at most $e^{2\delta}-1$.

\begingroup
Choose the two cutoffs so that
\[
 \underbrace{\ell_c=\big\lceil C_1\log(n/\eps)\big\rceil}_{\text{component-size cutoff}}
 \qquad
 \underbrace{r=\big\lceil C_2\log(n/\eps)\big\rceil}_{\text{interaction-cost cutoff}} .
\]
For sufficiently large $C_1,C_2$, Eq.~\eqref{eq:componenttail} bounds the probability of discarding a component by $O(\eps)$, and truncating $U$ also costs $O(\eps)$. When $\ell_c<L/10$, Appendix~\ref{sec:topology} gives a local filling for every retained component. Its net winding thus vanishes in all three directions.
\par\endgroup

\subsection{A local sampler for the interacting component gas}\label{app:sampler}
To put defects back into a flat field, the encoder in Eq.~\eqref{eq:s3-encoder} needs a sample from the truncated current law $\pi_{\ell_c,r}$ of Appendix~\ref{app:tails}. For large enough $B$ and small enough $a_*$ in Eq.~\eqref{eq:coldwindow}, we insert and delete components locally at bounded rates per root. From the empty current, the sampler reaches total-variation error $\eps$ in time $O(\log(n/\eps))$ uniformly in $L,\ell_c,r$.

\textit{Local birth-and-death updates and root records.} Delete each present component at rate one. For a labelled component $\gamma$ sharing no vertex with any present component, the insertion rate is its Gibbs weight ratio,
\begin{equation}\label{eq:birthrate}
 b_\gamma(j)=e^{-\beta E(\gamma)-U_r(j+\gamma)+U_r(j)}\le e^{-\kappa|\gamma|}.
\end{equation}
Here $E(\gamma)$ is the sum of the actual plaquette energies of its labels. These rates give detailed balance and connect every current to the empty current through deletions.

\begingroup
Take the first edge of each component in a fixed ordering as its root. Propose $\gamma$ at its root at rate $e^{-\kappa|\gamma|}$. Accept compatible proposals with probability $b_\gamma(j)e^{\kappa|\gamma|}$. The total proposal rate per root is at most $\sum_k A_G^ke^{-\kappa k}$. An independent rate-one clock deletes any component at that root.

Each root records its labeled component and each occupied edge records its root. Updates, including the change in $U_r$, use only records within radius $O(\ell_c+r)$. Leave inconsistent records unchanged and clip acceptance probabilities to $[0,1]$. Starting empty gives the rates above.
\par\endgroup

\begingroup
\textit{Logarithmic mixing time by disagreement coupling.} Couple two copies of the sampler using the same proposals and deletion clocks~\cite[Supplementary Eqs.~(S38)--(S43)]{Haruki}. Call a labeled component unmatched if it is present in only one copy. The distance is the sum of the sizes of all unmatched components. A link belonging to different unmatched components in the two copies counts twice.

Deleting an unmatched component removes its full size from the distance at rate one. An insertion can increase the distance if it is blocked in just one copy, or if the two copies accept it at different rates. The sum of the proposal rates through one link, weighted by component size, is bounded by $S_\kappa$ below.

Because an unmatched dual link has two degree-six endpoints, the hard-core bound for blocked insertions gives at most $12 S_\kappa$ per unmatched link on the cubic lattice~\cite[Definition~1 and Section~2.3]{PolymerDynamics}. For insertions allowed in both copies, only terms in $U_r$ meeting both the proposed and an unmatched component can change the rate. Their contribution per unmatched link is at most $4M_1 S_\kappa$, where $M_1=\sup_e\sum_{X\ni e}|X|\|\Psi_X\|_\infty=O(\lambda)$.

For large enough $B$ and small enough $a_*$, the net contraction rate per unmatched link satisfies
\[
 \underbrace{1}_{\text{deletion rate}}
 -\Bigl(\underbrace{12S_\kappa}_{\text{hard-core conflicts}}
 +\underbrace{4M_1S_\kappa}_{\text{flux interactions }U_r}\Bigr)
 >\frac12,\qquad S_\kappa=\sum_{k\ge1} k A_G^k e^{-\kappa k}.
\]
Start one copy empty and the other in equilibrium. Their initial distance is at most $n$, so its expectation after time $t$ is at most $ne^{-t/2}$. This also bounds the probability of any disagreement. Thus a time of order $\log(n/\eps)$ suffices uniformly in $L,\ell_c,r$.
\par\endgroup

\subsection{Local circuit implementation}\label{app:circuits}
In Appendix~\ref{app:sampler}, updates occur in continuous time without fixed circuit layers, driven by independent Poisson clocks at $O(n)$ roots of bounded density in three dimensions. Assume a uniform rate bound $\Lambda$ per root and independent, state-independent marks for updates defined on all records within radius $\ell$. Starting from product initial data, a local circuit of Definition~\ref{def:channels} reproduces the time-$t$ distribution to total-variation error $\eps$ on the entire lattice whenever $\ell,t,\log(1/\eps)$ grow at most polylogarithmically with $L$.

\textit{Truncating update chains to a local circuit.} A distant root can influence an output only through a time-ordered chain of overlapping updates. The probability that any such chain reaches $k$ events by time $t$ is at most $Cn[C(1+\ell)^3\Lambda t]^k/k!$~\cite[Supplementary Eq.~(S44)]{Haruki}. For $k$ a sufficiently large multiple of $(1+\ell)^3\Lambda t+\log(n/\eps)$, this probability is at most $\eps/2$. Truncating these chains limits the distance of influence to $O(k\ell)$. The finite-record construction after Eq.~(S44) gives polylogarithmic circuit range and depth with at most $\eps/2$ additional error.

\subsection{Decoder, encoder, and completion of the proof}\label{app:completion}
\textit{Thermal-to-flat decoding error.} For the decoder in Eq.~\eqref{eq:s3-decoder}, average the vertex shifts and subtract the sum of the fillings of all completely identified components of size at most $\ell_c$. A filling that affects a given output link has its root within $O(\ell_c)$ of that link by Appendix~\ref{sec:topology}. Exploring these nearby roots on a copy of the input, stopping each search once its size exceeds $\ell_c$, defines the correction on every input.

Lift the cutoff law $\pi_{\ell_c,r}$ to link configurations by drawing uniformly at fixed current. For this comparison law, the corrected flat field $f$ and the current $j$ have exactly the product law $\rho_{G,\flat,L}(f)\pi_{\ell_c,r}(j)$ by the fixed-flux bijection of Appendix~\ref{sec:s3-channels}. In particular all three winding labels have their uniform distribution, as in the binary factorization of Ref.~\cite{Haruki}, Supplementary Eq.~(S37).

The decoder is therefore exact on this comparison law. Its error on the thermal input is bounded by the change in the averaged law from dropping the winding remainder, conditioning on zero total current winding and imposing the two cutoffs.

\textit{Flat-to-thermal encoding error.} For the encoder in Eq.~\eqref{eq:s3-encoder}, sample $j$ independently of the supplied flat field using Appendices~\ref{app:sampler} and~\ref{app:circuits}, add its fillings to $f$, and restore the vertex bias using Eq.~\eqref{eq:orbit}. Summing all valid local root fillings defines the addition even on inconsistent sampling records.

\begingroup
For any fixed $p>0$ set $\eps=L^{-p}$. Take sampling time $t=O(\log(n/\eps))$ and circuit error at most $\eps$. Choose $k=O(\log(n/\eps))$ colored sweeps so that $N\theta^k\le\eps$.

Total variation contracts under each channel, so the errors from successive steps add. By Appendix~\ref{app:tails}, the first two terms below bound the decoding error by $O(ne^{-cL})+O(\eps)=O(L^{-p})$. The encoding error is bounded by the full four-term sum
\[
 \underbrace{O(ne^{-cL})}_{\substack{\text{winding remainder}\\\text{and net-winding conditioning}}}
 +\underbrace{O(\eps)}_{\text{cutoffs }\ell_c,\,r}
 +\underbrace{O(\eps)}_{\substack{\text{birth-death mixing}\\\text{and circuit compilation}}}
 +\underbrace{N\theta^k}_{\text{colored orbit sweeps}}
 = O(L^{-p}).
\]
\par\endgroup

This proves both whole-law bounds in Eq.~\eqref{eq:s3-conversions} with polylogarithmic circuit range and depth. The thresholds for $\beta\Delta$ and $\lambda$ are independent of $L$ and $p$. This error estimate applies to the component decoder constructed above. Appendix~\ref{sec:arc-numerics} describes the Sweep reader used in the simulations.

\clearpage
\section{Winding information at the two zero-field endpoints}\label{app:map-bounds}

Appendix~\ref{app:classical} establishes stability for $T\ll\Delta$, and Proposition~\ref{prop:hot} gives equivalence to a product state for $T>24[K+A(s)+D(s)]$ at zero field. At $K=2J$ we obtain sharper endpoint bounds at temperatures of order $J$, retaining all periodic link configurations and taking the spatial limits of Appendix~\ref{sec:winding} at fixed temperature and couplings. Locally recovering a flat reference gives a lower bound on thermal winding information (dashes in Fig.~\ref{fig:channel-map}). If we can also reconstruct the thermal ensemble locally, Lemma~\ref{lem:monotone} gives the matching upper bound and hence the exact profile $(\mathcal I_4^{(1)},\mathcal I_4^{(2)})/\ln 2$ in bits (solid segments).

\textbf{Proof roadmap.} \textbf{\ref{sec:b-two-binary}} uses the single-layer results of \textbf{\ref{sec:b-single-layer}} to obtain the profiles $(2,0)$, $(1,0)$ and $(0,0)$ at $s=1$ as the temperature rises through $T_1$ and $T_2$. \textbf{\ref{sec:b-single-layer}} constructs both channel directions for a $\Z_2$ layer below and above its critical temperature $T_c$ (Fig.~\ref{fig:binary-layer-channels}). At $s=0$, \textbf{\ref{sec:b-cyclic}} sharpens the defect estimate to prove the exact profile $(2,1)$ for $T\le J/2$. An expansion on two nested graphs then shows that at least one once-winding parity bit survives for $T<T_+\simeq 2.744J$.

\subsection{Exact winding profiles at the \texorpdfstring{$\Z_2\times\Z_2$}{Z2 x Z2} endpoint}\label{sec:b-two-binary}

At $s=1$ the two fields $r$ and $t$ are independent. Their joint law is
\[
 \rho_{s=1,T}(r,t)\mathrel{=}Q_{K/T}(r)\otimes Q_{J/T}(t),\qquad
 Q_\kappa(u)\propto\exp\!\left[\kappa\sum_p(-1)^{(du)_p}\right].
\]

\textit{Independent $\Z_2$ layers with distinct critical temperatures.} Appendix~\ref{sec:b-single-layer} gives two-way local equivalence of $Q_\kappa$ to a uniform flat $\Z_2$ field for $\kappa>\kappa_c$ and to independent fair link bits for $\kappa<\kappa_c$. Here $\kappa_c$ is the critical coupling of the cubic $\Z_2$ gauge model. With $K=2J$, the weaker layer $t$ disorders first at $T_1=J/\kappa_c\simeq 1.313J$ and the stronger layer $r$ at $T_2=K/\kappa_c\simeq 2.627J$.

\textit{Why both channel directions fix the three thermal profiles.} Consider $T_1<T<T_2$. We correct the defects of $r$ and discard $t$ to recover a uniform flat $\Z_2$ field with one shared once-winding bit (Theorem~\ref{thm:flatinfo}). Could a reader combining $r$ and $t$ recover more?

Start with one flat $\Z_2$ field and locally restore the thermal defects of $r$. Independently prepare the hot $t$ layer, including its local correlations, from fair link bits as in Appendix~\ref{sec:b-single-layer}. The joint error in total variation is at most the sum of the two vanishing layer errors. By Lemma~\ref{lem:monotone}, the reconstructed ensemble can share at most one bit for once winding and none for twice winding, giving exactly $(1,0)$.

Below $T_1$ both layers are locally equivalent to flat fields, giving $(2,0)$. Above $T_2$ we can prepare both layers from independent fair link bits, giving $(0,0)$. At $T_1$ the $r$ layer still guarantees one once-winding bit. The full profiles at the two critical temperatures remain open.

\subsection{Local channels for a single \texorpdfstring{$\Z_2$}{Z2} layer below and above \texorpdfstring{$T_c$}{Tc}}\label{sec:b-single-layer}

For either layer, $T_c$ is the temperature at which $\kappa=\kappa_c$. On heating, the defect weight $x=e^{-2\kappa}$ rises through $x_c=e^{-2\kappa_c}=\tanh j_c$, where $j_c$ is the critical coupling of the dual cubic Ising model.

\textit{Three-step representation via an auxiliary defect-track graph.} Each link with $u_e=1$ selects the dual face piercing it. Write $S$ for the set of these faces and add face or edge sets modulo two. The defect edges $\Gamma=\partial S$ have even degree and zero total winding modulo two.

Each defect edge costs a factor $x$, and every allowed boundary $\Gamma$ has the same number of fillings (Appendix~\ref{sec:topology}). Hence $\Gamma$ has weight $x^{|\Gamma|}$, and at fixed $\Gamma$ all fillings are equally likely. The random-cluster representation of even subgraphs~\cite{MapEven} gives the following three steps for drawing the link field.

First, draw an auxiliary Ising random-cluster graph $\omega$ on the dual lattice with bond parameter $p=2x/(1+x)$, multiplying its weight by $2^{-k}$. Open edges of $\omega$ mark the tracks along which defects may run. If the cycles of $\omega$ realize $k\in\{0,1,2,3\}$ independent torus windings, the fraction with zero net winding is $2^{-k}$, which explains the extra weight.

Second, choose uniformly among the $\Z_2$ cycles (even subgraphs) $\Gamma\subset\omega$ with zero net winding. Third, draw $u$ uniformly among the link fields with defect boundary $\Gamma$. The winding restriction on $\Gamma$ leaves all three link holonomies free.

\textit{Cold regime ($x<x_c$): two-way conversion to a flat $\Z_2$ field.} The probability that an open path from a given vertex reaches distance $R$ decays exponentially in $R$, uniformly over boxes in the torus. Comparison with wired boundaries reduces this estimate to subcritical Ising magnetization~\cite{MapSubcrit}. Put $R=C\log L$. With probability $1-O(L^{-n})$ for any prescribed $n$ and sufficiently large $C$, every cluster has diameter at most $R$ and $k=0$.

\begin{figure}[!t]
\centering
\makeatletter
\def\fnum@figure{\figurename~\thefigure}
\makeatother
\includegraphics[width=16cm]{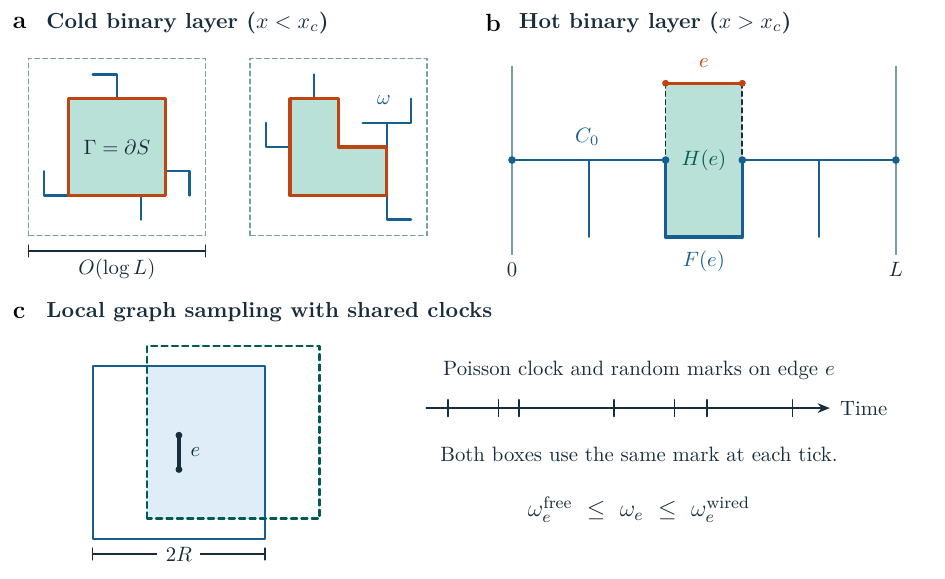}
\caption{\textbf{Local channels for one $\Z_2$ gauge layer.}
\textbf{a}, For $x<x_c$, the open clusters of $\omega$ fit in boxes of diameter $O(\log L)$ with high probability. The orange defect loops lie on open edges and bound the shaded local fillings.
\textbf{b}, For $x>x_c$, a single cluster $C_0$ typically wraps around the torus. The sides marked $0$ and $L$ are identified. Dashed paths join the endpoints of $e\in\partial S$ to their nearest vertices on $C_0$. Together with $e$ and the open path $F(e)$, they bound the shaded patch $H(e)$. The dashed paths cancel around a cycle, so adding the patches moves the boundary onto $C_0$.
\textbf{c}, Each edge in the overlap of two radius-$R$ boxes has one Poisson clock and one sequence of random marks shared by both boxes. Within each box, the free and wired evolutions bound the stationary periodic edge value $\omega_e$ from below and above.}
\label{fig:binary-layer-channels}
\end{figure}

Given thermal links, fill each defect component in a local box as in Appendix~\ref{sec:topology} and subtract the filling (Fig.~\ref{fig:binary-layer-channels}a). This subtraction takes the equally likely fillings of $\Gamma$ onto all flat fields, each exactly once. In reverse, sample $\omega$ locally as described below, choose a uniform cycle on each small cluster, fill it locally and add the fillings to a flat input. On the small-cluster event $2^{-k}=1$, so sampling the ordinary graph law to error $O(L^{-n})$ recovers $Q_\kappa$ to the same order in total variation.

\textit{Hot regime ($x>x_c$): two-way conversion to independent fair bits.} Resetting each link independently to a fair bit gives the forward channel. In reverse, we must reproduce the correlations of the hot gauge field. At fixed $\omega$, the three steps above give a uniform law on all link configurations whose defects lie on open edges of $\omega$.

With probability $1-O(L^{-n})$, each box of radius $R,2R$ or $4R$ about any site has a crossing cluster containing every open path of diameter at least the box radius~\cite[Eq.~(3.1)]{MapSupercrit}. The crossings in neighboring boxes join in a larger box to form a single wrapping cluster $C_0$. A vertex belongs to $C_0$ precisely when an open path in its own radius-$R$ box connects it to the boundary. All other clusters fit in contractible boxes of radius $O(R)$.

The wrapping cluster $C_0$ is an auxiliary network of allowed defect tracks. Its winding tells us where defects can run, without assigning a shared winding label to the spins. We start from independent fair link bits, or equivalently a uniform set $S$ of dual faces. The boundary $\partial S$ automatically has zero net winding because it comes from periodic spins.

We define a local patch for every dual edge $e$. Begin with a defect edge outside $C_0$ (Fig.~\ref{fig:binary-layer-channels}b). Connect each endpoint to the nearest vertex of $C_0$ in its own radius-$R$ box. A fixed local coordinate order breaks ties and selects the short connecting paths, so overlapping boxes agree on each vertex and its path. Vertices on $C_0$ stay fixed and have empty paths.

The crossing property gives an open path $F(e)\subset C_0$ joining the images within a box of radius $O(R)$. This path, $e$ and the two endpoint paths bound a local patch $H(e)$ of dual faces. Fix a local rule for both choices, with $F(e)=e$ and $H(e)=0$ on open edges of $C_0$.

For every $e\in\partial S$, flip the spins on the links piercing $H(e)$. A spin flipped twice is unchanged, so we extend $H$ and $F$ by addition modulo two. Around a cycle $z$ each dashed endpoint path occurs an even number of times and cancels, leaving $\partial H(z)=z+F(z)$. The new face set and its boundary are therefore
\[
 P(S)=S+H(\partial S),\qquad \partial P(S)=F(\partial S).
\]

The boundary now lies on $C_0$, and $P$ fixes every face set whose boundary already lies there. Since $P$ is linear, all face sets in its image have equally many preimages. The resulting uniform law includes all link holonomies at fixed flux.

Since $z$ and $F(z)$ differ by a boundary, they have the same winding. Applying $F$ to the three coordinate cycles gives $k=3$ on the typical graph and hence $2^{-k}=1/8$. Since $1/8\le 2^{-k}\le1$ on every graph, replacing the reweighted graph marginal by the ordinary one costs $O(L^{-n})$ in total variation.

On each small cluster, independently choose a uniform cycle and add a local filling of it to $P(S)$. Each choice translates the image of $P$ to a disjoint set of the same size. These sets cover every allowed configuration because its boundary splits uniquely among the clusters. This gives the conditional link law at fixed $\omega$. Averaging over the sampled graphs recovers $Q_\kappa$ to error $O(L^{-n})$.

\textit{Sampling the auxiliary graph locally with shared clocks.} Both preparations require a single graph with the correct correlations across the torus. To preserve correlations between nearby edges, we draw independent Poisson clocks and random update marks for each edge and reuse its records in every box containing it (Fig.~\ref{fig:binary-layer-channels}c). For each edge run two heat baths in its radius-$R$ box, one started closed with free boundary and the other started open with wired boundary. For comparison, drive a single stationary periodic chain with the same records. Monotonicity keeps the central edge ordered at every update,
\[
 \omega^{\mathrm{free}}_e \le \omega_e \le \omega^{\mathrm{wired}}_e .
\]
We return $\widehat\omega_e=\omega^{\mathrm{free}}_e$, so any disagreement with the periodic chain requires the two box values to differ.

The probability that the two ordered box values disagree is the difference of their means. At equilibrium this difference is at most $C_T e^{-c_T R}$. For $x<x_c$, one can couple the two graphs by exploring the wired boundary cluster, whose chance of reaching the center decays exponentially~\cite{MapSubcrit}. For $x>x_c$, the estimate follows from Ref.~\cite[Eq.~(3.4)]{MapSupercrit}.

For any fixed $n$, choose a finite history long enough that each box mean is within $L^{-n-4}$ of equilibrium. Writing $\widehat\omega$ for the assembled output and $\omega$ for the periodic graph, a union bound over the $3L^3$ edges gives
\begin{equation}\label{eq:binary-box-coupling}
 \TV\bigl(\mathcal L(\widehat\omega),\mathcal L(\omega)\bigr)
 \le \Pr(\widehat\omega\ne\omega)
 \le 3 C_T L^3 e^{-c_T R}+O(L^{-n-1}).
\end{equation}
Here $\mathcal L$ denotes the probability law. Taking $R=C_{T,n}\log L$ gives whole-torus error $O(L^{-n})$ at each fixed noncritical temperature. The constants can depend on the distance to criticality.

The duration of the simulated history affects only the work inside a box. Its local records can be stored to sufficient finite precision. Under Definition~\ref{def:channels}, each box reads these records and writes to a separate output register. Overlapping boxes can be processed in $\operatorname{polylog}L$ layers, with a fixed local output for any failed geometric test.

\subsection{Cold \texorpdfstring{$\Z_4$}{Z4} profile and parity survival at \texorpdfstring{$s=0$}{s = 0}}\label{sec:b-cyclic}

At $s=0$, deforming a loop across a half-flux plaquette ($B_p=-1$, cost $2J$) shifts its sum by $2$ modulo four, for example from $1$ to $3$, and preserves its parity. Crossing an odd-flux plaquette ($B_p=\pm i$, cost $J+2K=5J$) flips the parity. Recovering the full $\Z_4$ field requires controlling every nonzero flux, while recovering $r=a\bmod 2$ requires controlling only odd flux.

\textit{Exact $(2,1)$ profile at low temperature ($T\le J/2$).} The general count $A_G=300$ in Appendix~\ref{app:classical} [Eq.~\eqref{eq:animal}] certifies stability only for small $T/J$. At $g=0$ a sharper count using the actual flux costs and the four-edge minimum for conserved components (Fig.~\ref{fig:flux-fillings}b) extends the conversion to $T=J/2$, covering the $s=0$ endpoint of the scan in Fig.~\ref{fig:interpolationcut}.

Write $k=K/T$, $\alpha=J/T$, $u=e^{-2k-\alpha}$ and $b=e^{-2\alpha}$. The relative edge weights for $\Z_4$ flux $0,1,2,3$ are $1,u,b,u$. To verify the cold bound, first allow all current windings.

Each connected component with $j$ nonzero edges is a hard-core polymer of activity equal to the product of its edge weights. Current conservation rules out a lone incident edge, so a component has at least four edges and at most $j$ vertices. Summing over its flux labels gives a weight at most $v^j$, where $v=b+2u$. Through a specified edge there are at most $(10e)^{j-1}$ connected supports of size $j$, by the rooted-tree bound on the edge adjacency graph of maximum degree ten.

A polymer incompatible with an $n$-edge polymer must touch one of its vertices, giving at most $6n$ choices for the first incident edge. Weight the activity of each such polymer $\gamma$ by $|\gamma|e^{0.1|\gamma|}$. For $q=10e\,ve^{0.1}<1$, their sum is at most
\[
\begin{aligned}
 &6n\sum_{j\ge4}j(10e)^{j-1}(ve^{0.1})^j=n\rho,\\
 &\rho=6ve^{0.1}\sum_{j\ge4}j q^{j-1}\mathrel{=}
 6ve^{0.1}q^3\!\left(\frac{4}{1-q}+\frac{q}{(1-q)^2}\right).
\end{aligned}
\]
{At $K=2J$ and $T=J/2$ this gives
\[
 v=e^{-4}+2e^{-10},\qquad \rho<0.25{}<1 .
\]}
The bound improves on cooling. {The crucial inequality is $\rho<1$. Each successive generation of overlapping proposals then contributes less to the bound than the preceding one.}

In the Poisson birth and death construction~\cite{MapPolymer}, the sum over chains of overlapping earlier proposals is thus bounded by a geometric series weighted by the exponential of their total size. Dependence beyond radius $R$ has probability $O(e^{-cR})$ per edge. This produces a local current sampler and makes winding components negligible.

Subtracting local fillings decodes the flat $\Z_4$ law. Adding independently sampled fillings to a flat input reconstructs the thermal law, as in Eq.~\eqref{eq:s3-unperturbed-factor}. The two channels therefore preserve the full $(2,1)$ winding profile.

\textit{At least one once-winding parity bit up to $T_+$ ($T<T_+$).} For $T>0$ we have $1>b=e^{-2\alpha}>u=e^{-2k-\alpha}>0$. The weight of a dual edge $e$ carrying flux $F_e$ thus has the expansion
\[
 w(F_e)=
 \underbrace{(1-b)\one_{F_e=0}}_{\text{outside }W}
 +\underbrace{(b-u)\one_{F_e\in\{0,2\}}}_{\text{in }W\setminus U\text{ (even flux)}}
 +\underbrace{u}_{\text{in }U\text{ (all four fluxes)}} .
\]
All three coefficients are positive. Choosing one term on each edge defines two nested graphs $U\subset W$. Odd fluxes $1,3$ can occur only on $U$, while edges in $W\setminus U$ allow zero or half flux, both invisible to parity. We therefore need to control the size of clusters in $U$ even when $W$ has large loops.

At fixed graphs, before imposing zero winding, all allowed conserved $\Z_4$ currents have equal weight. The odd edges form a $\Z_2$ cycle in $U$. Orienting an Euler tour on each connected part lifts this cycle to a $\Z_4$ current. Any other lift differs by twice a $\Z_2$ cycle in $W$, so each odd cycle has the same number of lifts. The graph law is therefore proportional to
\[
 (1-b)^{|E\setminus W|}(b-u)^{|W\setminus U|}u^{|U|}
       2^{r(U)+r(W)},
\]
where $E$ is the full edge set and $r$ denotes $\Z_2$ cycle-space dimension.

Fix all edges except $e$. For $X=U,W$, adding $e$ multiplies the number of cycles by $s_X=2$ if its endpoints are already connected in $X$, and by $s_X=1$ otherwise. The conditional odds for $e$ to enter $U$ satisfy
\[
 \frac{u\,s_U s_W}{1-b+(b-u)s_W}
 \le s_U\,\frac{2u}{1+b-2u},
 \qquad
 \theta:=\frac{2u}{1+b}=\frac{e^{-2k}}{\cosh\alpha}.
\]
The odds are largest at $s_W=2$, so the bound still holds after averaging over $W$ at fixed remaining edges of $U$. The right-hand side $s_U\theta/(1-\theta)$ gives the Ising random-cluster odds at cycle activity $\theta$ and increases with connectivity, so this graph stochastically dominates $U$.

At fixed graphs, the fraction of currents with zero total winding is the reciprocal of the number of winding triples realized in $\Z_4^3$. This fraction lies between $1/64$ and one, so imposing zero winding increases the probability of a large odd component by at most a factor of $64$. For $\theta<x_c$, all odd components have diameter at most $R=C\log L$ with probability $1-O(L^{-n})$.

The odd edges are precisely the defects of $r=a\bmod 2$. Every flat $\Z_2$ shift lifts to a flat $\Z_4$ shift by lifting its vertex gradient and three seam labels, so all parity configurations at fixed odd support have equal weight. Removing odd components of diameter at most $R$ thus decodes the uniform flat $\Z_2$ law up to $O(L^{-n})$ total-variation error. At $K=2J$, the equation $\theta=x_c$ gives $T_+/J\simeq 2.744$. For $T<T_+$ this proves the dashed-edge lower bound $\mathcal I_4^{(1)}\ge\ln 2$ in Fig.~\ref{fig:channel-map}.

The recovered $\Z_2$ field has profile $(1,0)$. Its recovery alone gives no upper bound on the once-winding information and leaves the twice-winding information of the $\Z_4$ ensemble undetermined.

Together the two endpoints establish at least four distinct thermal phases. The $\Z_2\times\Z_2$ endpoint realizes $(2,0)$, $(1,0)$ and $(0,0)$ on heating, and the cold $\Z_4$ endpoint adds $(2,1)$. In Fig.~\ref{fig:channel-map}, $T_1$ and $T_2$ are transition temperatures of the independent $\Z_2$ layers. On the $s=0$ edge, $J/2$ and $T_+$ mark the limits of our two estimates.

\FloatBarrier

\clearpage
\twocolumngrid

\end{document}